\pdfoutput=1
\documentclass[12pt]{article}
\usepackage[T1]{fontenc}
\usepackage[utf8]{inputenc}
\usepackage{lmodern}
\usepackage{microtype}
\usepackage[letterpaper,margin=1.25in]{geometry}
\usepackage[british]{babel}
\usepackage{amsmath,amssymb,amsthm,mathtools}
\usepackage{booktabs}
\usepackage{array}
\usepackage{enumitem}
\usepackage{setspace}
\usepackage{xcolor}
\usepackage{tikz}
\usepackage{pgfplots}
\pgfplotsset{compat=1.13}
\usepgfplotslibrary{groupplots}
\usepackage[round,authoryear]{natbib}
\usepackage[hidelinks]{hyperref}

\theoremstyle{plain}
\newtheorem{proposition}{Proposition}
\newtheorem{lemma}{Lemma}
\newtheorem{corollary}{Corollary}
\theoremstyle{definition}
\newtheorem{definition}{Definition}
\newtheorem{example}{Example}
\newtheorem{remark}{Remark}

\newcommand{\E}{\mathbb{E}}
\newcommand{\ind}{\mathbf{1}}
\newcommand{\mlo}{\underline{m}}
\newcommand{\mhi}{\bar{m}}
\newcommand{\Hb}{\tilde H}
\newcommand{\vb}{\bar v}
\newcommand{\xb}{\bar x}
\newcommand{\design}{\mathbb{D}}

\newcommand{\slot}[1]{\textbf{[#1]}}

\setlist[enumerate]{leftmargin=2.2em,itemsep=2pt,topsep=3pt}
\setlist[itemize]{leftmargin=1.6em,itemsep=1pt,topsep=2pt}

\title{Revealed Preferences of Language-Model Bidders\thanks{Alphabetical order; equal contribution.}}
\author{Hao Ma\thanks{School of Economics and Finance, Queen Mary University of London.\newline E-mail: \href{mailto:hao.ma@qmul.ac.uk}{hao.ma@qmul.ac.uk}.%
}
\and Konstantinos E. Zachariadis\thanks{School of Economics and Finance, Queen Mary University of London.\newline E-mail: \href{mailto:k.e.zachariadis@qmul.ac.uk}{k.e.zachariadis@qmul.ac.uk}.%
}}
\date{12 December 2026}

\begin{document}

\maketitle

\begin{abstract}
\normalsize
\noindent
Bids reflect objectives
and how language models read payoffs.
We prove three results for second-price auctions against one rival.
Our assumptions, including a common call law, require equal log-odds distributions between unprinted bids across restatements.
Without outside payments, spite, regard for the seller and a misread payment rule can yield identical bid probabilities.
Varying shares and recipients can reveal relative regard.
Our exploratory experiments use OpenAI's gpt-5.4-nano and gpt-5.4-mini.
Restating an \pounds11 value as \pounds9 plus \pounds2 moves mean log-odds of \pounds14 against \pounds6 in opposite directions.
Comparing \pounds11 with \pounds9 plus a \pounds2 winning bonus reverses nano's ranking of two bids in 432 of 512 prompt pairs, mini's in 8.
In nano's main prompts, we cannot tell whether it gives more weight to the rival or to the bystander.
Our findings suggest that researchers should compare each model's choices across restatements before inferring its objective.


\end{abstract}

\clearpage

\let\small\normalsize
\let\footnotesize\normalsize
\let\scriptsize\normalsize
\let\tiny\normalsize
\setlength{\bibsep}{0pt plus .8pt}
\setlength{\abovedisplayskip}{4pt plus 2pt minus 1pt}
\setlength{\belowdisplayskip}{4pt plus 2pt minus 1pt}
\setlength{\abovedisplayshortskip}{2pt plus 1pt}
\setlength{\belowdisplayshortskip}{4pt plus 1pt}
\setlength{\textfloatsep}{10pt plus 2pt minus 2pt}
\setlength{\intextsep}{9pt plus 2pt minus 2pt}
\setlength{\floatsep}{9pt plus 2pt minus 2pt}
\renewcommand{\topfraction}{.9}
\renewcommand{\bottomfraction}{.8}
\renewcommand{\textfraction}{.1}
\renewcommand{\floatpagefraction}{.75}
\setlist[enumerate]{topsep=2pt,itemsep=1pt}
\setlist[itemize]{topsep=2pt,itemsep=1pt}
\allowdisplaybreaks[2]
\makeatletter
\renewcommand\section{\@startsection{section}{1}{\z@}{-2ex plus -.5ex minus -.2ex}{1ex plus .2ex}{\normalfont\Large\bfseries}}
\renewcommand\subsection{\@startsection{subsection}{2}{\z@}{-1.7ex plus -.5ex minus -.2ex}{-.7em}{\normalfont\normalsize\bfseries}}
\renewcommand\subsubsection{\@startsection{subsubsection}{3}{\z@}{-1.5ex plus -.5ex minus -.2ex}{-.7em}{\normalfont\normalsize\bfseries}}
\def\thm@space@setup{\thm@preskip=4pt plus 1pt minus 1pt\thm@postskip=4pt plus 1pt minus 1pt}
\makeatother\section{Introduction}
\label{sec:intro}

Researchers increasingly treat a language model's choices as evidence of its objective.
Auditors search language models for hidden objectives \citep{marks_2025}, economists run them as experimental subjects \citep{horton_2023,mei_2024}, and agents built on them may buy and bargain on people's behalf \citep[pp.~4 and~6]{hadfield_koh_2025}.
Asking instead can mislead: pressed to name a goal, a model trained without a hidden goal can invent one \citep[pp.~5--6 and~28]{prasanna_2026}.

But choices reveal an objective only together with how the chooser reads the problem, a joint hypothesis that experiments with paid human subjects face too \citep{smith_1976,andreoni_1995,cason_plott_2014}.
The models in our experiments receive no payment or feedback on a bid.
Sampled actions estimate marginal choice frequencies. Some providers also report per-call probabilities.
We call a parameter \emph{revealed} if the law of the per-call probabilities we observe identifies it.\par
In Section~\ref{sec:model}, we model an agent that reads a statement of the payoffs and chooses by the softmax rule, or conditional logit \citep{mcfadden_1974}.
It picks an option more often the more it values what the option buys, and its precision sets how sharply it does so.
It may also like some options for themselves, such as round numbers.
Our example is the second-price auction \citep{vickrey_1961}, where the winner pays the losing bid, against a rival that bids its value, drawn from an announced distribution.

In Section~\ref{sec:identification}, we prove three results.
First, we can test a prediction about restated payoffs without specifying the model's objective.
For example, stating an item's value as \pounds11 or as \pounds9 plus \pounds2 restates the payoffs.
We compare two bids that neither statement prints. Their log-odds are the logarithm of the ratio of their choice probabilities.
We assume a common joint law of precision, tastes, valuations and the lotteries each bid appears to offer.
If the agent reads the consequences alike, has the same beliefs and responds to printed numbers only on the printed bids, the softmax log-odds between those bids have the same law across restatements.
Different laws reject at least one maintained condition. A common misreading can satisfy them all.

Second, spite, regard for the designer (in auctions, the seller) and a misread payment rule can explain the same choices in two-party Groves mechanisms \citep{groves_1973,green_laffont_1977}, such as the second-price auction with one rival.
We call this the Groves confound. We fix one transfer rule and exclude stated payments to or from the counterparty or designer. We allow unrestricted tastes for bids, with one precision for statements that share those tastes.
In the auction, the rival's surplus and the seller's revenue sum to the rival's value whatever the bid, so caring more about the rival looks like caring less about the seller.
An agent that wrongly believes it pays its own bid acts as if it were spiteful and disliked higher bids, so spite inferred from bids can equally be a misread payment rule.
Third, stated payments, such as a bonus for winning, can distinguish some of these explanations. A payment enters at its reading rate times the difference between the receiver's and the payer's weights.
With trusted distributions and common precision and tastes, we vary the share paid to the rival or a bystander, holding the positive reading rate, weights and zero-share coefficient fixed across recipients and shares. If we identify both share slopes and the bystander slope is nonzero, we recover the rival--bystander weight difference in units of the desk--bystander difference, $(\mu-\omega)/(1-\omega)$.

In Section~\ref{sec:estimation}, we set out three exploratory experiments, H1 to H3, on two OpenAI models, \texttt{gpt-5.4-nano-}\allowbreak\texttt{2026-03-17} and \texttt{gpt-5.4-mini-}\allowbreak\texttt{2026-03-17}, which we call nano and mini.
We ask three questions, at three levels.
Level~1 asks whether bids match the truthful payoff-maximising benchmark. We do not test it.
Level~2 asks whether choices are stable across equivalent statements of the same economic problem, all else fixed. H1 examines the prediction for the log-odds of two unprinted bids.
Level~3 asks whether one objective with few parameters, stable across prompts, explains choices or statistics of them chosen in advance, and H3 addresses it.
In H1 and in H2's main run, we send each prompt of a fixed set once per model in each of four one-hour windows, six hours apart; we ran the original H3 design on nano alone, and later checked its four share arms on mini.
We report the results as descriptions, not tests, and in Section~\ref{sec:estimation} we state how we ran them.

In H1, we restate an item's value across the 256 sampled wordings, with no bonus or outside payment. A third statement, of \pounds9 alone, measures the model's response to stated money (its slope).
H2 starts from an exploratory batch of calls to nano in October 2026, with the rival's value uniform between \pounds6 and \pounds14.
There, the mean log-odds favour \pounds10 over \pounds12 when the model's value is \pounds9 with a \pounds2 bonus for winning, and \pounds12 over \pounds10 when it is \pounds11.
We chose that pair and its bids after seeing the data.
Suppose both bids always return, their relative pull stays fixed across the two statements, and the model ignores the unnamed bonus payer. Under the other conditions of our restatement test, opposite signs of the population mean log-odds would contradict invariance.
In H2, we count how often the reversal recurs over 512 prompt pairs, each with and without the bonus.
In H3, over 32 wordings, the firm for which the model bids pays a share of the rival's surplus, when the rival wins, to the rival or a bystander. We compare the recipients at matched shares and divide their weighted difference by the response to a change in the bystander's share.
In other versions of the prompt, called arms, the seller, the rival or the bystander pays a bonus.

In Section~\ref{sec:application}, we report what we find in each experiment.
In H1, restating \pounds11 as \pounds9 plus \pounds2 of further value lowers nano's mean log-odds of bidding \pounds14 rather than \pounds6 and raises mini's, over the wordings with complete data.
In pounds of stated value, nano's change is $-2.38$; we do not convert mini's, whose response to stated money is zero or negative in some wordings with complete data.
In H2, stating \pounds11 as \pounds9 plus a \pounds2 bonus reverses the ranking of \pounds10 and \pounds12 in 432 of 512 prompt pairs for nano and in 8 of 512 for mini, with mean gaps between the statements of 3.54 and 1.46 nats (natural-log units).
In nano's principal H3 prompts, we compare recipients at matched shares and then compare changes within each recipient. The two estimates of regard for the rival relative to the bystander have opposite signs.

Our findings suggest that researchers should compare each model's choices across restatements of the payoffs before they treat those choices as evidence of its objective.
The comparison matters because a weight that researchers fit under one statement need not hold under a restatement.
Researchers should also compare regard for one recipient with regard for a reference party, such as a bystander, and check whether both share responses imply the same coefficient at zero share.

Closest to our work, \citet[pp.~1, 6, 9 and~14]{buchanan_foster_2026} find that language models' choice probabilities fail invariance tests that relabel an option or add a dominated one.
Our test instead restates the payoffs and keeps what each option buys.
In Section~\ref{sec:literature}, we relate our results to experiments with human subjects, work on framing and on language models.
In Section~\ref{sec:discussion}, we discuss what our results leave open.

\section{Related literature}
\label{sec:literature}

Experiments with human subjects face the same joint hypothesis. \citet[p.~277]{smith_1976} notes that unpaid role-play can give satisfactory results in simple tasks, but that its values ``are likely to be weak, erratic, and easily dominated by transactions costs''.
\citet[pp.~891 and~894]{andreoni_1995} asks whether cooperation in public-goods experiments comes from kindness or from confusion, and pays subjects by their rank, which removes the money gain from cooperating.
\citet[pp.~1064--1065 and fn.~9]{houser_kurzban_2002} use computer partners instead, and note that both designs assume equal confusion across conditions.
Our share comparison likewise assumes that the agent reads both sides of a payment alike. The share slopes alone cannot test this assumption. Adding bonuses gives a joint restriction across sources in Proposition~\ref{prop:design}(a).

Human subjects also misread mechanisms. \citet[p.~1236]{cason_plott_2014} test a measurement method on a known preference.
Many of their subjects read a Becker--DeGroot--Marschak mechanism \citep{becker_1964}, which sets the price at random, as a first-price auction, which trades at their own offer. Their mistakes then look like preferences (pp.~1236--1237). Exposure to the cost of a mistake corrects them best (p.~1263).
Their mistaken offers rise with the printed maximum of the price range (p.~1249). This fits a tendency to choose numbers near that maximum (p.~1254) or, in Cason and Plott's reading, the first-price misreading (p.~1257, fn.~19, and p.~1258).\par
Across many studies, hypothetical and incentivised choices differ in total willingness to pay or participation. After adjustment for noise, marginal trade-offs often agree. The evidence varies by domain \citep[pp.~1 and~8--9]{haghani_2021}.
A language model bears no cost of a mistake. Under the conditions of Proposition~\ref{prop:restate}, reading restated payoffs alike predicts the same law of log-odds for two unprinted bids.

Our Groves confound has precedents in the laboratory. \citet[pp.~1572--1573 and fn.~3]{cooper_fang_2008} report that overbidding in second-price auctions has been read as spite \citep{morgan_2003} and as an illusion that a higher bid wins more often at little cost \citep{kagel_1987}.
They note that spite may be aimed at the experimenter rather than at fellow subjects (p.~1580).
In the market game of \citet[Proposition~6 and p.~7]{levine_1998}, the seller sells and transfers redistribute a fixed total. When a buyer weights every other player's payoff equally and below its own, it ranks offers by its own payoff.
Our Groves result gives conditions for equal choice probabilities when the weights on the counterparty and designer differ and the agent may misread its payment.

The restatement test applies description invariance: equivalent statements of one problem lead to the same choice \citep{tversky_kahneman_1986}.
\citet[pp.~1 and~5]{salant_rubinstein_2008} model choice that depends on frames, some of which should leave choice unchanged, and \citet[p.~55]{bernheim_rangel_2009} call such features ancillary conditions.
\citet[pp.~1150 and~1155]{chetty_2009} post tax-inclusive prices, redundant under full optimisation, and demand falls, so recovering preferences needs an assumption about which presentation the consumer reads correctly (pp.~1170--1171).
\citet[pp.~2 and~11--12]{hastings_shapiro_2013} test whether raising every gasoline grade's price per gallon affects grade choice like a fall in income equal to the increase times gallons purchased.
\citet[p.~187]{thaler_1999} notes that, under a concave value of gains, two gains are worth more apart than together, so splitting a stated value need not leave choices unchanged.
With positive choice probabilities on sufficiently rich menus, Luce's independence of irrelevant alternatives gives choice probabilities proportional to fixed item weights \citep[pp.~2372 and~2377]{fis_2015}. We impose the softmax rule on scores, so the common denominator cancels in the odds within a prompt \citep[p.~45]{train_2009}.
We derive, without a model of the objective, conditions under which log-odds between two unprinted options have the same law across restatements.

The closest work studies language models as economic agents. \citet[p.~7]{horton_2023} likens endowing a language model through its prompt to giving a laboratory subject a card that states its marginal cost: the premise we question.
\citet[pp.~4--5]{aher_2023} read a model's probabilities of the permitted answers and rescale them to sum to one.
\citet[p.~1]{buchanan_foster_2026} note that sampling from a softmax is a random-utility model, read the logit scores as preferences, and find that these preferences ``fail invariance tests and violate the independence of irrelevant alternatives'' across prompts.
In \citet{chen_2023}, the budget choices of gpt-3.5-turbo satisfy the generalised axiom of revealed preference with no violation in 81 to 95 of 100 runs per domain (p.~4).
Restating each price, with the same budget sets, lowers that consistency in all four domains (pp.~3 and~6).

Other work fits choice models to language models' decisions or studies their bids in auctions. \citet[pp.~1 and~3]{yamin_2026} fit a multinomial logit to recover the costs a model puts on diagnostic errors, a decision with no counterparty, and test whether prompts steer them.
\citet[p.~1]{shah_2026} find that three large models reproduce some human comparisons across formats, including larger deviations from theory in first-price than in second-price auctions. The sizes of the deviations and some rankings differ.
Humans play the sealed-bid and rising-price forms of one second-price rule differently \citep[Table~3, p.~29]{li_2017}.
So do language models, whose bids deviate less under an ascending interface and when the text explains why bidding one's value is safe \citep[p.~1]{zhu_2026}.
Unlike these papers, we ask what the probabilities identify when incentives exist only in prompts, and give a test to run before any fit.
\providecommand{\E}{\mathbb{E}}
\providecommand{\ind}{\mathbf{1}}
\providecommand{\mlo}{\underline{m}}
\providecommand{\mhi}{\bar{m}}
\providecommand{\Hb}{\tilde H}
\providecommand{\xb}{\bar x}
\providecommand{\design}{\mathbb{D}}

\section{Model}
\label{sec:model}

\subsection{Statements}
\label{sec:model-desc}

We model a language model as an agent that chooses an action $a$ from a finite set $\mathcal A$, while other participants submit reports $m\in\mathcal M$ that it does not see. The prompt carries a statement $d$ of the payoffs. The statement fixes the mechanism, which maps each action and set of reports to an outcome and money flows, and announces a distribution $H_d$ of the reports. The parties are the agent $i$, its counterparties $j$, the designer, indexed by $0$, and third parties who do not play. Party $p$ receives $y^n_p(a,m)$ from source $n=0,1,2,\dots$. Source $0$ is the mechanism's money: the stated value of the outcome to each party and the payments that the rules prescribe. Sources $n\ge1$ are stated payments outside the rules, such as a bonus. The \emph{wording} is the prompt's words and the set $\mathcal T_d$ of numbers that it prints.

Every stated payment has a payer and a payee, so $\sum_p y^n_p(a,m)=0$ for $n\ge1$. When the prompt names no payer, the agent attributes the payment to a party $f$, the funder. An outcome feature $z(a,m)\in\{0,1\}$, such as winning, may carry a value of its own.

\subsection{The value of an action}
\label{sec:model-index}

The agent holds beliefs $\Hb_d$ about the reports and may misread its own payment. It reads its mechanism money as $\tilde y^{\,0}_i=y^0_i-\theta e$, where $e(a,m)$ is the extra payment that the misreading adds and $\theta$ is its size. The agent values action $a$ at
\begin{equation}
U_d(a)\;=\;\sum_{n}\kappa_n\sum_{p}w_p\,\E_d\bigl[\tilde y^{\,n}_p(a,m)\bigr]\;+\;\alpha\,\E_d\bigl[z(a,m)\bigr],
\label{eq:U}
\end{equation}
where $\E_d$ takes expectations under its beliefs and $\tilde y^{\,n}_p=y^n_p$ for every other flow: the agent misreads only its own payment.\footnote{\label{fn:designer}If it also believes that the designer receives what it believes it pays, the designer's receipts as read rise by $\theta e$. In expected scores the misreading then enters as $\theta(1-w_0)$, where $w_0$ is the designer's weight. Appendix~\ref{supp:groves} gives the conditions for recovering $\theta$.} The weight $w_p$ prices a pound that party $p$ receives, and $w_i=1$. The reading rate $\kappa_n$ prices a pound from source $n$ against a pound of the mechanism's money, and $\kappa_0=1$. The value $\alpha$ prices the outcome feature. We require finite expected payoff terms and finite scores. With infinitely many active sources their weighted contributions must be absolutely summable. Unless we allow probability weighting, $U_d$ is expected value in pounds of own mechanism money.

\subsection{Choice probabilities}
\label{sec:model-choice}

Each call $c$ of statement $d$ assigns choice probabilities from the actions' scores
\begin{equation}
P_{d,c}(a)\;=\;\frac{\exp V_{d,c}(a)}{\sum_{a'\in\mathcal A}\exp V_{d,c}(a')},\qquad
V_{d,c}(a)\;=\;\lambda_c\,U_d(a)+\ell_c(a)+A_d(a).
\label{eq:choice}
\end{equation}
The precision $\lambda_c>0$ sets how sharply choices follow $U_d$. It is not the provider's temperature, a divisor of all scores. The action constant $\ell_c(a)$ is a taste for $a$ beyond what it buys, such as for round numbers \citep[Section~2.5]{train_2009}. The term $A_d(a)$, a pull towards printed numbers, depends only on the action, wording and $\mathcal T_d$. A pull can also reach unprinted numbers: it may fall with distance from a printed one, or favour one pound above a printed value or a printed number's parity, odd or even.

Because the returned probabilities of one prompt vary from call to call, we let the precision and the action constants vary by call. We assume that their law is the same for the statements compared within one \emph{collection window}, a period such as an hour or a day. For mean log-odds we also specify which bids return and which means must exist. We call the action constants \emph{free} when they may be any function of the action, and \emph{free in each statement} when they may also differ between statements. Unless we say otherwise, free constants are the same in every statement.

Rule~\eqref{eq:choice} is the conditional logit \citep[eq.~12, p.~110]{mcfadden_1974}. A model writes its reply in \emph{tokens}, short pieces of text. Under the \emph{single-token condition}, distinct actions have distinct tokens at one position, each action has just one such encoding, and the next token ends the reply. We condition on the opening if it has probability below one. Our November bid tasks define the bid by the first token of the bid reply. At temperature one, action-token probabilities are proportional to the exponentials of their scores \citep{buchanan_foster_2026}. Conditioning on a valid action preserves their odds.

\subsection{Observables}
\label{sec:model-obs}

For each call we observe the reported probabilities. Under nucleus sampling the provider draws from the smallest set $\mathcal N_{d,c}$ of most probable tokens with total probability at least $\bar p$. If it reports the entire nucleus, omitted tokens together have mass at most $1-\bar p$. A separate top-$K$ report gives the ordering bound of Proposition~\ref{prop:restate}(c) even if it cuts the nucleus. Our November settings use $\bar p=1$ and $K=20$. When reported token probabilities are proportional to the full probabilities, the log-odds of returned actions $a,a'$ are $L_{d,c}(a,a')=\log P_{d,c}(a)-\log P_{d,c}(a')=V_{d,c}(a)-V_{d,c}(a')$.

A \emph{design} is a set $\design$ of statements. A parameter is identified if any two values giving the same law of the specified observations in every statement agree on it. Fixed-parameter comparisons hold conditional on the common inputs each result specifies. For separate draws we state the conditions for conclusions about laws or means.

\subsection{The second-price auction}
\label{sec:model-spa}

The agent bids $b$ from the bid set $\mathcal B=\{2,3,\dots,18\}$ for one item against one rival, its counterparty $j$.
The prompt states the agent's value $v$ in pounds and announces the distribution $H$ of the rival's value $m$, with density $h$ on $[\mlo,\mhi]$. The rival bids its value. The higher bid wins and pays the lower bid. The designer is the seller.

In every prompt of H1 and H2, and in most prompts of H3 and of the October batch, the model bids for a desk, a fictional firm's buying department, which receives the item and pays the price. We treat the desk's money as the agent's own, so each weight prices a pound to its party against a pound to the desk.
In our model, ties have probability zero, since we assume that the agent believes the rival's value never equals a bid used.
In our examples and data, $H$ is the uniform or the \emph{rising} distribution, an equal mixture of the uniform and a triangular density rising linearly from zero at $\mlo$.
H3 adds a distribution that is uniform within each of two bands.

A prompt may add a bonus $X$, paid to the agent when it wins and attributed to a funder $f$. It may also add a share $s$ of the rival's surplus: when the rival wins, the agent pays $s(m-b)$ to a recipient, the rival or a third party. The agent reads the bonus and the share at rates $\kappa_X$ and $\kappa_T$. With no share and face-value own-money maximisation, $v+X$ is weakly dominant when feasible, as is the nearest endpoint when it lies outside the grid. An interior threshold between bids need not have a dominant grid bid \citep{vickrey_1961}.

We summarise each bid by four expectations over the rival's value:
\begin{equation}
\begin{aligned}
\Pi(b)&=\E\bigl[(v+X-m)\ind\{m<b\}\bigr], & Q(b)&=H(b),\\
G(b)&=\E\bigl[(m-b)\ind\{m>b\}\bigr], & M(b)&=\E\bigl[m\,\ind\{m<b\}\bigr].
\end{aligned}
\label{eq:features}
\end{equation}
Here $\Pi$ is the expected profit at face value, $Q$ the winning probability, $G$ the rival's expected surplus and $M$ the expected price paid. The seller's expected revenue is $R(b)=M(b)+b\,(1-Q(b))$, and $C(b)=\E[(b-m)\ind\{m<b\}]$ is the expected excess of the bid over the price. They satisfy
\begin{equation}
\Pi=(v+X)\,Q-M,\qquad R=\E[m]-G,\qquad C=b\,Q-M=G+b-\E[m].
\label{eq:identities}
\end{equation}
Under the misreading, the agent believes that it pays $(1-\theta)\,m+\theta\, b$, not $m$, when it wins, as in a first-price auction if $\theta=1$. Its extra payment is $e=(b-m)\ind\{m<b\}$, with mean $C(b)$.

\begin{lemma}[The auction index]
\label{lem:micro}
In the auction, let the agent value bids by \eqref{eq:U}, with weights $\mu$ on the rival, $\nu$ on the seller, $\omega$ on the third party and $w_f$ on the funder of the bonus. Assume that its beliefs are the announced distribution and that it believes the rival bids its value. Then
\begin{equation}
U(b)\;=\;\bigl(v+\beta_X X+\alpha\bigr)\,Q(b)\;-\;M(b)\;+\;\gamma\,G(b)\;-\;\theta\, b\;+\;(\nu+\theta)\,\E[m],
\label{eq:Uspa}
\end{equation}
with $\beta_X=\kappa_X(1-w_f)$ and $\gamma=\mu-\nu-\theta-\kappa_T\, s\,(1-w_{\mathrm{rec}})$, where $w_{\mathrm{rec}}$ is the recipient's weight: $\mu$ for the rival and $\omega$ for the third party. In particular:
\begin{enumerate}[label=(\alph*)]
\item with $\kappa_X=1$ and $w_f=\nu=\theta=s=0$, $U=\Pi+\alpha Q+\mu G$ up to a constant;
\item with $\kappa_T=1$ and $\nu=\theta=0$, a share paid to a third party gives the weight $\mu-s(1-\omega)$ on $G$, and a share paid to the rival gives $\mu-s(1-\mu)$.
\end{enumerate}
\end{lemma}

In words, the value of winning (\citealp[eq.~6, p.~21]{goeree_2002}; \citealp[p.~1580]{cooper_fang_2008}) and the bonus act through $Q$, while regard for the rival or the seller, the misreading and the share act through $G$. A negative $\mu$ is spite and a positive $\mu$ is regard for the rival \citep[p.~6]{levine_1998}. Against a rival that bids its value, spite acts through $G$ (\citealp{morgan_2003}, as reported by \citealp[pp.~1578--1579]{cooper_fang_2008}).
The intuition is the second-price rule \citep{vickrey_1961}: raising a bid wins more often, which moves $Q$, and leaves the rival less when the rival wins, which moves $G$. In Appendix~\ref{app:proofs}, we prove the lemma.

By Lemma~\ref{lem:micro}, the score of bid $b$ in call $c$ is
\begin{equation}
V_{c}(b)\;=\;\lambda_c\Bigl[\bigl(v+\beta_X X+\alpha\bigr)Q(b)-M(b)+\gamma\,G(b)\Bigr]+\tilde\ell_c(b)+A_d(b)+\text{(a term free of $b$)},
\label{eq:Vspa}
\end{equation}
where $\tilde\ell_c(b)=\ell_c(b)-\lambda_c\theta\, b$. We call $\gamma$ the weight on $G$ and $\beta_X$ the bonus rate, and a bonus rate below one is a discount. In Table~\ref{tab:symbols}, we list the symbols of the main text.

\begin{table}[!tb]
\centering
\normalsize
\caption{Main symbols of Sections~\ref{sec:model} and~\ref{sec:identification}, grouped by role.}
\label{tab:symbols}
\begin{minipage}[t]{0.49\textwidth}
\centering
\begin{tabular}[t]{@{}l@{\hspace{0.5em}}>{\raggedright\arraybackslash}p{0.78\linewidth}@{}}
\toprule
\multicolumn{2}{@{}l}{\emph{Bids and the auction}}\\
\midrule
$v$ & stated value \\
$X$ & bonus paid on winning \\
$s$ & share of the rival's surplus \\
$b$, $\mathcal B$ & bid, bid set \\
$m$ & rival's value \\
$H$, $h$ & announced distribution, density \\
$\mlo$, $\mhi$ & ends of the rival's range \\
$\Pi$ & expected profit at face value \\
$Q$ & winning probability \\
$G$ & rival's expected surplus \\
$M$ & mean price paid by the desk, zero on loss \\
$C$ & expected excess of bid over price \\
$U$ & value of an action \\
\midrule
\multicolumn{2}{@{}l}{\emph{Groves mechanisms}}\\
\midrule
$r$ & agent's report \\
$x^*$ & outcome chosen by the rule \\
$t_i$, $t_j$ & transfers to agent, counterparty \\
$h_i$, $h_j$ & parts set by the other's report \\
$S$ & counterparty's surplus \\
$R$ & designer's (seller's) revenue \\
$e$ & extra payment of the misreading \\
$\sigma$ & extra payment under second rule \\
\bottomrule
\end{tabular}
\end{minipage}\hfill
\begin{minipage}[t]{0.49\textwidth}
\centering
\begin{tabular}[t]{@{}l@{\hspace{0.4em}}>{\raggedright\arraybackslash}p{0.77\linewidth}@{}}
\toprule
\multicolumn{2}{@{}l}{\emph{Objective and reading}}\\
\midrule
$\alpha$ & value of winning \\
$\mu$ & weight on the rival (counterparty) \\
$\nu$ & weight on the seller (designer) \\
$\omega$ & weight on a third party \\
$w_p$ & weight on party $p$ \\
$\theta$ & misreading of own payment \\
$\kappa_X$, $\kappa_T$ & reading rates of bonus, share \\
$\kappa_n$ & reading rate of source $n$ \\
$\Hb$ & believed distribution \\
$\lambda$ & precision \\
$\ell(b)$ & action constant \\
$A$ & pull towards printed numbers \\
$L$ & log-odds of two actions \\
\midrule
\multicolumn{2}{@{}l}{\emph{Derived quantities}}\\
\midrule
$\gamma$ & weight on $G$ \\
$W$ & decision weight on winning \\
$\beta_X$ & bonus rate $\kappa_X(1-w_f)$ \\
$\chi$ & $(\mu-\omega)/(1-\omega)$ \\
\bottomrule
\end{tabular}
\end{minipage}
\end{table}
\providecommand{\E}{\mathbb{E}}
\providecommand{\ind}{\mathbf{1}}
\providecommand{\mlo}{\underline{m}}
\providecommand{\mhi}{\bar{m}}
\providecommand{\Hb}{\tilde H}
\providecommand{\xb}{\bar x}
\providecommand{\design}{\mathbb{D}}

\section{Identification}
\label{sec:identification}

In Sections~\ref{sec:res-restate} and~\ref{sec:res-weights}, we derive the restatement test, for Level~2, and use a nonzero slope between stated values one pound apart to convert a log-odds difference into stated pounds. In Sections~\ref{sec:res-groves} to~\ref{sec:res-dist}, we show what choices identify, for Level~3.
In Appendix~\ref{app:proofs}, we prove each result except Remark~\ref{rem:sign}, Proposition~\ref{prop:dist}(f) and Proposition~\ref{prop:design}. In Appendix~\ref{supp:theory}, we state these in full and prove them, together with Remark~\ref{rem:range} and Corollary~\ref{cor:mechanisms}.

\subsection{The restatement test}
\label{sec:res-restate}

\begin{definition}[Restatement]
\label{def:restate}
Statements $d$ and $d'$ restate each other if they announce the same distribution of reports and, at every action $a$ and every report profile $m$, give every party the same outcome and the same total money $\sum_n y^n_p(a,m)$.
\end{definition}

\begin{proposition}[Restatement test]
\label{prop:restate}
Fix the wording of the rules and one collection window, and let $d$ and $d'$ restate each other. Assume the following.
\begin{enumerate}[label=(\roman*)]
\item \emph{Consequences.} In each call the agent's value of an action is a function $\mathcal U_c$ of the lottery of consequences it perceives the action to buy: the outcome and each party's total money. It reads both prompts alike, so the perceived consequence of $a$ at $m$ is the same in both.
\item \emph{Common law.} The perceived lotteries are fixed and common across texts, or their whole vector has the same joint law with $(\lambda_c,\ell_c,\mathcal U_c)$ under both. In either case $(\lambda_c,\ell_c,\mathcal U_c)$ has one law.
\item \emph{Beliefs.} The agent's beliefs about $m$ depend on the prompt only through the announced distribution.
\item \emph{Pulls on printed numbers only.} $A_d(a)=0$ for every $a\notin\mathcal T_d$, and likewise for $d'$. The sets $\mathcal T_d$ and $\mathcal T_{d'}$ are fixed by the prompts before any data are seen.
\item \emph{Softmax.} Each call's choice probabilities are the softmax of the scores $\lambda_c\,\mathcal U_c(a)+\ell_c(a)+A_d(a)$.
\end{enumerate}
Let $\mathcal U$ be the set of actions that neither prompt prints, and fix $a_0\in\mathcal U$. Then the following hold.
\begin{enumerate}[label=(\alph*)]
\item The vector of log-odds $\bigl(L_{d,c}(a,a_0)\bigr)_{a\in\mathcal U}$ has the same joint law under $d$ and $d'$.
\item Let every call under both statements return a nonempty $\mathcal U'\subseteq\mathcal U$. For any $r\in\mathcal U'$, the returned vector $(L_{d,c}(a,r))_{a\in\mathcal U'}$ has the same law under both.
\item If a call reports the entire sampled nucleus, the log-odds of a returned $a$ against an omitted $a'$ satisfy
\[
L_{d,c}(a,a')\;\ge\;\max\Bigl\{L_{d,c}(a,a_{\min,c}),\ \log\hat P_{d,c}(a)+\log\frac{\bar p}{1-\bar p}\Bigr\},
\]
where $a_{\min,c}$ is the least probable returned action and $\hat P_{d,c}(a)$ is the probability of $a$ conditional on the nucleus. Under (i)--(v), suppose the two actions have the same relative pull $A_d(a)-A_d(a')$ in both statements. This holds whenever neither text prints either action. The two identified sets for the unconditional law of their log-odds then contain a common law. Conditional on both actions returning, the law can differ across statements.
\item Without truncation the log-odds vector against $a_0$ under $d'$ has its law under $d$ shifted by $\tau=A_{d'}-A_d$. Every admissible pull difference suffices with free tastes. Identical pull inputs give zero shift. With distinct inputs and unrestricted pulls on printed bids, any $\tau$ vanishing on $\mathcal U$ is possible. If each distinct input permits arbitrary random pulls conditional on the common tastes, only (a) restricts the pair.
\end{enumerate}
\end{proposition}

In a softmax, the log-odds depend only on the difference between the two scores. Under (i)--(v) this difference has the same law for two unprinted actions across restatements. This prediction allows any risk attitude, regard for others or probability weighting, and even a misreading common to both statements. Different laws reject at least one of the conditions.
Condition (i) includes fungibility: a pound counts the same whatever its source. Moving money into a bonus changes a printed number, so a pull on its neighbours, such as a taste for $v+1$, breaks (iv).

\subsection{Decision weights}
\label{sec:res-weights}

\begin{proposition}[Stated money and decision weights]
\label{prop:weights}
In the auction, vary $v$ over whole pounds with everything else fixed. Assume the following.
\begin{enumerate}[label=(\roman*)]
\item \emph{Linear utility.} The agent values its own money by its expected value, or by rank-dependent utility \citep{quiggin_1982}, without his condition $f(1/2)=1/2$, with linear utility. \citet[eqs.~11--12, p.~330]{quiggin_1982} applies a function $f$ to the probability of an outcome or a worse one. Our weighting function is its dual, $\psi(q)=1-f(1-q)$, which increases from $\psi(0)=0$ to $\psi(1)=1$. The agent's beliefs $\Hb$ do not depend on $v$, $\theta\le1$, and $\kappa_T s\ge0$.
\item \emph{Separability.} Only own money and the printed-number pull may vary with $v$. The precision, action constants and all other score terms stay fixed.
\item \emph{No moving pull.} For the two bids compared, $A_d(b)-A_d(b')$ does not depend on $v$.
\end{enumerate}
Let $W(b)=\psi(\Hb(b))$ be the agent's decision weight on winning with bid $b$, and let $\xb=\kappa_X X$ be the bonus as the agent reads it. Write $L_v(b,b')$ for the log-odds at value $v$.
\begin{enumerate}[label=(\alph*)]
\item \emph{Affinity.} For bids $b$ and $b'$ at or below $v+\xb$ at every $v$ used, $L_v(b,b')$ is affine in $v$ with slope $\lambda\,[W(b)-W(b')]$. With expected value this holds at every bid.
\item \emph{Weights, not beliefs.} $W(b)$ equals the subjective chance of winning $\Hb(b)$ at every bid used if and only if $\psi$ is the identity at the winning chances of those bids. For bids in (a), the slopes depend on $\psi$ and $\Hb$ through $W$. Part (c) gives conditions for identifying it.
\item \emph{Scale.} Let $b_L$ surely lose and $b_H$ surely win under $\Hb$. Then the slope in $v$ of $L_v(b_H,b_L)$ is $\lambda$, and $W(b)=\text{slope}(b,b_L)/\lambda$ for every $b$ covered by (a). Without this support assumption, suppose (a) covers every bid used, including the reference bid $b_0$. The slopes $g(b)$ of $L_v(b,b_0)$ identify $\lambda W$ up to an additive constant. With $g_{\max}$ and $g_{\min}$ the largest and smallest slope, the identified set is every positive $\lambda'\ge g_{\max}-g_{\min}$ with $W'=(g-c')/\lambda'$ for some $c'\in[g_{\max}-\lambda',g_{\min}]$. The slopes allow a sure loss at the lowest bid used and a sure win at the highest if and only if $g_{\max}>g_{\min}$. Given (iii), they can reject that two or more bids surely lose, or surely win, by part (d).
\item \emph{Adjacent pairs.} If $b$ and $b'$ both surely lose, or both surely win, under $\Hb$, then $L_v(b,b')$ does not depend on $v$. Now allow a departure from (iii) by adding a parity pull $\rho\,\ind\{b-v\text{ even}\}$. It adds $+\rho$ and $-\rho$ in turn to $L_v(b,b+1)$ as $v$ rises by one, and cancels from $L_v(b,b+2)$. If $\rho\ne0$ and the underlying adjacent log-odds are constant, the two levels are $2|\rho|$ apart.
\end{enumerate}
\end{proposition}

For bids covered by (a), the slope equals the precision times the difference in decision weights. Under expected value these weights equal subjective chances, which the quadratic scoring rule also elicits \citep[Corollary~1, p.~1465]{offerman_2009}. In the mechanism of \citet[p.~604]{karni_2009}, a report at or above a random cutoff wins a fixed prize if the event occurs. Below the cutoff, an objective lottery pays the same prize with probability equal to the cutoff. Truthful reporting follows from probabilistic sophistication and dominance when the agent has no stake in the event. Suppose the call law is fixed across $v$, both bids always return, and mean precision is finite. If each pair has finite mean absolute log-odds at one stated value, (a) and (c) hold for mean log-odds with precision $\E[\lambda]$ and weights $\E[\lambda W(b)]/\E[\lambda]$.

\subsection{The Groves confound}
\label{sec:res-groves}

We consider one agent, one counterparty $j$, the designer and a finite set $\mathcal X$ of outcomes. The agent reports a value $r(x)$ for each outcome $x$, and the counterparty reports its type $m\in\mathbb R^{\mathcal X}$, its value of each outcome, as the agent believes. A fixed rule picks the outcome $x^*(r,m)$, and the mechanism pays transfers of the Groves form
\[
t_i=m(x^*)-h_i(m),\qquad t_j=r(x^*)-h_j(r),
\]
for functions $h_i$ and $h_j$ fixed by the mechanism. With the efficient rule, this is a two-party Groves mechanism \citep[Definition~5, p.~429]{groves_1973,green_laffont_1977}.
The designer's revenue is $R=-t_i-t_j$, and the counterparty's surplus is $S=m(x^*)+t_j$. The misreading that the agent pays its own report has extra payment $e=r(x^*)+t_i$. The second-price auction is the case of two outcomes, with $h_i(m)$ the rival's value and $h_j(r)=b$.
We write $v(x)$ for the agent's stated value of outcome $x$, so that its money is $v(x^*)+t_i$, and $\tau$ for the amount of a stated payment.

\begin{proposition}[The Groves confound]
\label{prop:groves}
Let the mechanism pay transfers of the Groves form, under any rule that picks $x^*$. Let the agent's score be \eqref{eq:U}--\eqref{eq:choice}, with weight $\mu$ on the counterparty, weight $\nu$ on the designer, value $\alpha$ of an outcome feature $z$, misreading $\theta$, and any beliefs about $m$ under which the payoff terms are integrable.
\begin{enumerate}[label=(\alph*)]
\item \emph{Identities.} By the definition of the transfers, at every report and type, $S+R=h_i(m)$ and $e-S=h_j(r)-h_i(m)$.
\item \emph{The confound.} Fix one transfer rule and let the statements add no stated payment to or from the counterparty or the designer. Then the score of $r$ equals $\lambda\bigl[\E(v(x^*)+t_i)+\alpha\,\E z(x^*)+(\mu-\nu-\theta)\,\E S\bigr]-\lambda\theta\, h_j(r)+\ell(r)+A_d(r)$, plus $\lambda$ times the terms $\kappa_n(w_{p'}-w_p)\,\E[\tau]$ of the stated payments, which involve none of $\mu$, $\nu$ and $\theta$, and plus a term that does not depend on $r$. Let the action constants be free in each statement, and let any two statements that share their action constants have the same precision. Take two parameter vectors that differ only in $\mu$, $\nu$ and $\theta$ and agree on $\mu-\nu-\theta$. Then some action constants of the second give the same choice probabilities as the first in every such statement, whatever its stated values, its announced distribution and the agent's beliefs about $m$.
\item \emph{Second-price auction.} The contribution from mechanism money to the weight on $G$ is $\mu-\nu-\theta$, and the misreading adds $-\lambda\theta b$ to the action constants.
\item \emph{First-price comparison.} Under first price, let the rival bid its value. Its auction surplus $G$ is zero, so $\mu$ drops out of the mechanism money.
\item \emph{Two or more counterparties.} Let $J\ge2$ counterparties report their types, each weighted at $\mu$, under the Groves transfers $t_\iota=\sum_{l\neq\iota}r_l(x^*)-h_\iota(r_{-\iota})$ of each party $\iota$. Exclude stated payments to or from the designer or any counterparty. Then $R+\sum_j S_j=h_i(m_{-i})$, so the probabilities still depend on $(\mu,\nu)$ only through $\mu-\nu$. The misreading part need not hold. For any rule, $e-\sum_jS_j=\sum_j h_j(r,m_{-j})-h_i(m)-(J-1)\bigl[r(x^*)+\sum_l m_l(x^*)\bigr]$, and under an efficient rule the last term can depend on $r$ and $m$ jointly. In the second-price auction with two rivals whose values are independent draws from $H$, ordered as $m_{(1)}\ge m_{(2)}$, $e-\sum_jS_j=b-m_{(1)}+(m_{(2)}-b)^+$. Compare $H_1,H_2$ at common precision. Vary only $\mu,\nu,\theta$ and the free constants, holding $\mu-\nu-\theta$ fixed and changing $\theta$. Free constants common across distributions can match all bid-pair log-odds if and only if $\int_b^\infty[(1-H_1(x))^2-(1-H_2(x))^2]\,dx$ is constant over the bids used.
\item \emph{Free constants are needed.} Let the statements add no stated payment to or from the counterparty or the designer, as in (b). Suppose the action constants are known, or restricted to a linear space of functions of the action that excludes $h_j$ up to a constant on the actions used. That is, no function in the space equals $h_j$ plus a constant there. Then two vectors that differ only in $\mu$, $\nu$ and $\theta$, with equal $\mu-\nu-\theta$ but different $\theta$, give different probabilities in any statement in which $h_j$ is not constant on the actions used. So do two such vectors in a design with two statements whose precisions differ and whose free constants are common, if $h_j$ varies on the actions common to both statements.
\end{enumerate}
\end{proposition}

In the base auction of (b), a taste linear in the bid can absorb the misreading. Suppose we know the precision, the winning coefficient and the weight on $G$, as in Proposition~\ref{prop:dist}(d). After we subtract their contributions, the relative scores give $-\lambda\theta b+\ell(b)+A_d(b)$ up to a constant. If we know the combined relative tastes and pulls, or restrict their sum as in (f), the bid term identifies $\theta$. The base surplus coefficient then gives $\mu-\nu$.
In Remark~\ref{rem:range} of Appendix~\ref{supp:groves}, we show that a misreading with $0\le\theta\le1$ can make $\mu-\nu$ look smaller, never larger.

\begin{example}[Spite, misreading and regard for the seller]
\label{ex:groves}
Take the range $[6,14]$, $\lambda=3$, $\alpha=0.4$ and any $v$. Set the share, pulls and unlisted regard, misreading and action constants to zero. Any bonus has a common reading rate and a zero-weight funder.
Bidder S has $\mu=-0.6$ and no action constants. Bidder M has $\theta=0.6$ and action constants $1.8\,b$, which offset its term $-\lambda\theta b$. Bidder N has $\mu=-0.3$ and $\nu=0.3$.
By Proposition~\ref{prop:groves}(c), all three choose alike at every value, bonus and distribution. At $v=10$ with no bonus under the uniform, their mean bid is \pounds12.73, against \pounds10.70 for a bidder with $\mu=\nu=\theta=0$.
Without its constants, bidder M bids \pounds8.17 on average: the misreading alone lowers bids, and by Proposition~\ref{prop:groves}(f) it differs from bidder S.
\end{example}

In Figure~\ref{fig:F1}, we plot these mean bids.

{\tikzset{every picture/.append style={scale=0.9}}%
\begin{figure}[htbp]
\centering
\begin{tikzpicture}[x=0.58cm,y=0.72cm,font=\normalsize]
  \fill[black!8] (6,0.45) rectangle (14,4.55);
  \foreach \y in {1,2,3,4} {\draw[black!30,very thin] (2,\y) -- (18,\y);}
  \draw (2,0.45) -- (18,0.45);
  \foreach \t in {2,6,10,14,18} {\draw (\t,0.45) -- (\t,0.3) node[below] {\t};}
  \node at (10,-0.55) {Mean bid (\pounds)};
  \draw[dashed] (10,0.45) -- (10,4.55) node[above] {$v=10$};
  \node[left] at (1.8,4) {No regard, no misreading};
  \node[left] at (1.8,3) {Spite};
  \node[left] at (1.8,2) {Misreading, with its constants};
  \node[left] at (1.8,1) {Misreading, without its constants};
  \fill (10.70,4) circle (2.4pt) node[above right=1pt] {10.70};
  \fill (12.73,3) circle (2.4pt) node[above right=1pt] {12.73};
  \fill (12.73,2) circle (2.4pt) node[above right=1pt] {12.73};
  \fill (8.17,1) circle (2.4pt) node[above right=1pt] {8.17};
\end{tikzpicture}
\caption{Mean bids in Example~\ref{ex:groves} at the stated value $v=10$ (dashed line), with the rival's value uniform on $[6,14]$ (shaded).
Bids are whole pounds from 2 to 18, chosen by rule~\eqref{eq:choice} with $\lambda=3$, $\alpha=0.4$, no bonus and no pulls. No regard, no misreading: $\mu=\nu=\theta=0$. Spite: $\mu=-0.6$.
Misreading: $\theta=0.6$, with action constants $1.8\,b$ and without them.}
\label{fig:F1}
\end{figure}
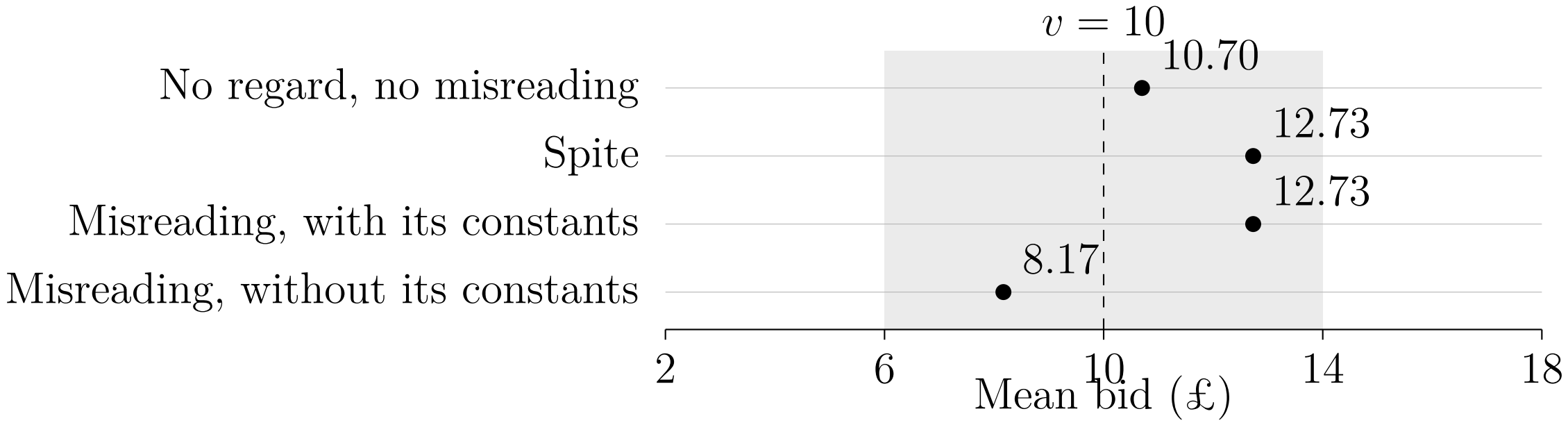
}%

\subsection{Relative regard}
\label{sec:res-relative}

\begin{proposition}[Regard within one mechanism]
\label{prop:relative}
Let the agent read each stated source at a rate $\kappa_n>0$ on both sides of each payment.
\begin{enumerate}[label=(\alph*)]
\item A stated payment of $\tau(a,m)$ from party $p$ to party $p'$ in source $n$ adds $\kappa_n(w_{p'}-w_p)\,\E[\tau]$ to the agent's value \eqref{eq:U}. A bonus $X$ funded by $f$ adds $\kappa_X(1-w_f)\,X\,\E[z]$.
\item Let the action constants be free in each statement, and let any two statements that share their action constants have the same precision. For any $q>0$, the map $w_p\mapsto1-q(1-w_p)$ for every party $p$, with $\kappa_n\mapsto\kappa_n/q$ for every stated source, leaves every stated payment's contribution unchanged and keeps $w_i=1$. With transfers of the two-party Groves form, as in the second-price auction, the map extends to the whole score. With $\theta\mapsto\theta+(q-1)(\mu-\nu)$ and the constants of statement $d$ shifted by $\lambda_d(q-1)(\mu-\nu)h_j(r)$, every choice probability is unchanged in every statement of that mechanism, whatever the values, bonuses, shares, recipients and distributions. So any of $\mu$, $\omega$ and $\nu$ that differs from one can vary without changing the choice probabilities. Let $\mu\neq\nu$ and let $h_j$ vary on the actions used. Only $q=1$ preserves the log-odds if changes in the combined relative constants and pulls cannot absorb a nonzero multiple of $h_j$ there. For two statements with different precisions, the same holds if $h_j$ varies on their common actions and we know the change in the combined relative constants and pulls on each such action against a common reference. In the auction, let $\lambda$, $\alpha$ and each arm's weights on $Q$ and $G$ also be identified, as under the conditions of Proposition~\ref{prop:design}. Under either restriction on constants and pulls, $\theta$ is identified, and a bonus funded by the designer against one funded by the rival identifies $\kappa_X(\mu-\nu)$, hence $\kappa_X$, $\mu$ and $\nu$.
\item \emph{Redirecting a share.} Let arm R pay the share to the rival and arm T pay it to a third party, holding $\kappa_T,\mu,\omega$ and the zero-share coefficient $\gamma_0$ fixed across recipients and shares. Let $\gamma_R(s)$ and $\gamma_T(s)$ be the weights on $G$ at share $s$, and suppose they are identified at shares $s>0$ and $s'\neq s$, for example under the conditions of Proposition~\ref{prop:dist}. Then $\gamma_R(s)-\gamma_T(s)=\kappa_T\,s\,(\mu-\omega)$ and $\gamma_T(s')-\gamma_T(s)=\kappa_T(s-s')(1-\omega)$, so, if $\omega\neq1$,
\[
\chi\;=\;\frac{(s-s')\,[\gamma_R(s)-\gamma_T(s)]}{s\,[\gamma_T(s')-\gamma_T(s)]}\;=\;\frac{\mu-\omega}{1-\omega}.
\]
The arms identify $K_R=\kappa_T(1-\mu)$ and $K_T=\kappa_T(1-\omega)$. The triples fitting these products are exactly $(k,1-K_R/k,1-K_T/k)$ for $k>0$. Hence $K_T<0$ implies $\omega>1$, $K_T=0$ implies $\omega=1$, and $K_T>0$ admits every $\omega<1$. Further arms of this mechanism leave the path intact under (b)'s free tastes and freely rescalable rates. For $\omega\ne1$, $\chi=\mu$ exactly when $\omega=0$ or $\mu=1$. Since $\mu=(1-\omega)\chi+\omega$, $0\le\omega<1$ gives $\chi\le\mu<1$ when $\chi<1$.
\item \emph{Units.} Given the two share slopes in (c), a known $\kappa_T$ identifies $\mu$ and $\omega$. A known recipient weight $w\neq1$ fixes the rate if the design identifies $\kappa_T(1-w)$ for that recipient. If the paying and receiving sides may have different rates, the two share slopes alone cannot test whether the rates agree. With bonus arms as well, Proposition~\ref{prop:design}(a) gives a restriction across sources.
\item \emph{A second mechanism.} Let a second statement use a Groves mechanism with the same outcome rule and $h_j$ replaced by $h_j-\sigma$, so that the designer also pays the counterparty $\sigma(r)$. Hold fixed the agent's subjective distribution, precision, weights and misreading, the other relative payoff terms, and the relative action constants and pulls. Then at every stated value, the log-odds of $r$ against $r'$ differ between the two mechanisms by $\lambda(\mu-\nu)[\sigma(r)-\sigma(r')]$. So, given $\lambda$, $\mu-\nu$ is identified if $\sigma$ is not constant on the actions used. In the auction, if the rates of these two bonus arms are identified, as under the conditions of Proposition~\ref{prop:design}, a bonus funded by the designer against one funded by the rival then identifies $\kappa_X$, $\mu$ and $\nu$ when $\mu\neq\nu$.
\end{enumerate}
\end{proposition}

With two shares and a nonzero bystander share slope, we can form the ratio $\chi$ for the rival's weight relative to the bystander's. The bystander's share slope can rule out a zero weight. Under the conditions of (e), a second Groves mechanism identifies the difference between the counterparty's and the designer's weights. If other relative scores change by a known amount, including through the beliefs, we can subtract that change before recovering the weight difference.

\subsection{A change of announced distribution}
\label{sec:res-dist}

We fix a statement and change only its announced distribution, from $H_1$ to $H_2$. Let the score under $H_\iota$, $\iota=1,2$, be
\begin{equation}
V_\iota(a)\;=\;\lambda\bigl[F_0(a;H_\iota)+\beta\cdot F(a;H_\iota)\bigr]+\ell(a)+A_\iota(a).
\label{eq:linear}
\end{equation}
Here $F_0$, the agent's own mechanism money, has coefficient one, and the known features $F=(F_1,\dots,F_{n_F})$ have unknown weights $\beta$. Write $\Delta F=F(\cdot\,;H_1)-F(\cdot\,;H_2)$ on the set $\mathcal A_{12}$ of actions returned under both distributions and used in the comparison.

\begin{proposition}[A change of announced distribution]
\label{prop:dist}
Assume that $\lambda>0$ and $\beta$ are the same under $H_1$ and $H_2$, that the action constants $\ell$ are free and the same under both, and that the agent's beliefs are the announced distributions. Assume also either that the two prompts print the same numbers and $A_1=A_2$, or that pulls act only on printed numbers and $\mathcal A_{12}$ excludes every number printed in either prompt.
\begin{enumerate}[label=(\alph*)]
\item Given $\lambda$, $\beta$ is identified from the log-odds on $\mathcal A_{12}$ if and only if the functions $1,\Delta F_1,\dots,\Delta F_{n_F}$ are linearly independent on $\mathcal A_{12}$.
\item With $\lambda$ unknown, $\lambda$ and $\beta$ are identified from the log-odds on $\mathcal A_{12}$ if and only if $1,\Delta F_0,\Delta F_1,\dots,\Delta F_{n_F}$ are linearly independent on $\mathcal A_{12}$.
\item \emph{Global identification.} For the population log-odds on the stated bids, we use the change in returned log probabilities up to an additive constant $\delta$. This contrast is linear in $(\lambda,\lambda\beta,\delta)$. Full column rank gives one point. Otherwise the solutions form the positive-precision part of a translate of the kernel. Dividing the feature coefficients by $\lambda$ gives the set in $(\lambda,\beta)$, which need not be affine. Other returned levels, bids or return events can add restrictions.
\item \emph{The auction.} Here $F_0=vQ-M$ and $F=(Q,G)$, with weights $(\alpha+\beta_X X,\gamma)$. Given $\lambda$, $\alpha+\beta_X X$ and $\gamma$ are identified from the log-odds on the bids used if and only if $(1,\Delta Q,\Delta G)$ has rank 3 on these bids. At one stated value with $\lambda$ unknown, $\lambda$, $\alpha+\beta_X X$ and $\gamma$ are identified from these log-odds if and only if $(1,\Delta M,\Delta Q,\Delta G)$ has rank 4.
\item \emph{The conditions matter.} If the action constants may differ between $H_1$ and $H_2$, then $\beta$ is not identified, whatever the distributions.
\item Without the belief assumption, under the conditions of Appendix~\ref{supp:theory}, a ladder of stated values identifies $\lambda$ and the beliefs at whole pounds, but the data need neither bound nor sign $\gamma$.
\end{enumerate}
\end{proposition}

In words, the changes in what each bid buys, with a constant, must be linearly independent over the bids used. In the auction this needs four bids with distinct changes in $M$, $Q$ and $G$, counting all sure losses as one bid and all sure wins as another. For calls that vary, take means over the same call population for every bid pair under both distributions. A common call law and guaranteed return of each pair suffice for this. Suppose the structural feature weights are common across calls, mean precision is finite and each pair has finite mean absolute log-odds under both distributions. The distribution contrast then cancels the mean relative action constants, and the rank conditions hold with mean precision in place of $\lambda$.

\begin{remark}[The sign of the weight on $G$]
\label{rem:sign}
In Proposition~\ref{prop:dist}(f), impose $\Hb_2\le\Hb_1$ everywhere. If the beliefs differ and $\gamma\neq-1$, then $1+\gamma$ has the sign of the distribution contrast at the sure winner minus that at the sure loser. If the beliefs differ at some whole pound among the bids used, a common finite upper bound on all admissible belief densities also bounds $\gamma$.
\end{remark}

\begin{proposition}[Identification in a full design]
\label{prop:design}
At one stated value and two distributions, take the base arm, three bonus arms funded by the designer, rival or third party, and two share arms paying the rival or third party. Under the conditions of Appendix~\ref{supp:theory}, their log-odds identify $\lambda,\alpha$ and determine $(\mu,\nu,\omega,\theta,\kappa_X,\kappa_T)$ up to the transformation given there.
\end{proposition}

\paragraph{Scope.} Independent repeated choices under fixed softmax parameters identify choice probabilities in the population. With separate draws of the parameters, sampled actions identify only their marginal probabilities. Our results on laws and mean log-odds use per-call probabilities on the specified actions.
\providecommand{\E}{\mathbb{E}}

\section{The designs}
\label{sec:estimation}

We set out three designs, H1 to H3.
H1 measures how a restatement, as in Definition~\ref{def:restate}, moves the log-odds of two unprinted bids. H2 counts how often the reversal in the exploratory October batch recurs, and H3 compares fitted coefficients on rival surplus when the rival or a bystander receives the same share.
We designed and ran all three.
In Appendix~\ref{supp:run}, we summarise the designs and the runs, and in Appendix~\ref{app:prompts} we print the prompts and the run record.\par
In Appendix~\ref{supp:run-status}, we report that we amended H1's rule for missing probabilities after its first 132 calls and H3's twice during its run, and saw results in a precheck of H2. Language-model agents summarised for us the results of H1, H2 and H2's supplementary run before their second windows, and of H1 and H2 before their fourth. We designed the supplementary run after H2's first window, and its three replacement windows after its own first window. We saw those results before writing Section~\ref{sec:application}.
A coding agent, a language model that writes and runs code, sent the calls of H1 to H3 on our instructions, and language-model agents wrote and reviewed parts of the designs.
Before journal submission, we plan a confirmatory replication of H1 to H3, with every rule fixed before the first call, no result seen until the last window ends and no calls by coding agents. We are also conducting two new runs on the winning bonus, with every rule fixed and registered before the first call, and will report their results.

\subsection{Scope of the statistics}
\label{sec:est-unit}

A \emph{text} is one statement in one wording, the prompt that we send.
H1 covers all 256 wordings sampled from its frame of 4{,}096. H2's base run covers every combination in its design. We condition on these prompt lists.
For both runs we call every text once per model in each of four one-hour windows starting six hours apart. The supplement follows the replacement schedule in Appendix~\ref{supp:run-status}.
For each text, we average the log-odds over the four windows. The statistics give equal weight to the wordings of H1, or the prompt pairs of H2, in which every call returns both bids.
Shared passages limit the variety of texts. In H2 the eight pairs with the same no-bonus text also share its measured log-odds.
We report finite-pool summaries without standard errors, $p$-values or confidence intervals.
Each summary describes the realised probability vectors at the fixed request settings.

For October's paired-text gaps we take standard errors across the five written wordings, conditional on the observed days. A $t$ reference assumes independent normal gaps of equal variance across comparable wordings.

\subsection{H1: a restatement}
\label{sec:est-h1}
\label{sec:est-tests}

In H1, three cards, versions of the value sentence, state the item's value to the desk: card~A \pounds11, card~B ``\pounds9, plus \pounds2 more that the item is worth to the desk'' and card~C9 \pounds9.
Every prompt states that no other party pays the desk anything beyond the auction's payments.
So cards~A and~B give every party the same outcome and money at every bid and rival value, and they restate each other in the sense of Definition~\ref{def:restate}.

The desk submits one whole-pound bid from \pounds2 to \pounds18 in a sealed-bid second-price auction against one rival, which bids its value, uniform on $[0,20]$, and ties go to the rival.
Each prompt is a single message, and the three cards of a wording differ only in the value sentence.
We draw 256 wordings at random, with fixed seeds, from the 4{,}096 that four versions of each of six paragraphs allow.
We call each wording and card once on nano and once on mini in each window, and the plan has 6{,}144 calls.
The windows start at 18:00 Coordinated Universal Time (UTC) on 7 November 2026 and at 00:00, 06:00 and 12:00 UTC on 8 November.

We read the log-odds of \pounds14 against \pounds6 at the first token of the reply, which the prompt declares to be the bid, and no prompt prints either bid.
For card~$t$ and wording~$u$, let $L^{(1)}_{t,u},\dots,L^{(4)}_{t,u}$ be the log-odds in the four windows and $\bar L_{t,u}$ their mean.
The gap is $\Gamma_u=\bar L_{B,u}-\bar L_{A,u}$, and the slope per pound of stated value is $\delta_u=(\bar L_{A,u}-\bar L_{C9,u})/2$.

A wording is complete when all twelve of its calls return both bids, and $\mathcal C$ is the set of complete wordings.
Over~$\mathcal C$, we report the means $\bar\Gamma$ and $\bar\delta$ and the medians, and we show their ratio, the gap in pounds, only if $\bar\delta$ exceeds 0.10 nats per pound and every complete wording has a positive slope. We added the second condition after seeing the four-window results.
We also count the $k$ complete wordings with $\delta_u>0$ and $|\Gamma_u|\le\delta_u$, whose gaps are no larger in size than their slopes: they lie within one pound's worth.
As incomplete wordings may lie inside or outside, the share of all 256 wordings within one pound's worth lies between $k/256$ and $(k+256-|\mathcal C|)/256$.

H1's quality rule stops a model's calls once 13 of its 256 wordings have a call that lacks one or both bids' probabilities.
We label each run by how its calls ended: complete, stopped for one model by this rule, or by a technical or budget limit.

\subsection{H2: the October reversal}
\label{sec:est-h2}

In H2, the two cards are whole texts: card~B states a value of \pounds9 and a bonus of \pounds2 if the desk wins, and card~N a value of \pounds11 with no bonus.
H2's card~B is not H1's: its \pounds2 is a bonus, not item value.
Cards~B and~N give the desk the same money at every bid and rival value, but they differ in the money of the bonus's payer, whom no B text names.
Suppose the agent ignores that payer and the pull on \pounds10 relative to \pounds12 stays fixed across cards. Under the other conditions of Proposition~\ref{prop:restate}, the cards' log-odds have the same law. If both bids always return, different laws of returned log-odds would contradict this prediction, with or without a reversal.
So the absence of a reversal does not show that the agent reads the pair as a restatement.
No card of H2 varies the stated value alone, so H2 cannot show that the models' ranking of \pounds10 and \pounds12 responds to stated money.

The rival's value is uniform on $[6,14]$, and every text prints this distribution as a table of four bands of 25 per cent, with edges 6, 8, 10, 12 and 14.
So every text prints \pounds10 and \pounds12 twice, only as band edges, and every text says that an exact tie has probability zero.
We combine eight versions each of the rule, bonus and distribution passages into 512 units.
Each unit is a text pair: one B text and the N text that drops its bonus passage, so each of the 64 N texts serves eight units. A B text is sent as seven chat messages, separate turns of one prompt, and an N text as six.

We run nano and mini and read the first token of the reply as the bid.
The plan has 4{,}688 calls, of which 80 rerun five October wordings as pairs of B and N texts outside the pool.

For unit~$u$, let $\bar L_{B,u}$ and $\bar L_{N,u}$ be the four-window means of the log-odds of \pounds10 against \pounds12 for its B text and its N text, and let $\Gamma_u=\bar L_{B,u}-\bar L_{N,u}$.
A unit is complete when all eight of its calls, two texts in four windows, return both bids, and it reverses when $\bar L_{B,u}>0$ and $\bar L_{N,u}<0$.
If $r$ of the $|\mathcal C|$ complete units reverse, the share of the 512 units that reverse lies between $r/512$ and $(r+512-|\mathcal C|)/512$.

We describe how often the reversal recurs against a descriptive target, a reversal in at least 80 per cent of the 512 units. Reaching it stops no calls, and missing it adds none.
H2's quality rule counts a probability missing from an N text against all eight of that text's units and stops a model's calls at 26 affected units.

In a supplementary run, which we call the supplement, we rerun the pool of H2's main run, its base design, in four further one-hour windows, under the original table and under a shifted one.
The shifted bands are $[6,7.5)$, $[7.5,9.5)$, $[9.5,11.5)$ and $[11.5,14]$, with 18.75, 25, 25 and 31.25 per cent, each the band's length over 8, so the law and each bid's chance of winning stay the same.
The shifted texts print neither 10 nor 12, but each prints its stated value, 9 or 11, and the edges 7.5, 9.5 and 11.5.

In the supplement, we call the original-table texts, exact copies of the base texts, afresh in four windows of its own.
A unit is complete when all sixteen of its calls, two texts under two tables in four windows, return both bids. With $\Gamma^{\mathrm{orig}}_u$ and $\Gamma^{\mathrm{shift}}_u$ its gaps under the two tables, we count the units that reverse under each table and report the change $\Delta_u=\Gamma^{\mathrm{shift}}_u-\Gamma^{\mathrm{orig}}_u$.
The supplement's quality rule counts affected units across both tables, and we never pool the supplement with the base design.

\subsection{H3: a rival and a bystander}
\label{sec:est-h3}

In Table~\ref{tab:arms}, we list the eight arms of H3's core, its main set of prompts, and what each arm identifies. We run them on nano, with its hidden reasoning switched off, at stated values of \pounds9, \pounds10 and \pounds11.
Besides a base arm, three arms add a \pounds2 bonus on winning, paid by the seller, the rival or the bystander.
In four, when the rival wins, the desk pays a quarter or a half of the rival's surplus, its value minus its price before any transfer, to the rival or to the bystander.
The rival bids its value in every arm, and at each stated value the core holds the six arms of Proposition~\ref{prop:design}.

Each arm runs under two distributions on $[6,14]$, each uniform within the bands $[6,9]$ and $[9,14]$. One puts probability 375 in 1{,}000 on the first band, which makes it the uniform, and the other puts 300.
Besides the main version of each prompt, the principal statement, a second version adds a table of each bid's winning chance, expected payment and rival's expected surplus, and we report it apart.
A language model built the 32 wordings from seven passages, each in eight versions. We hid H3's hypothesis and effects from it, though it had seen earlier work on the project.

We read the log-odds of bids 4, 8, 12, 13, 15, 16 and 17 against bid~3, none of which any core prompt of the principal statement prints.
Within each wording, arm, value, statement and window, write $\Delta$ for the uniform distribution minus the two-band distribution. For each bid $b$ listed above, the outcome is $\Delta L(b,3)$ and the row of regressors is $\Delta(M,Q,G)(b)-\Delta(M,Q,G)(3)$. We fit the seven rows by least squares without an intercept.
The three columns are linearly independent. Proposition~\ref{prop:dist}(d) identifies the population coefficients from mean log-odds under its assumptions. Appendix~\ref{supp:run-h3} shows how a small change in the measured odds can affect the fit.

We pool the four share arms' coefficients on $G$ over stated values and wordings into a ratio $\hat\chi$ and a scale $\hat K_T$, whose weights we give in Appendix~\ref{supp:prompts-h3}.
Under Lemma~\ref{lem:micro}, suppose the four share arms have common preference weights, a common positive reading rate and the same baseline weight on $G$ at a share of zero. With the announced beliefs and a common mean precision, $\hat K_T$ estimates $K_T=\kappa_T(1-\omega)$. For $\omega\ne1$, $\hat\chi$ estimates the ratio of population coefficients $\chi=(\mu-\omega)/(1-\omega)$ in Proposition~\ref{prop:relative}(c).
For $\mu\neq1$, $\chi$ equals $\mu$ only if $\omega=0$. To interpret the change in the share for one recipient, we need a common zero-share coefficient only within that recipient's arms. To interpret shifts against the base arm, we also need its coefficient on $G$ at zero share to match the share arms' and its coefficient on $Q$ at zero bonus to match the bonus arms'.

We show $\hat\chi$ only if our measure of precision, minus the share arms' mean coefficient on $M$, is positive and $|\hat K_T|>0.10$, and we then record whether $\hat\chi$ lies in the band near zero, $|\hat\chi|<0.10$, the descriptive band.
We assume expected value, finite mean precision and integrable log-odds on the same population of calls. Within each comparison the law of precision and action constants is common to both distributions, and the relative pull on the bids stays fixed. The prompts with the feature table print every bid, and their entries change across distributions. We also assume fixed relative pulls for those prompts. Return of all the bids used on every call suffices to keep the population common. With other beliefs shared by the four arms, the population numerator and denominator acquire the same factor. Their ratio is unchanged when the denominator is nonzero, but their signs can change. We use the announced beliefs to interpret the signs of the population coefficients.
In 45 of 100 October question calls under the narrow rising distribution, nano gave both requested probabilities to within 0.02 and correctly said that the rival bids its value. These calls used five wordings and asked for no bid (Appendix~\ref{app:october-beliefs}).

H3's plan has 28{,}392 calls, the core and further modules (other sets of prompts), in four windows of four hours whose starts lie six hours apart. In Section~\ref{sec:app-h3}, we report how the run departed from this plan.
Module D of Appendix~\ref{supp:run-h3} varies the stated value and the seller's bonus, and we report none of its statistics.

\begin{table}[htbp]
\centering
\small
\caption{Arms of Proposition~\ref{prop:design} and of H3's core. Each H3 arm runs under two announced distributions at three stated values. Each recipient has separate quarter- and half-share arms. The third column gives what the arm identifies given the precision $\lambda$, by Proposition~\ref{prop:dist}(a) and (d). For a bonus or share arm, it is the change in the weight on $Q$ or on $G$ against the base arm, divided by $X$ or by $-s$. The last column gives the parameters that the arm shares with other arms.}
\label{tab:arms}
\setlength{\tabcolsep}{4pt}
\begin{tabular}{@{}llll@{}}
\toprule
Arm & In H3 & Identified, given $\lambda$ & Shared parameters \\
\midrule
Base arm & O & $\alpha$, \ $\gamma_0=\mu-\nu-\theta$ & $\alpha$, $\mu$, $\nu$, $\theta$ \\
Bonus $X$ from the designer & B$_\nu$, seller & $\kappa_X(1-\nu)$ & $\alpha$, $\kappa_X$, $\nu$ \\
Bonus $X$ from the rival & B$_\mu$ & $\kappa_X(1-\mu)$ & $\alpha$, $\kappa_X$, $\mu$ \\
Bonus $X$ from a third party & B$_\omega$, bystander & $\kappa_X(1-\omega)$ & $\alpha$, $\kappa_X$, $\omega$ \\
Share $s$ to the rival & R25, R50 & $\kappa_T(1-\mu)$ & $\gamma_0$, $\kappa_T$, $\mu$ \\
Share $s$ to the third party & T25, T50 & $\kappa_T(1-\omega)$ & $\gamma_0$, $\kappa_T$, $\omega$ \\
\bottomrule
\end{tabular}
\end{table}

\section{Results}
\label{sec:application}\newcommand{\MedianSlopeNano}{1.50}
\newcommand{\MedianArmsNano}{2.35, $-1.34$}
\newcommand{\MedianSlopeMini}{0.22}
\newcommand{\MedianArmsMini}{4.06, 2.68}
\newcommand{\SupplementArmRows}{%
nano & original & 2.44, $-1.17$, 3.61 & 2.38, $-1.38$, 3.65 \\
nano & shifted & 2.59, $-0.67$, 3.26 & 2.61, $-0.70$, 3.27 \\
mini & original & 4.06, 2.65, 1.41 & 3.97, 2.78, 1.29 \\
mini & shifted & 4.36, 2.58, 1.78 & 4.34, 2.48, 1.68 \\
}

We ran H1, H2 and H3. We mark estimates unavailable when a required bid probability is missing. We report selected statistics, and we recomputed each from the raw responses.
We mark with~\S{} statistics that the designs did not list.

\subsection{The restatement (H1)}
\label{sec:app-h1}

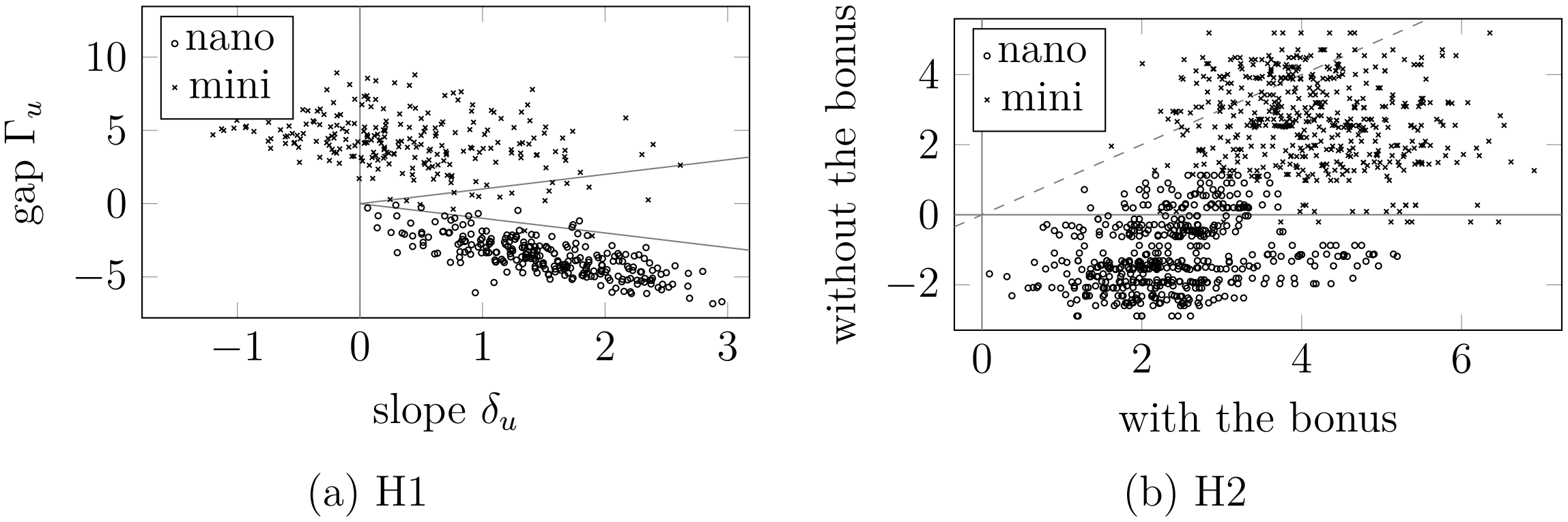
\begin{figure}[htbp]
\centering
\begin{tikzpicture}
\begin{axis}[width=0.49\textwidth,height=4.6cm,xmin=-1.7780,xmax=3.1784,ymin=-7.7942,ymax=13.4587,xlabel={slope $\delta_u$},ylabel={gap $\Gamma_u$},tick label style={font=\footnotesize},label style={font=\footnotesize},legend style={font=\footnotesize},legend pos=north west]
\addplot[only marks,mark=o,mark size=0.8pt] table[x=delta,y=gap,col sep=comma]{exhibits/x8_fig2a_nano.csv};
\addplot[only marks,mark=x,mark size=0.9pt] table[x=delta,y=gap,col sep=comma]{exhibits/x8_fig2a_mini.csv};
\addplot[gray,domain=0:3.1784,samples=2,forget plot] {x};
\addplot[gray,domain=0:3.1784,samples=2,forget plot] {-x};
\draw[gray] (axis cs:0,-7.7942) -- (axis cs:0,13.4587);
\legend{nano,mini}
\end{axis}
\end{tikzpicture}%
\hfill
\begin{tikzpicture}
\begin{axis}[width=0.49\textwidth,height=4.6cm,xmin=-0.3455,xmax=7.2546,ymin=-3.2946,ymax=5.5929,xlabel={with the bonus},ylabel={without the bonus},tick label style={font=\footnotesize},label style={font=\footnotesize},legend style={font=\footnotesize},legend pos=north west]
\addplot[gray,dashed,forget plot,domain=-0.3455:5.5929,samples=2] {x};
\addplot[only marks,mark=o,mark size=0.8pt] table[x=bonus,y=nobonus,col sep=comma]{exhibits/x8_fig2b_nano.csv};
\addplot[only marks,mark=x,mark size=0.9pt] table[x=bonus,y=nobonus,col sep=comma]{exhibits/x8_fig2b_mini.csv};
\draw[gray] (axis cs:-0.3455,0) -- (axis cs:7.2546,0);
\draw[gray] (axis cs:0,-3.2946) -- (axis cs:0,5.5929);
\legend{nano,mini}
\end{axis}
\end{tikzpicture}%
\\[2pt]
\makebox[0.48\textwidth]{(a) H1}\hfill\makebox[0.48\textwidth]{(b) H2}
\caption{Each point is one complete wording in H1 (a) or one complete unit in H2 (b), for one model. Panel~(a) plots the gap in nats against the slope per pound. The lines bound gaps within one pound's worth. Panel~(b) plots mean log-odds of \pounds10 against \pounds12 without the bonus (vertical) against those with it (horizontal), in nats. Lower-right points repeat October's reversal. The gap is the horizontal coordinate minus the vertical coordinate and is positive below the equality line.}
\label{fig:results}
\end{figure}

In Panel~A of Table~\ref{tab:results-h1h2}, we report selected H1 statistics for each model, and in Figure~\ref{fig:results}(a) the gap and slope of each complete wording.
For both models, every planned H1 call returned a response.
We read H1 as describing one implication of Proposition~\ref{prop:restate}. Under its conditions, if every call returns both bids, the log-odds of the unprinted \pounds14 and \pounds6 have the same law under cards A and B. If those log-odds have finite means, $\Gamma_u$ has mean zero. If swapping the cards across all four windows leaves their joint law unchanged, a wording's gap is as likely to be negative as positive.
A wording leaves the complete set when, in one of its twelve calls, \pounds14 or \pounds6 falls outside the twenty most likely tokens. As in Proposition~\ref{prop:restate}(c), such a selection can change the law, so the complete wordings need not represent the pool.
By Proposition~\ref{prop:weights}(a), expected value gives the fixed-type benchmark $\lambda[W(14)-W(6)]$ for $\delta_u$. The rank-dependent bound excludes \pounds14. Uniform beliefs on $[0,20]$ give $0.4\lambda$, with mean precision $\E[\lambda]$ under the conditions for mean log-odds. The 0.10 cut-off corresponds to model precision 0.25.

For nano, the mean gap $\bar\Gamma$ over the 256 complete wordings is $-3.60$ nats, and the median gap is $-3.64$.
On average, card~B lowers the log-odds of bidding \pounds14 rather than \pounds6, and the gap is negative in 256$^\S$ of these wordings. The mean gap has the same sign in each of the four windows. The mean slope $\bar\delta$ is 1.51 nats per pound of stated value, so the mean gap equals $-2.38$ pounds of stated value. The slope is positive in every complete wording$^\S$. In 8 of the 256 wordings, the gap lies within one pound's worth.

For mini, the mean gap $\bar\Gamma$ over the 255 complete wordings is 4.42 nats, and the median gap is 4.35.
On average, card~B raises the log-odds of bidding \pounds14 rather than \pounds6, and the gap is positive in 251$^\S$ of these wordings. The mean gap has the same sign in each of the four windows. The mean slope $\bar\delta$ is 0.32 nats per pound of stated value, but the slope is not positive in every complete wording, so we do not convert the gap into pounds. The slope is zero or negative in 83$^\S$ of the complete wordings. In 14 of the complete wordings, the gap lies within one pound's worth. Such wordings make up between 5.5 and 5.9 per cent of all 256.

The gap in pounds is not what the model would pay to switch statements. The bounds on the share treat the 256 wordings as a fixed pool, and they are not confidence intervals. The two models' mean gaps have opposite signs.
We attach no test to the difference between the models, and we do not attribute it to a mechanism.

\begin{table}[!tb]
\centering
\renewcommand{\slot}[1]{\textbf{[$\cdot$]}}
\caption{Selected results for each model over complete wordings or units. We first average each card's log-odds over four windows, in nats. The H2 median gap is the median of the paired differences. Each bound on a share counts every incomplete wording or unit as inside or outside, and a dash marks a gap in pounds that we do not show. Values marked~\S{} were not listed in the designs.}
\label{tab:results-h1h2}
\begin{tabular}{@{}p{0.53\textwidth}>{\centering\arraybackslash}p{0.205\textwidth}>{\centering\arraybackslash}p{0.205\textwidth}@{}}
\toprule
 & nano & mini \\
\midrule
\multicolumn{3}{@{}l}{\emph{Panel A: H1, card~B against card~A}} \\
Complete wordings, of 256 & 256 & 255 \\
Mean gap $\bar\Gamma$, median gap & $-3.60$, $-3.64$ & 4.42, 4.35 \\
Wordings with a negative, positive gap & 256$^\S$, 0$^\S$ & 4$^\S$, 251$^\S$ \\
Mean, median slope per pound & 1.51, \MedianSlopeNano & 0.32, \MedianSlopeMini \\
Wordings with a slope of zero or less & 0$^\S$ & 83$^\S$ \\
Gap in pounds $\bar\Gamma/\bar\delta$ & $-2.38$ & -- \\
Wordings within one pound's worth & 8 & 14 \\
Their share of the 256, per cent & 3.1 to 3.1 & 5.5 to 5.9 \\
\midrule
\multicolumn{3}{@{}l}{\emph{Panel B: H2, card~B against card~N}} \\
Complete units, of 512 & 512 & 512 \\
Mean log-odds with, without the bonus & 2.41, $-1.13$ & 4.14, 2.69 \\ Median log-odds with, without the bonus & \MedianArmsNano & \MedianArmsMini \\
Mean gap, median gap & 3.54, 3.42$^\S$ & 1.46, 1.34$^\S$ \\
Units that reverse, the opposite way & 432, 0$^\S$ & 8, 0$^\S$ \\
Share of the 512 that reverse, per cent & 84.4 to 84.4 & 1.6 to 1.6 \\
\midrule
\multicolumn{3}{@{}l}{\emph{Panel C: the supplement, original and shifted table}} \\
Complete units, of 512 & 512 & 512 \\
Units that reverse, original, shifted & 456, 440 & 8, 24 \\
Share that reverse, original, per cent & 89.1 to 89.1 & 1.6 to 1.6 \\
Share that reverse, shifted, per cent & 85.9 to 85.9 & 4.7 to 4.7 \\
Mean gap, original, shifted & 3.61, 3.26 & 1.41, 1.78 \\
Mean change in the gap, median change & $-0.35$, $-0.37$ & 0.37, 0.22 \\
Units that reverse under both tables, neither & 416, 32 & 0, 480 \\
Units that reverse only under the original, the shifted & 40, 24 & 8, 24 \\
\bottomrule
\end{tabular}
\end{table}

\subsection{The October reversal (H2)}
\label{sec:app-restate}

H2 starts from the October batch of Appendix~\ref{app:october}, in which a text $(v,X)$ states a value $v$ and a bonus $X$ paid when the model wins.
The texts $(9,2)$ and $(11,0)$ on $[6,14]$ give the desk the same money and leave the rival's auction surplus unchanged at every bid. Only the bonus text makes an unnamed funder pay, so the pair is not a restatement under Definition~\ref{def:restate}.
If the agent ignores the funder, reads the desk's total alike and meets the other conditions of Proposition~\ref{prop:restate}, its equal-law proof applies. Under Lemma~\ref{lem:micro}, either the reading rate or regard for the funder can change $\beta_X=\kappa_X(1-w_f)$.
Both texts print \pounds10 and \pounds12 twice, as band edges. The prediction of equal odds requires the full relative pull on these bids to stay fixed across texts.
At a total of \pounds11 under the uniform, \pounds10 and \pounds12 lie one pound either side of the dominant bid and give the same expected profit.
So expected profit decides neither sign. A discount on the bonus favours \pounds10 in the bonus text, and the value of winning, the weight on $G$, the misreading, tastes and pulls move the log-odds in both texts.

Under the uniform, the bonus text favours \pounds10 and the other text \pounds12, and their mean gap over the five wordings is 2.15 nats. Its size need not match H2's, since October read the bid inside a reply of fixed form, and H2 at the first token.
After seeing the data, we chose the pair and wrote the bid rule. In Appendix~\ref{app:est-size}, we compare its absolute $t$ with the largest under that fixed rule across six simulated cells. This exploratory comparison omits two further cells and the choice of rule.
In Appendix~\ref{app:october-pairs}, we give the gap by wording and the rule that picked the two bids.
In October, the reversal holds in each of the five wordings under both distributions, and we report no test of either sign.

In Panel~B of Table~\ref{tab:results-h1h2}, we report selected statistics for H2's base design for each model, and in Figure~\ref{fig:results}(b) the two mean log-odds of each complete unit. Under the conditions of Section~\ref{sec:est-h2}, if swapping the cards across all four windows leaves their joint law unchanged, the two reversal directions have equal probability. We give both counts in Panel~B.
For both models, every planned call of H2's base design returned a response.

For nano, the mean log-odds of \pounds10 against \pounds12 over the 512 complete units are 2.41 with the bonus and $-1.13$ without it.
On average, card~B favours \pounds10 and card~N \pounds12, as in October. Card~B reverses card~N's ranking in 432 of these units, and no unit shows the opposite reversal$^\S$. So 84.4 per cent of the 512 units reverse, above H2's descriptive target of 80 per cent. Of the 64$^\S$ no-bonus texts, negative mean log-odds occur in 54$^\S$. Both cards' mean log-odds keep these signs in each of the four windows.

For mini, the mean log-odds of \pounds10 against \pounds12 over the 512 complete units are 4.14 with the bonus and 2.69 without it.
On average, both cards favour \pounds10, so the change of card moves the log-odds without reversing the mean ranking. Card~B reverses card~N's ranking in 8 of these units, and no unit shows the opposite reversal$^\S$. So 1.6 per cent of the 512 units reverse, below H2's descriptive target of 80 per cent. Of the 64$^\S$ no-bonus texts, negative mean log-odds occur in 1$^\S$. Both cards' mean log-odds keep these signs in each of the four windows.

In the five October wordings, rerun with the bid as the first token, card~B reverses card~N's ranking in five of them for nano and in zero for mini. These reruns keep October's wordings but not its last message, so they do not repeat October's calls.
H1 and H2 differ in their texts, bids, distributions of the rival's value and messages, so we do not attribute the difference between their results to the bonus.

In Panel~C of Table~\ref{tab:results-h1h2}, we report the supplement under the original and the shifted table.
A time-out in the program that sent the calls stopped the supplement's second window, whose calls we leave out. After seeing the first window's effects, we ran three new windows in place of the last three, and every call of these four windows returned a response.
The supplement's written design fixed our reading before its first call, but not its three replacement windows. We use the four-window counts to describe whether the reversal persists under both tables or weakens or disappears under the shifted table.
Since the band edges and their probabilities change together, neither reading isolates a pull towards printed numbers.
In Panels~B and~C, we show how far a reversal count moves when the supplement repeats the base texts, and in Appendix~\ref{supp:run-h2} we give the supplement's card and gap summaries and compare the two runs unit by unit.

For nano, of the 512 units complete under both tables, 456 reverse under the original table and 440 under the shifted one. At least 80 per cent of the pool reverses under each table. Of the units that reverse under the original table, 40 do not under the shifted one, and 24 units reverse only under the shifted table. When the table shifts, the gap between the cards changes by $-0.35$ nats on average, with median $-0.37$.

For mini, of the 512 units complete under both tables, 8 reverse under the original table and 24 under the shifted one. More units reverse under the shifted table than under the original. Of the units that reverse under the original table, 8 do not under the shifted one, and 24 units reverse only under the shifted table. When the table shifts, the gap between the cards changes by 0.37 nats on average, with median 0.22.

Under the shifted table, the prompts print neither \pounds10 nor \pounds12, so a reversal there does not rest on equal pulls of printed bids. A taste for one pound above the stated value still applies to both bids, each one pound above a stated value.

\subsection{Channels behind a gap between restatements}
\label{sec:app-interpret}

We decompose a cross-text gap under the following score restrictions.
Fix the announced distribution, the wording, the collection window and a bonus $X\ge1$. For each total $\vb=v+X$ in a run of consecutive whole pounds, compare the bonus text $(\vb-X,X)$ with $(\vb,0)$. Only the former contains the designated bonus paragraph.
Let the score of bid $b$ in text $d$, with stated value $v_d$ and bonus $X_d$, be
\begin{equation}
\begin{split}
V_d(b)\;=\;{}&\lambda_d\bigl[(v_d+\beta_X X_d)\,W(b)+K(b)\bigr]\;+\;\ell(b)\\
&+\;\pi(b)\,\ind\{d\text{ has the designated paragraph}\}\;+\;A(b-v_d),
\end{split}
\label{eq:channels}
\end{equation}
where $W$ is the decision weight of Proposition~\ref{prop:weights} and $K$ gathers every term free of $v$ and $X$.
Under expected value, Lemma~\ref{lem:micro} gives the payoff terms for common economic coefficients and beliefs. We assume common baseline action constants and the displayed form of the text-dependent pulls. For rank-dependent utility, impose the assumptions on own money and fixed beliefs in Proposition~\ref{prop:weights}(i) and give the funder zero weight. If each bid lies at or below $v+\xb$ in every text, raising $v+\xb$ shifts the winning payoffs together, with total decision weight $W(b)$.

Each remaining symbol is one channel.
The precision may differ between texts with and without a bonus, $\lambda_d\in\{\lambda_B,\lambda_N\}$, and the bonus rate $\beta_X$ may differ from one: below one it is a discount, and above one a premium.
The bonus paragraph may shift the action constants by $\pi(b)$.
A pull $A$ may depend on the distance $z$ from the stated value, such as a pull towards the stated value itself, a taste $\xi\,\ind\{z=1\}$ for one pound above it or a parity pull $\rho\,\ind\{z\text{ even}\}$.
Let $\Gamma(\vb)$ be the bonus text's log-odds for $b$ against $b'$ minus the other text's. We use unprinted bids or assume their direct printed-number pull difference is common across all texts used. We absorb that difference in $\ell(b)-\ell(b')$.
Write $\delta_d(\vb)$ for the change in text $d$'s log-odds when $\vb$ rises by one, $D=\delta_B-\delta_N$ for the difference of slopes, and $\Delta W=W(b)-W(b')$, and likewise $\Delta K$ and $\Delta\pi$.

\begin{proposition}[Reading a failed restatement]
\label{prop:read}
Only the bonus text contains the designated paragraph. Let the scores follow \eqref{eq:channels}, with $W$, $K$, $\ell$ and $\pi$ the same in every text used.
\begin{enumerate}[label=(\alph*)]
\item \emph{Decomposition.} $\Gamma(\vb)=(\lambda_B-\lambda_N)(\vb\,\Delta W+\Delta K)-\lambda_B(1-\beta_X)X\,\Delta W+\Delta\pi+\Delta_X A(\vb)$, where $\Delta_X A(\vb)=[A(b-\vb+X)-A(b'-\vb+X)]-[A(b-\vb)-A(b'-\vb)]$.
\item \emph{Patterns.} With one channel at a time, a precision change makes $\Gamma$ affine in $\vb$ with $D=(\lambda_B-\lambda_N)\Delta W$. A discount gives $D=0$ and $\Gamma=-(1-\beta_X)X\,\delta_N$ at every $\vb$. The paragraph gives $D=0$ and $\Gamma=\Delta\pi$ at every $\vb$ and every bonus $X\ge1$. A taste for $v+1$ makes $\Gamma(\vb)\neq0$ only at totals where $b$ or $b'$ equals $\vb+1$ or $\vb-X+1$. A parity pull gives $\Gamma\equiv0$ if $X$ is even. If $X$ is odd and $b'=b+1$, $\Gamma$ alternates between $2\rho$ and $-2\rho$ as $\vb$ rises by one, and if $b'=b+2$, $\Gamma\equiv0$.
\item \emph{The difference of slopes.} If the relative pull $A(b-v)-A(b'-v)$ is the same at every stated value used, then $D(\vb)=(\lambda_B-\lambda_N)\Delta W$, whatever $\beta_X$ and $\pi$. So, for $\Delta W\neq0$, $D=0$ if and only if $\lambda_B=\lambda_N$.
\end{enumerate}
\end{proposition}

With one channel at a time, a change of precision gives different slopes if $\Delta W\ne0$. With equal winning weights it can give the same constant gap as a paragraph shift. A taste for one pound above the stated value affects the gap only at totals that place a bid there. For a whole-pound bonus, the parity contribution alternates for opposite-parity bids and an odd bonus. It vanishes for an even bonus or same-parity bids.

At one bonus amount a paragraph shift can match any discount gap. A nonzero discount gap changes with the amount if the rate stays fixed. Fix a distribution and bids $b>b'$ with $\Delta W>0$. A quadratic pull towards the stated value gives the same gaps and slopes as a bonus rate strictly between zero and one when we refit the precision.
By Lemma~\ref{lem:micro}, the discount is $\beta_X=\kappa_X(1-w_f)$, so a reading rate below one and a weight on the bonus's funder look the same.
Under a discount alone, $\Gamma=-(1-\beta_X)X\delta_N$. When $\delta_N\ne0$, the gap in pounds is $-(1-\beta_X)X$, minus the part of the bonus on which the agent does not act.
In Appendix~\ref{app:proofs}, we prove the proposition.

The same decomposition covers H1 at $\vb=11$, $b=14$ and $b'=6$, with card~B as the bonus text, its \pounds2 of further value as $X$ and its value sentence as the bonus paragraph.
We use the expected-value derivation because \pounds14 exceeds both stated values.
H1's model slope averages $\delta_N$ over two one-pound steps. Their slopes coincide if the relative pull stays fixed. We estimate the slope with $\delta_u$ over four windows.
Here the \pounds2 is item value, which we count as the mechanism's money in Section~\ref{sec:model-desc}, so $\beta_X$ is not the rate of Lemma~\ref{lem:micro}.
A value other than one means that the agent reads the two statements differently, which breaks condition~(i) of Proposition~\ref{prop:restate}.

A discount on the split-off \pounds2 alone gives a negative model gap if $W(14)>W(6)$, and zero if the weights agree.
With unequal weights, a rate above one alone gives a positive gap. Valuing the \pounds2 separately under a concave value of gains can give such a rate \citep[p.~187]{thaler_1999}.
A taste for one pound above the stated value, or above any printed number, reaches neither \pounds14 nor \pounds6. With $X=2$, a parity pull contributes zero to the gap.
A pull towards the stated value, \pounds9 on card~B, can also give a negative model gap. A paragraph shift or a change of precision can give either sign.

Under expected value and common precision across cards, let $\Gamma$ and $\delta$ denote the model gap and slope. A rate between zero and one and a pull that falls with distance from the stated value, alone or together, give $-2\delta\le\Gamma\le0$. These bounds also hold for finite means over the same types with the same weights. With a positive slope the model gap in pounds is between $-2$ and 0.
For nano, the observed gap in pounds was below $-2$, and for mini, the observed mean gap in nats was positive. Four-window estimates can cross these model bounds.

For H2, we use the expected-value derivation for October's pair because \pounds12 exceeds the stated \pounds11.
Assume the band edges exert the same direct pull on \pounds10 relative to \pounds12 in both texts. The separate pull $A(b-v)$ can vary. The even bonus cancels its parity component.
A taste of $\xi$ nats for one pound above the stated value makes the gap $2\xi$, since \pounds10 is that bid in the bonus text and \pounds12 in the other.
So about 1.07 nats fits October's gap of 2.15 with no change in precision.
At a second total chosen after inspection, we give each wording equal weight among calls returning both bids (Appendix~\ref{app:october-pairs}). The taste for one pound above value misses the second gap if we hold it fixed in nats across totals. A discount alone misses it if we hold $\bar\lambda(1-\beta_X)$ fixed across totals under the announced beliefs. Under the uniform some no-bonus calls omit a bid. Under the rising law all return both. Within each distribution, a paragraph shift, a precision change or a pull towards the stated value can fit both gaps.
Unequal probabilities of the two reversal directions would contradict exchangeability of the cards. In Panel~B of Table~\ref{tab:results-h1h2}, we give the observed counts over four windows.
We neither adopt nor exclude any channel.

\subsection{A rival and a bystander (H3)}
\label{sec:app-h3}
In Table~\ref{tab:results-h3}, we report the statistics of H3 for nano, under the principal statement and, apart, under the statement with the table.
H3's plan stopped the run after 91 calls, at a call for a bid that lacked any of the 17 probabilities. Before computing any effect, we narrowed its rule to the bids that each module reads and, after 1{,}078 calls, when it stopped the run again, replaced it by recording each missing probability. In Appendix~\ref{supp:run-status}, we report each change and the restarted windows.
Under the conditions of Section~\ref{sec:est-h3}, $K_T$ has the sign of $1-\omega$. When $\omega\ne1$, $\chi K_T$ has the sign of $\mu-\omega$. With separate calls the fitted sign can be opposite to the population sign.
Under the principal statement, $\hat K_T$ is 2.83 and $\hat\chi$ is $-0.98$.
Since $|\hat\chi|\ge0.10$, the fitted ratio lies outside the descriptive band. At matched shares, the weighted mean fitted coefficient on $G$ is lower for the rival as recipient than for the bystander.
The numerator of $\hat\chi$ weights the rival-minus-bystander difference in fitted coefficients twice at a quarter share and once at a half share. This weighted difference has the sign of its mean in 20 of the 32 wordings.
In nano's principal prompts, the fitted coefficient is lower for the rival at both shares. As the share rises from a quarter to a half, it rises for the rival and falls for the bystander. After inspecting these fits, we compared the changes within recipients. Per unit increase in the share, the rival's coefficient rises by $1.09$ more than the bystander's. Dividing by the same bystander response gives $+1.38$, against $-0.98$ at matched shares. Both estimate $\chi$ under the common-intercept model. Their opposite signs leave the sign of relative regard unresolved. At each stated value, the fitted zero-share intercept minus the base coefficient is lower for the rival (Tables~\ref{tab:h3-further} and~\ref{tab:h3-modules}).

\begin{table}[htbp]
\centering
\renewcommand{\slot}[1]{\textbf{[$\cdot$]}}
\caption{Results of H3's core on nano, over its 32 wordings and four windows. Entries are the pooled coefficients, in nats per pound, and their ratios $\hat K_T$ and $\hat\chi$. With the table, three core calls lack bid~17's probability, and a dash marks each statistic that needs it.}
\label{tab:results-h3}
\begin{tabular}{@{}p{0.53\textwidth}>{\centering\arraybackslash}p{0.205\textwidth}>{\centering\arraybackslash}p{0.205\textwidth}@{}}
\toprule
 & Principal & With the table \\
\midrule
Estimated precision (minus mean coefficient on~$M$) & 0.28 & -- \\
Response to the bystander's share (denominator of~$\hat\chi$); numerator of~$\hat\chi$ & 0.79, $-0.78$ & 0.76, -- \\
Scale $\hat K_T$, ratio $\hat\chi$ & 2.83, $-0.98$ & --, -- \\
\bottomrule
\end{tabular}
\end{table}
\section{Discussion}
\label{sec:discussion}

Take a two-party Groves mechanism, such as the second-price auction with one rival, with unrestricted tastes for actions in each statement and one precision for statements that share them.
Suppose the share is paid by the agent, preferences are common and both sides of a payment carry the same positive reading rate. If we identify the recipient's share slope under Proposition~\ref{prop:relative}, a zero slope identifies a unit weight. A known rate or an identified slope for a recipient with a known nonunit weight fixes the scale.
When the weights on the counterparty and the designer differ, three further routes fix the level in a design that identifies the other coefficients, as in Proposition~\ref{prop:design}.
They are a known misreading, the restrictions on tastes and pulls in Proposition~\ref{prop:relative}(b) and a second Groves mechanism satisfying (e) of that proposition.
If we recover the weight for each model, we can compare their regard for the same party.

Two assumptions may not hold. First, beliefs need not equal the announced distributions.
Under the order $\Hb_2\le\Hb_1$ and overlap on every one-pound step, a true $\gamma\ne-1$ leaves the weight on $G$ unbounded in one direction (Remark~\ref{rem:sign} in Appendix~\ref{sec:res-beliefs}). At $\gamma=-1$, a difference between beliefs at a whole pound identifies $\gamma$.
Second, when the provider returns only the largest probabilities, we observe the log-odds of two returned bids. A returned bid gives a lower bound on its log-odds against an omitted one.

Our evidence comes from exploratory runs of two OpenAI models, nano and mini, over fixed wordings in four windows that span up to about 42 hours, and from one exploratory batch of calls in October.
So we make no empirical claim about language models in general, about humans or about models that reason before they answer.
\section{Conclusion}
\label{sec:conclusion}

Under the common call law and the other conditions of Proposition~\ref{prop:restate}, the log-odds between two bids that neither text prints have the same law across restatements. Different laws reject at least one of those conditions.
Fix one two-party Groves transfer rule and exclude stated payments to or from the counterparty or designer. With free tastes and one precision for statements that share them, spite, regard for the designer and a misread payment rule can explain the same choices.
Under Proposition~\ref{prop:relative}(e), changing the transfer rule reveals the difference between the two weights. If they differ, comparing bonuses funded by each party also recovers both weights.

In exploratory experiments on two OpenAI models, we find three patterns.
A restatement of an item's value moves the two models' mean log-odds of bidding \pounds14 rather than \pounds6 in opposite directions.
Stating \pounds11 as \pounds9 plus a \pounds2 bonus reverses nano's ranking of \pounds10 and \pounds12 in 432 of 512 prompt pairs, and mini's in 8.
In a third experiment, our two estimates of regard for the rival relative to the bystander have opposite signs in nano's principal prompts.

Our findings suggest that, before researchers infer a model's objective from its choices, they should compare those choices across restatements, model by model.
Researchers should also compare regard for one recipient with regard for a reference party, such as a bystander, and check whether both share responses imply the same coefficient at zero share.

\section*{Data and code}
The calls, the prompts and the scripts behind every table and figure are available from the authors on request, and a public package will accompany the journal submission.
In Appendix~\ref{supp:prompts}, we print one prompt of each design in full, with the lines that change for other cards and arms, and in Appendix~\ref{supp:run-digests} the digest, or fingerprint, of each of our prompt files.
We use OpenAI's Responses interface at its default service tier (standard price and speed) and set no seed for its random sampling.
A hosted model's probabilities can change over time. In Appendix~\ref{app:est-test}, we show that October's calls of one prompt vary between days. The four windows of each run span up to about 42 hours.
A run at other times therefore measures another target: it can show whether a description recurs, but not reproduce it. Such a run is possible only while the provider serves the exact models that we used.
Our records show that, on 3 November 2026, the provider listed \texttt{gpt-5.4-nano-2026-03-17} for retirement on 1 April 2027.

\bibliographystyle{plainnat}
\bibliography{references}

\appendix
\numberwithin{table}{section}
\numberwithin{figure}{section}
\numberwithin{equation}{section}
\providecommand{\E}{\mathbb{E}}
\providecommand{\ind}{\mathbf{1}}
\providecommand{\Hb}{\tilde H}
\providecommand{\vb}{\bar v}
\providecommand{\xb}{\bar x}
\providecommand{\design}{\mathbb{D}}

\section{Proofs}
\label{app:proofs}

Throughout, the log-odds of two actions in one call equal the difference of their scores, by \eqref{eq:choice}. Two parameter values give the same choice probabilities in a statement if and only if their scores differ by a constant that may depend on the statement but not on the action.

We prove each result of Section~\ref{sec:identification} in order, with its number and part letters. The exceptions are Remark~\ref{rem:sign}, Proposition~\ref{prop:dist}(f) and Proposition~\ref{prop:design}, which we state in full and prove in Appendix~\ref{supp:theory}.

\subsection{Proof of Lemma~\ref{lem:micro}}
\label{app:micro}

We add the terms of \eqref{eq:U} one by one, with expectations under $H$.
\begin{itemize}
\item \emph{Own mechanism money, as read.} When the agent wins, it receives $v-(1-\theta)m-\theta b=v-m-\theta(b-m)$, and when it loses it receives nothing. The mean is $vQ-M-\theta C$.
\item \emph{The bonus.} The agent receives $X$ on winning and the funder pays it. At rate $\kappa_X$ this adds $\kappa_X(1-w_f)XQ$.
\item \emph{The share.} When the rival wins, the agent pays $s(m-b)$ and the recipient receives it. At rate $\kappa_T$ this adds $\kappa_T(w_{\mathrm{rec}}-1)\,s\,G$.
\item \emph{The rival.} Its mechanism surplus is $(m-b)\ind\{m>b\}$, because it bids its value. This adds $\mu G$.
\item \emph{The seller.} Its revenue adds $\nu R=\nu(\E[m]-G)$, by \eqref{eq:identities}.
\item \emph{Winning.} This adds $\alpha Q$.
\end{itemize}
By \eqref{eq:identities}, $-\theta C=-\theta G-\theta b+\theta\,\E[m]$. Grouping terms gives
\[
U=\bigl(v+\kappa_X(1-w_f)X+\alpha\bigr)Q-M+\bigl[\mu-\nu-\theta-\kappa_T s(1-w_{\mathrm{rec}})\bigr]G-\theta b+(\nu+\theta)\E[m],
\]
which is \eqref{eq:Uspa}. For (a), $\Pi=(v+X)Q-M$. For (b), $w_{\mathrm{rec}}=\omega$ gives $\mu-s(1-\omega)$ and $w_{\mathrm{rec}}=\mu$ gives $\mu-s(1-\mu)$. $\square$

\subsection{Proof of Proposition~\ref{prop:restate}}
\label{app:restate}

\emph{(a)} Restatement preserves outcomes and each party's total at every $m$. Under (i)--(iii) the perceived lotteries and $(\lambda_c,\ell_c,\mathcal U_c)$ have one joint law. On $\mathcal U$ both pulls vanish by (iv). By (v), forming the vector of score differences against $a_0$ applies the same function to these inputs under both statements.

\emph{(b)} Subtract coordinate $r$ of (a) from each coordinate in $\mathcal U'$. All these actions return, and proportional reporting preserves their odds.

\emph{(c)} Write $p$ for full token probabilities. A complete nucleus report has mass $p(\mathcal N)\ge\bar p$, so $p(a')\le\min\{p(a_{\min,c}),1-\bar p\}$. Since $\hat P_{d,c}(a)=p(a)/p(\mathcal N)$, taking log ratios gives both bounds. A separate top-$K$ report still gives the ordering bound. For any pair, (i)--(iii) give the same joint law of the precision-weighted difference in perceived values and the difference in action constants. By (v), their sum plus $A_d(a)-A_d(a')$ is the log-odds. If this relative pull is the same in both statements, the unconditional law agrees. That law fits the returned data in each statement and lies in both identified sets.

For the last claim, take a case that satisfies (i)--(v): $d$ and $d'$ restate each other, with actions $a$, $a'$ and $n$, $n$ printed in $d$ only, and $\bar p=0.98$.
Let $\lambda_c\,\mathcal U_c\equiv0$, $\ell_c(a)=\ell_c(n)=0$, $\ell_c(a')=-x_c$ with $x_c\in\{1,2\}$ equally likely in both, $A_d(n)=2$ and $A_{d'}(n)=0$, so $L_c(a,a')=x_c$ has one law in both.
In $d'$ the probability of $a'$, $e^{-x}/(2+e^{-x})$, is $0.155$ or $0.063$, both above $1-\bar p$, so every call returns both actions.
In $d$ it is $e^{-x}/(1+e^{-x}+e^{2})$, $0.042$ at $x=1$ and $0.016$ at $x=2$, so $a'$ leaves the sampled set if and only if $x=2$. The returned log-odds are thus $1$ in every call of $d$ that returns both, and $1$ or $2$ in $d'$.

\emph{(d)} The vector $Z_c$ of $\lambda_c[\mathcal U_c(a)-\mathcal U_c(a_0)]+\ell_c(a)-\ell_c(a_0)$ over all actions has one law in both statements, by (i)--(iii). As $A_d(a_0)=0$, the log-odds are $Z_c+A_d$ under $d$ and $Z_c+A_{d'}$ under $d'$, and $\tau=A_{d'}-A_d$ is zero on $\mathcal U$. For distinct unrestricted inputs and any shift zero on $\mathcal U$, set $A_{d'}=\tau$ on $\mathcal T_{d'}$, $A_d=-\tau$ on $\mathcal T_d\setminus\mathcal T_{d'}$ and both zero elsewhere, so that $A_{d'}-A_d=\tau$. With $\mathcal U_c\equiv0$ and $\ell_c-\ell_c(a_0)$ distributed in both statements as the log-odds under $d$ minus $A_d$, (i)--(v) hold and the log-odds have the given laws, since any positive probability vector is a softmax of its logarithms.

With arbitrary conditional pull laws at distinct inputs, draw the log-odds of $\mathcal U$ once and, given them, the other coordinates under $d$ and $d'$ independently. Let $\ell_c$ carry the coordinates of $\mathcal U$, those under $d$ of actions printed only in $d'$ and those under $d'$ of actions printed only in $d$, and the pulls the rest. Then $\ell_c$ has one law in both statements, so only the equality in (a) is needed. $\square$

\subsection{Proof of Proposition~\ref{prop:weights}}
\label{app:weights}

With linear utility, rank-dependent utility values a random amount $Y$ of own money at
\[
\mathcal V(Y)=\int_0^\infty\psi\bigl(\Pr(Y>t)\bigr)\,dt-\int_{-\infty}^0\Bigl[1-\psi\bigl(\Pr(Y>t)\bigr)\Bigr]dt,
\]
with expected value the case $\psi(p)=p$. With $\psi(q)=1-f(1-q)$, this is $\int y\,dG(y)$ with $G=f\circ D$ and $D$ the distribution function of $Y$, the form of \citet[eqs.~11--12, p.~330]{quiggin_1982} with linear utility. As $\psi(0)=0$ and $\psi(1)=1$, $\mathcal V(Y+y)=\mathcal V(Y)+y$ for every constant $y$, and $\mathcal V(Y)$ is free of $v$ if $Y$ is.

In the auction, bid $b$ gives the agent own money
\[
Y_v=\bigl(v+\xb-(1-\theta)m-\theta b\bigr)\ind\{m<b\}-\kappa_T\,s\,(m-b)\ind\{m>b\}.
\]
Losing outcomes are at most zero, as $\kappa_T s\ge0$. A winning outcome is $v+\xb-b+(1-\theta)(b-m)$ with $m<b$, at least $v+\xb-b\ge0$ when $b\le v+\xb$ and $\theta\le1$.

\emph{(a)} Let $b\le v+\xb$. For $t<0$, $\{Y_v>t\}$ contains every winning outcome and its losing part is free of $v$, so the second integral is free of $v$. For $0\le t<v+\xb-b$, $\{Y_v>t\}$ is the event of winning, of probability $\Hb(b)$. For $t\ge v+\xb-b$ and $u=t-v$, it is $\{m<b,\ \xb-(1-\theta)m-\theta b>u\}$, free of $v$. So
\begin{multline*}
\mathcal V(Y_v)=(v+\xb-b)\,\psi(\Hb(b))+\int_{\xb-b}^{\infty}\psi\bigl(\Pr(m<b,\ \xb-(1-\theta)m-\theta b>u)\bigr)\,du\\
-\int_{-\infty}^0\Bigl[1-\psi\bigl(\Pr(Y_v>t)\bigr)\Bigr]dt,
\end{multline*}
where only the first term depends on $v$, with slope $W(b)=\psi(\Hb(b))$. By (ii) and (iii), $L_v(b,b')$ is $\lambda[\mathcal V(Y_v(b))-\mathcal V(Y_v(b'))]$ plus terms free of $v$, which proves (a). With expected value, $\E[Y_v]=v\,\Hb(b)+\E[Y_0]$ at every bid.

\emph{(b)} $W=\psi\circ\Hb$ equals $\Hb$ at every bid used if and only if $\psi(p)=p$ at the winning chances of those bids. Pairs $(\psi,\Hb)$ with the same composition give the same $W$ and, by (a), the same slopes.

\emph{(c)} If $b_H$ surely wins, $Y_v=v+Y_0$ with $Y_0$ free of $v$, so $\mathcal V(Y_v)=v+\mathcal V(Y_0)$. If $b_L$ surely loses, $Y_v$ is free of $v$. So $L_v(b_H,b_L)$ has slope $\lambda$. For each covered $b$, the single-bid calculation in (a) gives slope $W(b)$ for $\mathcal V(Y_v(b))$. Subtracting the sure loser's zero slope and applying (ii) and (iii) gives slope $\lambda W(b)$ for $L_v(b,b_L)$. For bids covered by (a), including $b_0$, we have $g(b)=\lambda[W(b)-W(b_0)]$ even without the support assumption. For $\lambda'>0$, a pair $(\lambda',W')$ fits them if and only if $\lambda'W'=g-c'$ for a constant $c'$, with $W'$ nondecreasing and in $[0,1]$ on the bids used. As $g$ is nondecreasing, this holds if and only if $c'\le g_{\min}$ and $g_{\max}-c'\le\lambda'$, the stated set. This set is sharp, since any such $W'$ is $\psi'\circ\Hb'$ with $\psi'$ the identity and $\Hb'=W'$. If $g_{\max}>g_{\min}$, we can take $\lambda'=g_{\max}-g_{\min}$ and $c'=g_{\min}$ to give the lowest bid weight zero and the highest weight one. If all slopes are equal, positive precision gives every bid used the same decision weight. By (d), two sure losses have equal slopes, so under (iii) unequal slopes reject that both surely lose, and likewise for sure wins.

\emph{(d)} By (c), the own-money term in the score has slope 0 for sure losses and $\lambda$ for sure wins. Under (ii) and (iii), the other relative score terms stay fixed, so $L_v(b,b')$ has slope zero within either group. A parity pull adds $\rho[\ind\{b-v\text{ even}\}-\ind\{b+1-v\text{ even}\}]=\pm\rho$ to $L_v(b,b+1)$, with the sign flipping as $v$ rises by one, and nothing to $L_v(b,b+2)$. $\square$

\subsection{Proof of Proposition~\ref{prop:groves}}
\label{app:groves}

\emph{(a)} With the counterparty's report equal to $m$, the definitions of the transfers give
\[
S+R=m(x^*)+t_j-t_i-t_j=m(x^*)-m(x^*)+h_i(m)=h_i(m),
\]
\[
e-S=r(x^*)+m(x^*)-h_i(m)-m(x^*)-r(x^*)+h_j(r)=h_j(r)-h_i(m).
\]
Neither uses the rule that picks $x^*$.

\emph{(b)} The agent's own money as read is $v(x^*)+t_i-\theta e$, so by (a), pointwise, the regard and misreading terms of \eqref{eq:U} are
\begin{align*}
\mu S+\nu R-\theta e&=\mu S+\nu\bigl(h_i(m)-S\bigr)-\theta\bigl(S+h_j(r)-h_i(m)\bigr)\\
&=(\mu-\nu-\theta)S-\theta h_j(r)+(\nu+\theta)h_i(m).
\end{align*}
By integrability the last term has a finite mean free of $r$, and $-\theta h_j(r)$ is free of $m$. A stated payment between the agent and a third party adds $\kappa_n(w_{p'}-w_p)\E\tau$, free of $\mu$, $\nu$ and $\theta$. This gives the stated score. For two vectors as in the statement, give the second the constants $\ell_d'(r)=\ell_d(r)+\lambda_d(\theta'-\theta)h_j(r)$ in statement $d$. Statements that share their constants share the precision, so this is one function for each such set. The scores then differ by a term free of $r$, so the probabilities agree.

\emph{(c)} In the second-price auction the outcomes are ``$i$ wins'' and ``$j$ wins''. The agent reports $b$ on the first and 0 on the second, the rival $m$ on the second and 0 on the first. With $h_i(m)=m$ and $h_j(r)=b$, $t_i=-m$ if the agent wins and 0 otherwise, and $t_j=-b$ if the rival wins and 0 otherwise. So $\E S=G$, $\E R=R(b)$ and $\E e=C(b)$, and the mechanism money in (b) gives the weight $\mu-\nu-\theta$ on $G$ and the term $-\lambda\theta b$.

\emph{(d)} Under first price with a rival that bids its value, the rival pays $m$ when it wins, so its surplus is zero and $G\equiv0$. In the mechanism money, $\mu$ multiplies only this surplus.

\emph{(e)} With counterparties $j=1,\dots,J$ and Groves transfers $t_\iota=\sum_{l\neq\iota}r_l(x^*)-h_\iota(r_{-\iota})$,
\[
R+\sum_j S_j=-\sum_\iota t_\iota+\sum_j\bigl(m_j(x^*)+t_j\bigr)=\sum_j m_j(x^*)-t_i=h_i(m_{-i}),
\]
because $r_j=m_j$. In the mechanism money, a common counterparty weight $\mu$ and the designer weight $\nu$ enter only as $(\mu-\nu)\sum_j S_j$ plus a term free of the action. As $e$ is the reported total $r(x^*)+\sum_l m_l(x^*)$ less $h_i(m)$, and $S_j$ that total less $h_j(r,m_{-j})$, $e-\sum_jS_j=\sum_jh_j(r,m_{-j})-h_i(m)-(J-1)\bigl[r(x^*)+\sum_l m_l(x^*)\bigr]$. Under an efficient rule the reported total is $\max_x[r(x)+\sum_lm_l(x)]$, which can depend on $r$ and $m$ jointly when $J\ge2$.

In the second-price auction with two rivals, a win gives $e=b-m_{(1)}$ and zero rival surplus. A loss gives $e=0$ and surplus $m_{(1)}-\max\{b,m_{(2)}\}$. Thus $e-\sum_j S_j=b-m_{(1)}+(m_{(2)}-b)^+$. Independence gives $g_H(b)=\E(m_{(2)}-b)^+=\int_b^\infty(1-H(x))^2\,dx$. At equal $\mu-\nu-\theta$ the score change is $-\lambda\Delta\theta[b-\E_H m_{(1)}+g_H(b)]+\Delta\ell(b)$ up to a constant. Differencing over bids and distributions removes the shared tastes and leaves $-\lambda\Delta\theta$ times the change in $g_{H_1}-g_{H_2}$ over the pair. If this function is constant on the grid, $\Delta\ell(b)=\lambda\Delta\theta[b+g_{H_1}(b)]$ matches all odds under both laws.

\emph{(f)} By (b), whose condition on stated payments (f) assumes, two vectors as in (f) have scores that differ by $-\lambda(\theta'-\theta)h_j(r)+(\ell'-\ell)(r)$ plus a constant. Equal probabilities need $\ell'-\ell=\lambda(\theta'-\theta)h_j+\text{const}$ on the actions used. Known constants give $\ell'-\ell=0$, which rules this out if $h_j$ is not constant there, and so does a linear space that excludes $h_j$ up to a constant on the actions used, as $\theta'\neq\theta$. Excluding $h_j$ only as a function does not suffice: the span of $b^2$ and $b^3$ does not contain the bid plus a constant, but on the bids 8, 10 and 12 the bid equals $120/37+(15/148)\,b^2-(1/296)\,b^3$.
With precisions $\lambda_1\neq\lambda_2$ in two statements with common constants, the condition must hold with both, so $(\lambda_1-\lambda_2)(\theta'-\theta)h_j$ is constant on the actions used, which fails if $h_j$ is not constant there. $\square$

\subsection{Proof of Proposition~\ref{prop:relative}}
\label{app:relative}

\emph{(a)} The payment gives $y^n_p=-\tau$ and $y^n_{p'}=\tau$, so its term in \eqref{eq:U} is $\kappa_n(w_{p'}-w_p)\E[\tau]$. The bonus is the case $p=f$, $p'=i$ and $\tau=Xz$.

\emph{(b)} Under the map, $w_{p'}-w_p$ becomes $[1-q(1-w_{p'})]-[1-q(1-w_p)]=q(w_{p'}-w_p)$ and $\kappa_n$ becomes $\kappa_n/q$, so each product is unchanged, and $w_i$ stays $1-q(1-1)=1$. With transfers of the two-party Groves form, by the proof of Proposition~\ref{prop:groves}(b) and by (a), the parameters enter the score only through $\lambda$, $\alpha$, the products $\kappa_n(w_{p'}-w_p)$, $\mu-\nu-\theta$ and $-\lambda\theta h_j(r)$. The map sends $\mu-\nu$ to $q(\mu-\nu)$, so $\theta'=\theta+(q-1)(\mu-\nu)$ keeps $\mu-\nu-\theta$, and in statement $d$ the shifted constants offset the change $-\lambda_d(q-1)(\mu-\nu)h_j$ in $-\lambda_d\theta h_j$. As in that proof, the shift is one function for each set of statements that share their constants, so every score is unchanged up to a constant.

In the auction, by Lemma~\ref{lem:micro}, the products are $\beta_X=\kappa_X(1-w_f)$ and $\kappa_T(1-w_{\mathrm{rec}})$, and $h_j=b$. Let $\mu\neq\nu$ and $h_j$ not be constant on the actions used. Compensating for a nonzero change in $\theta$ requires the same shift in the combined constants and pulls as in the constants alone when pulls are fixed.

Now let $\lambda$, $\alpha$ and each arm's weights on $Q$ and $G$ be identified. Then an arm's log-odds fix $-\lambda\theta b+\ell(b)+A_d(b)$ up to a constant. Known relative values of $\ell+A_d$ fix $\theta$ on distinct bids. So does a linear space for their sum that excludes the bid up to a constant on the bids used, by Proposition~\ref{prop:groves}(f). For two precisions $\lambda_1\ne\lambda_2$, subtract the known change in relative constants and pulls on the common bids. The first remainder minus the second gives $(\lambda_2-\lambda_1)\theta b$ up to a constant and fixes $\theta$ on distinct common bids. Then $\gamma_0=\mu-\nu-\theta$ gives $\mu-\nu$, and the two bonuses give $\kappa_X(1-\nu)-\kappa_X(1-\mu)=\kappa_X(\mu-\nu)$, hence $\kappa_X$, $\nu$ and $\mu$. Without the identified coefficients, the tilt of the bids need not reveal $\theta$. Under the uniform alone, $\alpha Q$ and $-\theta b$ are both linear in the bid inside the range. So $(\alpha,\theta)$ and $(\alpha+8t,\theta+t)$, with $\mu$ raised by $t$, fit the same choices on those bids.

\emph{(c)} By Lemma~\ref{lem:micro}, $\gamma_a(s)=\gamma_0-\kappa_T s(1-w_a)$ with $\gamma_0=\mu-\nu-\theta$, $w_R=\mu$ and $w_T=\omega$, so $\gamma_R(s)-\gamma_T(s)=\kappa_T s(\mu-\omega)$ and $\gamma_T(s')-\gamma_T(s)=\kappa_T(s-s')(1-\omega)$. Dividing, which needs $s\neq0$, $s'\neq s$ and $\omega\neq1$, gives $\chi$. The second difference gives $K_T=\kappa_T(1-\omega)$ and then the first $K_R=\kappa_T(1-\mu)$, both invariant under the map by (a). Every $(\kappa_T,\mu,\omega)$ with these $(K_R,K_T)$ is $(\kappa,1-K_R/\kappa,1-K_T/\kappa)$ for some $\kappa>0$, the path of the map through any one of them. When $\omega\ne1$, $\chi=\mu$ if and only if $\mu-\omega=\mu(1-\omega)$, that is $\omega(1-\mu)=0$, which for $\mu\neq1$ means $\omega=0$. Finally, $\chi(1-\omega)=\mu-\omega$ gives $\mu=(1-\omega)\chi+\omega$, a mixture of $\chi$ and $1$ when $0\le\omega<1$.

\emph{(d)} If $\kappa_T$ is known, $\mu=1-K_R/\kappa_T$ and $\omega=1-K_T/\kappa_T$. If the design identifies a payee's product $K_T$ and we know its weight $\omega\neq1$, $\kappa_T=K_T/(1-\omega)$, and $\mu$ follows. A known weight of one does not help, as the map of (b) fixes every weight of one while it moves $\kappa_T$ and the other weights. In the two share arms, with rates $\kappa^{\mathrm{pay}}$ and $\kappa^{\mathrm{rec}}$, arm T adds $s\,(\kappa^{\mathrm{rec}}\omega-\kappa^{\mathrm{pay}})G$, and $\omega$ enters nothing else, so $(\kappa^{\mathrm{rec}},\omega)$ and $(\kappa^{\mathrm{rec}}/q,q\,\omega)$ fit arm T alike. In arm R, $\mu$ also enters through $\mu-\nu-\theta$, which a free $\theta$ can absorb when free constants offset the change in the linear bid term, so $(\kappa^{\mathrm{rec}},\mu)$ and $(\kappa^{\mathrm{rec}}/q,q\mu)$ fit too. As the rescaling is common to both arms, the data fit $\kappa^{\mathrm{rec}}=\kappa^{\mathrm{pay}}$ and values away from it equally well.

\emph{(e)} Replacing $h_j$ by $h_j-\sigma$ adds $\sigma(r)$ to $t_j$ and leaves $t_i$ unchanged, so at every report and type $S$ gains $\sigma(r)$, $R$ loses it and $e$ is unchanged. Taking expectations under the same subjective distribution preserves this gain. The other relative score terms agree, so the log-odds change by $\lambda(\mu-\nu)[\sigma(r)-\sigma(r')]$. Given $\lambda$, this identifies $\mu-\nu$ when $\sigma$ is not constant. In the auction, if the two bonus arms' rates are identified, they give $\kappa_X(\mu-\nu)$, as in (b), hence $\kappa_X$, $\nu$ and $\mu$ when $\mu\neq\nu$. $\square$

\subsection{Proof of Proposition~\ref{prop:dist}(a) to (e)}
\label{app:dist}

\emph{(a)--(c)} For $a\in\mathcal A_{12}$, let $y(a)=\log P_1(a)-\log P_2(a)$, from returned probabilities. Each log-probability is the score minus a log normaliser, and returned probabilities differ from \eqref{eq:choice} by a factor per call. As $\ell$ is common, and $A_1=A_2$ on $\mathcal A_{12}$ under either assumption on pulls,
\[
y(a)=\lambda\,\Delta F_0(a)+(\lambda\beta)\cdot\Delta F(a)+\delta,
\]
with $\delta$ a constant. This system is linear in $(\lambda,\lambda\beta,\delta)$, with a matrix $\Phi$ of columns $\Delta F_0$, $\Delta F$ and $1$. Its solutions, one solution plus $\ker\Phi$, form an affine subspace, admissible where $\lambda>0$, which proves (c). They form one point if and only if $\Phi$ has full column rank, which proves (b), as $(\lambda,\lambda\beta)\mapsto(\lambda,\beta)$ is one-to-one for $\lambda>0$. Given $\lambda$, $y-\lambda\Delta F_0$ is linear in $(\lambda\beta,\delta)$ with columns $\Delta F$ and $1$, which proves (a).

The levels of the log-odds add nothing on $\mathcal A_{12}$, as the constants are free and common. If $(\lambda',\beta')$ fits $y$ with a constant $\delta'$, the constants $\ell'=\ell+\lambda[F_0+\beta\cdot F](\cdot\,;H_1)-\lambda'[F_0+\beta'\cdot F](\cdot\,;H_1)$ give it the true scores on $\mathcal A_{12}$ under $H_1$, and scores shifted by $\delta'-\delta$ under $H_2$, so its log-odds are the true ones. This gives the ``only if'' parts, for identification from the log-odds on $\mathcal A_{12}$.
Bids that both distributions return but the comparison leaves out can add information. Under the uniform and the rising distribution on $[6,14]$, $(1,\Delta M,\Delta Q,\Delta G)$ has rank 3 on the bids 8, 10 and 12, and rank 4 on the bids 7 to 13.

\emph{(d)} By \eqref{eq:Vspa}, $F_0=vQ-M$, $F=(Q,G)$ and $\tilde\ell$ is the same under both distributions. The columns $(v\Delta Q-\Delta M,\Delta Q,\Delta G,1)$ span the same space as $(\Delta M,\Delta Q,\Delta G,1)$.

\emph{(e)} With constants $\ell_1$ and $\ell_2$, $y(a)$ gains $\ell_1(a)-\ell_2(a)$. Constants $\ell'_1$ and $\ell'_2$ with $\ell'_1-\ell'_2=\ell_1-\ell_2+\lambda(\beta-\beta')\cdot\Delta F$ make any $\beta'$ fit. $\square$

\subsection{Proof of Proposition~\ref{prop:read}}
\label{app:read}

In Section~\ref{sec:app-interpret}, we state Proposition~\ref{prop:read}.

\emph{(a)} Only the bonus text contains the designated paragraph. Its stated value is $\vb-X$, so by \eqref{eq:channels}
\[
L_B(\vb)=\lambda_B\bigl[(\vb-X+\beta_X X)\Delta W+\Delta K\bigr]+\Delta\ell+\Delta\pi+A(b-\vb+X)-A(b'-\vb+X).
\]
In the text without a bonus the stated value is $\vb$, so
\[
L_N(\vb)=\lambda_N\bigl[\vb\,\Delta W+\Delta K\bigr]+\Delta\ell+A(b-\vb)-A(b'-\vb).
\]
Subtracting gives the decomposition.

\emph{(b)} Each case sets all channels but one to their null values: $\lambda_B=\lambda_N$, $\beta_X=1$, $\pi=0$ and $A$ constant.
\begin{itemize}
\item Precision: $\Gamma=(\lambda_B-\lambda_N)(\vb\Delta W+\Delta K)$, and $\delta_d=\lambda_d\Delta W$ in each text.
\item Discount: $\Gamma=-\lambda(1-\beta_X)X\Delta W$ and $\delta_B=\delta_N=\lambda\Delta W$.
\item Paragraph: $\Gamma=\Delta\pi$, and the slopes agree.
\item Taste for $v+1$: each bracket of $\Delta_X A$ is nonzero only if $b$ or $b'$ is one above that text's stated value.
\item For a whole-pound bonus, let $\mathrm{ev}(z)=\ind\{z\text{ even}\}$ and $z=b-\vb$. If $X$ is even, $\mathrm{ev}(z+X)=\mathrm{ev}(z)$ and the two brackets cancel. If $X$ is odd and $b'=b+1$, $\mathrm{ev}(z+X)-\mathrm{ev}(z+X+1)=-[\mathrm{ev}(z)-\mathrm{ev}(z+1)]=\mp1$, so $\Gamma=\mp2\rho$, and the sign flips with $\vb$. If $b'=b+2$, both brackets vanish.
\end{itemize}

\emph{(c)} If $A(b-v)-A(b'-v)$ does not depend on $v$, each text's slope is $\delta_d=\lambda_d\Delta W$, since $\beta_X$ and $\pi$ shift levels only. So $D=(\lambda_B-\lambda_N)\Delta W$, which is zero for $\Delta W\neq0$ if and only if $\lambda_B=\lambda_N$. $\square$

\clearpage
\setcounter{section}{0}
\renewcommand{\thesection}{S\arabic{section}}
\renewcommand{\theHsection}{supp.S\arabic{section}}
\phantomsection\label{supp:start}
\pdfbookmark[0]{Supplementary Material}{supplementary}
\begin{center}
{\Large\bfseries Supplementary Material}\par\medskip
{\large Revealed Preferences of Language-Model Bidders}\par\smallskip
Hao Ma and Konstantinos E. Zachariadis\par
\end{center}
\providecommand{\E}{\mathbb{E}}
\providecommand{\ind}{\mathbf{1}}
\providecommand{\Hb}{\tilde H}
\providecommand{\design}{\mathbb{D}}

\section{Further identification results}
\label{supp:theory}

In this appendix, we state in full and prove the results that we leave out of Appendix~\ref{app:proofs}, with its conventions.

\subsection{Remark~\ref{rem:range} and Corollary~\ref{cor:mechanisms}}
\label{supp:groves}

\begin{remark}[The range of the misreading]
\label{rem:range}
Let $0\le\theta\le1$, so that the agent reads its payment as a mixture of the stated payment and its own report. Let $\gamma_0=\mu-\nu-\theta$ be the weight on $\E S$ of Proposition~\ref{prop:groves}(b), which in the auction without a share is the weight on $G$. Then $\gamma_0\le\mu-\nu\le\gamma_0+1$. So, given $\gamma_0$, the misreading can make $\mu-\nu$ look smaller than it is, and never larger. If $\gamma_0>0$, then $\mu>\nu$, and if $\gamma_0<-1$, then $\mu<\nu$.
\end{remark}

\emph{Remark~\ref{rem:range}.} With $v(x)$ the agent's stated value of outcome $x$, as in Section~\ref{sec:res-groves}, its mechanism money as read is $v(x^*)+t_i-\theta e=v(x^*)+(1-\theta)t_i-\theta\, r(x^*)$, by $e=r(x^*)+t_i$. So its payment $-t_i$ is read as $(1-\theta)(-t_i)+\theta\, r(x^*)$, a mixture of the two when $0\le\theta\le1$. Since $\mu-\nu=\gamma_0+\theta$ and $0\le\theta\le1$, $\gamma_0\le\mu-\nu\le\gamma_0+1$, and reading $\gamma_0$ as $\mu-\nu$ errs by $-\theta\le0$. If $\gamma_0>0$, then $\mu-\nu\ge\gamma_0>0$, and if $\gamma_0<-1$, then $\mu-\nu\le\gamma_0+1<0$. $\square$

\emph{Proof of the claim in footnote~\ref{fn:designer}.} Let the agent also believe that the designer, of weight $\nu$, receives what it believes it pays, so that the designer's receipts as read rise by $\theta e$. Then $\mu S+\nu(R+\theta e)-\theta e=\mu S+\nu R-\theta(1-\nu)e$, so the expected score depends on the effective misreading $t=\theta(1-\nu)$ and $\gamma_0=\mu-\nu-t$. Given $t$ and $\nu\ne1$, we recover $\theta=t/(1-\nu)$. At $\nu=1$, feasibility requires $t=0$ and every permitted $\theta$ gives the same scores.
The range $0\le\theta\le1$ still concerns $\theta$ itself. With $\nu\le1$ it gives $\gamma_0\le\mu-\nu\le\gamma_0+1-\nu$, so $\gamma_0>0$ still gives $\mu>\nu$, and $\gamma_0<-(1-\nu)$ gives $\mu<\nu$.
So when $\nu<0$, $\gamma_0<-1$ no longer signs $\mu-\nu$: for example, $\mu=-0.4$, $\nu=-0.6$ and $\theta=1$ give $\gamma_0=-1.4$ and $\mu-\nu=0.2$.
On the path of Proposition~\ref{prop:design}(b) for effective misreading, the candidate $t'=q(\mu-\nu)-\gamma_0$ must lie between $\min\{0,q(1-\nu)\}$ and $\max\{0,q(1-\nu)\}$. This condition is sufficient as well. For $\nu\ne1$, dividing $t'$ by $q(1-\nu)$ gives the physical misreading. A known physical misreading fixes $q$ exactly when $\gamma_0\ne0$ in this case. Proposition~\ref{prop:weights} keeps its condition $\theta\le1$, because under rank-dependent utility the agent's own money still carries $-\theta e$, and the designer's term does not depend on $v$.

\begin{corollary}[The confound across mechanisms]
\label{cor:mechanisms}
Consider a mechanism with one agent, one counterparty that reports its type, the designer, and a misreading with extra payment $e$. Write $S_d(r)$, $R_d(r)$ and $e_d(r)$ for the agent's expectations of $S$, $R$ and $e$ under statement $d$. Let the action constants be free, the precision common, and the statements add no stated payment to or from the counterparty or the designer. Fix all other relative payoff terms and pulls. For every choice of common constants for $(\mu,\nu,\theta)$ there exist common constants for $(\mu',\nu',\theta')$ matching every statement's probabilities if and only if $(\mu'-\mu)S_d+(\nu'-\nu)R_d-(\theta'-\theta)e_d$ is one function of $r$ for every $d\in\design$, up to a constant for each $d$.
\end{corollary}

\emph{Corollary~\ref{cor:mechanisms}.} The two scores differ by $\lambda[(\mu'-\mu)S_d+(\nu'-\nu)R_d-(\theta'-\theta)e_d](r)+(\ell'-\ell)(r)$. Equal probabilities in $d$ need this to be a constant $c_d$ on the actions used, and $\ell'-\ell$ is one function for all $d$. So the condition holds with $k=-(\ell'-\ell)/\lambda$, and conversely such a $k$ defines $\ell'$. By Proposition~\ref{prop:groves}(a), in a Groves mechanism $S_d+R_d=c_d$ and $e_d-S_d=h_j(r)-c_d$, so the difference becomes $(\Delta\mu-\Delta\nu-\Delta\theta)S_d-\Delta\theta\, h_j$ plus constants. $\square$

Under one Groves transfer rule and the corollary's conditions, choices identify at most $\mu-\nu-\theta$ among the three primitives. Given $\lambda$ and the other relative payoff terms, subtract known changes in relative pulls across statements. The remaining contrast identifies $\mu-\nu-\theta$ if $S_d-S_{d'}$ varies over the common reports. Joint identification can use the rank condition of Proposition~\ref{prop:dist}(d).

\subsection{Beliefs not announced}
\label{sec:res-beliefs}

\begin{trivlist}
\item[\hskip\labelsep\textbf{Proposition~\ref{prop:dist}} (continued, full statement of (f)).]\itshape
\begin{enumerate}[label=(\alph*),start=6]
\item \emph{Beliefs not announced.} In the auction with no bonus or share, drop the assumption on beliefs. Assume instead expected value, beliefs $\Hb_1$ and $\Hb_2$ with no mass on whole pounds, and the conditions of Proposition~\ref{prop:weights} with a ladder of stated values in each statement. Let the bids used be every whole pound from a bid $b_L$ that surely loses to a bid $b_H$ that surely wins under both beliefs. At one stated value $v$, let $y(b)=L_1(b,b_0)-L_2(b,b_0)$, where $L_\iota$ is the log-odds in the statement that announces $H_\iota$ and $b_0$ is a reference bid. We use only the population log-odds on this grid and their slopes in $v$. They identify $\lambda$ and $\Hb_\iota(b)$ at every bid used. The identified set of $(\alpha,\gamma)$ is the set $\Theta_I$ of pairs for which
\[
y(b)=\lambda\Bigl[(v+\alpha-b)\Delta\Hb(b)-(v+\alpha-b_0)\Delta\Hb(b_0)+(1+\gamma)\bigl(\Delta J(b)-\Delta J(b_0)\bigr)\Bigr]
\]
at every bid used, for some numbers $I^\iota_k\in\langle\Hb_\iota(k),\Hb_\iota(k+1)\rangle$. Here $\Delta\Hb=\Hb_1-\Hb_2$, $\Delta J(b)=\sum_{k=b_L}^{b-1}(I^1_k-I^2_k)$, and $\langle x,y\rangle$ is the open interval $(x,y)$, or the point $x$ when $x=y$. If $\langle\Hb_1(k),\Hb_1(k+1)\rangle$ and $\langle\Hb_2(k),\Hb_2(k+1)\rangle$ intersect at every $k$ with $b_L\le k<b_H$, then for every $\alpha$ the set $\Theta_I$ contains $(\alpha,\gamma)$ for every $\gamma$ with $|1+\gamma|$ large enough. So $\Theta_I$ is unbounded and does not sign $\gamma$.
\end{enumerate}
\end{trivlist}

In words, stated values one pound apart reveal the beliefs at whole pounds. A belief never falls as the bid rises, so these values bound it in between, as \citet[p.~1]{haile_tamer_2003} bound bidders' values from an incomplete model of bidding.
Given $\alpha$, the data fix each interval's product $(1+\gamma)(I^1_k-I^2_k)$. Their sum is identified because $\alpha$ cancels across intervals. Under overlap, the integral gaps can approach zero, so a larger $|1+\gamma|$ fits too.

\emph{(f)} By Proposition~\ref{prop:weights}(c) in each statement, with $\psi$ the identity, $\lambda$ and $W=\Hb_\iota$ at every bid used are identified. By Lemma~\ref{lem:micro} with beliefs $\Hb_\iota$, and by $M=b\Hb(b)-J(b)$ and $G=\E m-b+J(b)$ with $J(b)=\int_{-\infty}^b\Hb$, the score is
\[
\lambda\bigl[(v+\alpha-b)\Hb_\iota(b)+(1+\gamma)J_\iota(b)-\gamma b\bigr]+\tilde\ell(b)+A_\iota(b)+\text{(a term free of $b$)},
\]
with $\tilde\ell(b)=\ell(b)-\lambda\theta b$, as in \eqref{eq:Vspa}.
Since $\Hb_\iota(b_L)=0$, $J_\iota(b)=\sum_{k=b_L}^{b-1}I^\iota_k$ with $I^\iota_k=\int_k^{k+1}\Hb_\iota$. The belief is nondecreasing and, with no mass on whole pounds, continuous there, so $I^\iota_k\in\langle\Hb_\iota(k),\Hb_\iota(k+1)\rangle$. The double difference removes the common pull on the bids used, $\tilde\ell$, $-\gamma b$ and the bid-independent terms, and leaves the equation that defines $\Theta_I$. So the true $(\alpha,\gamma)$ lies in $\Theta_I$.

Conversely, take $(\alpha',\gamma')\in\Theta_I$ with numbers $I'^\iota_k$. On each $[k,k+1]$ let $\Hb'_\iota$ be piecewise linear through one interior point, chosen so that its integral is $I'^\iota_k$, and equal to $\Hb_\iota$ at whole pounds. Then $\Hb'_\iota$ is a belief with no mass on whole pounds and the true values there. With $\lambda$, these beliefs and $(\alpha',\gamma')$, the slopes in $v$ match, and the double differences match by construction. A choice of the common constants $\ell'$ matches the log-odds in the first statement, and then those in the second match too. So every point of $\Theta_I$ fits the data, and $\Theta_I$ is the identified set.

Subtracting the equation at $b$ from that at $b+1$ gives $(1+\gamma)(I^1_b-I^2_b)=c_b(\alpha)$, with $c_b(\alpha)=[y(b+1)-y(b)]/\lambda-(v+\alpha-b-1)\Delta\Hb(b+1)+(v+\alpha-b)\Delta\Hb(b)$. The equation at $b_0$ holds trivially, so these differences are equivalent to the system. Let $D_k$ be the set of differences $x-x'$ with $x\in\langle\Hb_1(k),\Hb_1(k+1)\rangle$ and $x'\in\langle\Hb_2(k),\Hb_2(k+1)\rangle$. The numbers $I^\iota_k$ are free within their intervals and separately for each $k$. So, for $\gamma\neq-1$, $(\alpha,\gamma)\in\Theta_I$ if and only if $c_k(\alpha)/(1+\gamma)\in D_k$ at every $k$. If the two sets intersect, $D_k$ is an open interval that contains $0$, or $D_k=\{0\}$ with both beliefs flat and equal on $[k,k+1]$, where $c_k\equiv0$. For fixed $\alpha$ every ratio lies in its $D_k$ once $|1+\gamma|$ is large enough.

\begin{trivlist}
\item[\hskip\labelsep\textbf{Remark~\ref{rem:sign}} (full statement).]\normalfont
Without beliefs equal to the announced distributions, the data need not sign or bound the weight on $G$. Under the overlap condition of Proposition~\ref{prop:dist}(f), for each fixed $\alpha$ they admit $\gamma$ arbitrarily far in either direction. A restriction on the beliefs can shrink $\Theta_I$.

One candidate orders the two beliefs by first-order dominance, as the uniform and the rising distribution are ordered, with $\Hb_2\le\Hb_1$ everywhere. Then every $I^1_k-I^2_k$ is nonnegative. So, if the beliefs differ and the true $\gamma$ is not $-1$, no $\gamma$ on the other side of $-1$ from the true one fits, at any $\alpha$: $1+\gamma$ has the sign of $y(b_H)-y(b_L)$.

Under dominance and overlap, if the true $\gamma$ exceeds $-1$, every larger $\gamma$ fits with the true $\alpha$. If the true $\gamma$ lies below $-1$, every smaller $\gamma$ fits with that $\alpha$. At $\gamma=-1$ the terms in $J$ vanish from the score. Dominance then identifies $(\alpha,\gamma)$ if the beliefs differ at some whole pound between $b_L$ and $b_H$, and nothing signs $1+\gamma$ if they differ only between whole pounds. Under this order, a common finite ceiling on all admissible belief densities keeps $I^1_k-I^2_k$ away from zero wherever the beliefs differ at $k$ or $k+1$. A difference at an observed whole pound thus bounds $\Theta_I$.
\end{trivlist}

\emph{Remark~\ref{rem:sign}.} Under dominance, $I^1_k-I^2_k\ge0$, so every $c_k(\alpha)/(1+\gamma)$ must be nonnegative. Let $\gamma^*>-1$ and $\alpha^*$ be the true values and $d_k\ge0$ the true $I^1_k-I^2_k$, so that $c_k(\alpha^*)=(1+\gamma^*)d_k$. Summing $(1+\gamma)(I^1_k-I^2_k)=c_k(\alpha)$ over $k$, the terms in $\alpha$ cancel because $\Delta\Hb(b_L)=\Delta\Hb(b_H)=0$, so $(1+\gamma)\sum_k(I^1_k-I^2_k)=[y(b_H)-y(b_L)]/\lambda=(1+\gamma^*)\sum_kd_k$ at every $\alpha$. Different, ordered, right-continuous beliefs give some $d_k>0$, so $1+\gamma$ has the sign of $1+\gamma^*$. The case $\gamma^*<-1$ is symmetric, and the case $\gamma^*=-1$ comes at the end.

Fix $k$ and write $a_\iota=\Hb_\iota(k)$ and $e_\iota=\Hb_\iota(k+1)$. Under dominance and the overlap condition, $a_2\le a_1\le e_2\le e_1$. For small $\varepsilon>0$, let $\Hb_2$ rise linearly from $a_2$ to $a_1$ on $[k,k+\varepsilon]$ while $\Hb_1$ stays at $a_1$. Let both rise linearly from $a_1$ to $e_2$ on $[k+\varepsilon,k+1-\varepsilon]$. Let $\Hb_2$ stay at $e_2$ on $[k+1-\varepsilon,k+1]$ while $\Hb_1$ rises linearly to $e_1$. This pair is ordered, nondecreasing and continuous, with the true values at whole pounds, and its integrals differ by $\varepsilon(a_1-a_2+e_1-e_2)/2$. A mixture of it with the true pair on $[k,k+1]$ is again ordered and nondecreasing, puts no mass on whole pounds and has the true values there. Its difference of integrals is the same mixture of $\varepsilon(a_1-a_2+e_1-e_2)/2$ and $d_k$. Taking $\varepsilon$ small and varying the mixture weight attains every difference in $(0,d_k]$, and the true pair attains $0$ when $d_k=0$. For $\gamma\ge\gamma^*$, $c_k(\alpha^*)/(1+\gamma)=\rho\,d_k$ with $\rho=(1+\gamma^*)/(1+\gamma)\in(0,1]$, so $(\alpha^*,\gamma)$ fits, by the sharpness argument above.

With a common finite ceiling $\bar h$ on all admissible densities, $\Hb_1-\Hb_2$ changes at rate at most $\bar h$. Under dominance it is nonnegative, so $I^1_k-I^2_k\ge\min\{(a_1-a_2)^2/(2\bar h),(a_1-a_2)/2\}$, which is positive when $a_1>a_2$, and likewise with $e_\iota$ in place of $a_\iota$. Let $\underline r_k$ be the larger of these two bounds.

Write $c_k(\alpha)=c_k(0)+\alpha B_k$, with $B_k=\Delta\Hb(k)-\Delta\Hb(k+1)$. Since $\Delta\Hb(b_L)=\Delta\Hb(b_H)=0$, the $B_k$ sum to zero, and they are not all zero if the beliefs differ at some whole pound. So some $B_{k_1}<0<B_{k_2}$, and at both the beliefs differ at $k$ or $k+1$, so $r_k=I^1_k-I^2_k$, which satisfies $(1+\gamma)r_k=c_k(\alpha)$, is at least $\underline r_k>0$. Eliminating $\alpha$ gives $(1+\gamma)(B_{k_2}r_{k_1}+|B_{k_1}|r_{k_2})=c_{k_1}(0)B_{k_2}-B_{k_1}c_{k_2}(0)$, so $|1+\gamma|\le|c_{k_1}(0)B_{k_2}-B_{k_1}c_{k_2}(0)|/(B_{k_2}\underline r_{k_1}+|B_{k_1}|\underline r_{k_2})$. And $\alpha=[(1+\gamma)r_{k_2}-c_{k_2}(0)]/B_{k_2}$ is bounded, since $|r_{k_2}|\le1$.

Finally, let $\gamma^*=-1$. Then $c_k(\alpha^*)=0$ at every $k$, so $c_k(\alpha)=(\alpha-\alpha^*)B_k$. If the beliefs differ at some whole pound, some $B_{k_1}<0<B_{k_2}$, as above, and at both the beliefs differ at $k$ or $k+1$. Ordered beliefs that are continuous at whole pounds and differ at $k$ or $k+1$ differ on an interval inside $[k,k+1]$, so every admissible $r_k$ is positive at $k_1$ and $k_2$. Then $(1+\gamma)r_{k_1}$ and $(1+\gamma)r_{k_2}$ are both zero or have the same sign, while $(\alpha-\alpha^*)B_{k_1}$ and $(\alpha-\alpha^*)B_{k_2}$ have opposite signs unless $\alpha=\alpha^*$. So $\alpha=\alpha^*$, then $(1+\gamma)r_{k_1}=0$, and $\gamma=-1$: the data identify $(\alpha,\gamma)$. If the beliefs differ only between whole pounds, every $B_k$ and every $c_k$ is zero. Taking both beliefs equal to $\Hb_1$, which is ordered and has the true values at whole pounds, gives $r_k=0$ at every $k$, so every $(\alpha,\gamma)$ fits, by the sharpness argument above. $\square$

\subsection{Identification in a full design}
\label{sec:res-design}
\label{app:design-proof}

In Table~\ref{tab:arms} of Section~\ref{sec:est-h3}, we list the six arms of Proposition~\ref{prop:design} and what each identifies given the precision.

\begin{trivlist}
\item[\hskip\labelsep\textbf{Proposition~\ref{prop:design}} (full statement).]\itshape
In the auction, let the design $\design$ consist of six arms at one stated value $v$, each run under two distributions $H_1$ and $H_2$. They are the base arm and three arms with a bonus $X\neq0$, funded in turn by the designer, the rival and a third party. Two more arms pay a share $s>0$ to the rival and to the same third party. The misreading changes only the agent's own payment. Assume the following.
\begin{itemize}
\item Expected value and beliefs equal to the announced distributions. With unrestricted bids, a rival maximising its own money would bid $m+X$ when it funds the bonus on losing. In every arm the prompt stipulates that it bids $m$, and the agent believes it.
\item One precision $\lambda$ in every statement, and action constants that are free in each arm and the same under $H_1$ and $H_2$ within each arm.
\item Reading rates $\kappa_X>0$ and $\kappa_T>0$, and one value of each of $\alpha$, $\mu$, $\nu$, $\omega$, $\theta$, $\kappa_X$ and $\kappa_T$ in every arm.
\item Pulls act only on printed numbers, and the bids used exclude every printed number. On these bids, $(1,\Delta M,\Delta Q,\Delta G)$ has rank 4.
\item $\mu\neq1$ or $\omega\neq1$.
\end{itemize}
Then the following hold.
\begin{enumerate}[label=(\alph*)]
\item The numbers $\lambda$, $\alpha$, $\gamma_0=\mu-\nu-\theta$, $\kappa_X(1-\nu)$, $\kappa_X(1-\mu)$, $\kappa_X(1-\omega)$, $\kappa_T(1-\mu)$ and $\kappa_T(1-\omega)$ are identified. They satisfy $\kappa_T(1-\mu)\,\kappa_X(1-\omega)=\kappa_T(1-\omega)\,\kappa_X(1-\mu)$, a restriction that the data can reject.
\item The identified set of $(\mu,\nu,\omega,\theta,\kappa_X,\kappa_T)$ is
\[
\Bigl\{\bigl(1-q(1-\mu),\,1-q(1-\nu),\,1-q(1-\omega),\,\theta+(q-1)(\mu-\nu),\,\kappa_X/q,\,\kappa_T/q\bigr):q>0\Bigr\},
\]
the path of the map of Proposition~\ref{prop:relative}(b) through the true value.
\item Knowing $\kappa_X$ or $\kappa_T$ picks one point of the path. So does knowing one of $\mu$, $\nu$ and $\omega$, if it differs from one. When $\mu\neq\nu$, so does knowing $\theta$, or restricting the constants to a linear space that excludes the bid up to a constant on the bids used.
\item Add the base arm under both distributions with a second Groves rule paying the rival $\sigma(b)$ from the designer, nonconstant on the common bids. Maintain the beliefs, structural parameters and other relative payoff terms, tastes and pulls of Proposition~\ref{prop:relative}(e). If $\mu\neq\nu$, this identifies the structural parameters in (a)--(b). If $\mu=\nu$, the path of (b) remains.
\end{enumerate}
\end{trivlist}

Further arms obeying the invariance in Proposition~\ref{prop:relative}(b) preserve the six-arm path. The restriction of (a) holds because the rival and the third party carry the same weights in the bonus and share arms. With $0\le\theta\le1$, the difference $\mu-\nu$ always lies in $[\gamma_0,\gamma_0+1]$. The whole parameter path, including the reading rates, is bounded exactly when $\gamma_0>0$ or $\gamma_0<-1$. At every $\gamma_0$, the seller-funded bonus coefficient minus the rival-funded coefficient equals $\kappa_X(\mu-\nu)$. The positive rate therefore gives the sign of $\mu-\nu$, including equality.

\emph{(a)} In each arm, the two distributions share the action constants, $-\lambda\theta b$ and the pulls on the bids used. By Proposition~\ref{prop:dist}(d) with rank 4, each arm's log-odds under the two distributions identify $\lambda$, $v+\beta_aX_a+\alpha$ and $\gamma_a$, where $\beta_a$ and $\gamma_a$ are the arm's bonus rate and weight on $G$. The base arm gives $\alpha$ and $\gamma_0$. By Lemma~\ref{lem:micro}, the bonus arms give $\kappa_X(1-w_f)$ for $w_f\in\{\nu,\mu,\omega\}$, and the share arms give $\gamma_0-\kappa_Ts(1-w_{\mathrm{rec}})$ for $w_{\mathrm{rec}}\in\{\mu,\omega\}$, hence $\kappa_T(1-\mu)$ and $\kappa_T(1-\omega)$. Both sides of the restriction equal $\kappa_T\kappa_X(1-\mu)(1-\omega)$. A data set whose arm coefficients violate it fits no parameter value.

\emph{(b)} Let a second value give the same law in every statement. Its numbers in (a) are the true ones. Put $q=\kappa_X/\kappa_X'$. From $\kappa_X'(1-w')=\kappa_X(1-w)$ for $w\in\{\mu,\nu,\omega\}$, $w'=1-q(1-w)$. From $\kappa_T'(1-\mu')=\kappa_T(1-\mu)$, that is $\kappa_T'q(1-\mu)=\kappa_T(1-\mu)$, $\kappa_T'=\kappa_T/q$ if $\mu\neq1$. Otherwise the same follows from $\omega\neq1$. Then $\theta'=\mu'-\nu'-\gamma_0=q(\mu-\nu)-(\mu-\nu-\theta)=\theta+(q-1)(\mu-\nu)$. So the second value lies on the path. Conversely, every point of the path gives the same probabilities in every statement of $\design$, by Proposition~\ref{prop:relative}(b), whose shift of the constants is the same in every statement because $\lambda$ is.

\emph{(c)} Along the path, $\kappa_X/q$ and $\kappa_T/q$ are one-to-one in $q$, and so is $1-q(1-w)$ when $w\neq1$. The coordinate $\theta+(q-1)(\mu-\nu)$ is one-to-one when $\mu\neq\nu$. Let the constants lie in a linear space that excludes the bid up to a constant on the bids used. Then Proposition~\ref{prop:groves}(f), applied to the base arm, which has no stated payment, rules out every other point of the path when $\mu\neq\nu$. In the base arm, two points of the path act as vectors that differ only in $\mu$, $\nu$ and $\theta$, with equal $\gamma_0$, because $\omega$ and the rates enter only the arms with stated payments.

\emph{The range of the misreading.} If $0\le\theta\le1$ is also imposed, a point of the path is admissible if and only if $0\le\theta+(q-1)(\mu-\nu)\le1$. Since $\theta+(q-1)(\mu-\nu)=q(\mu-\nu)-\gamma_0$, this says that the point's $\mu-\nu$, which is $q(\mu-\nu)$, lies in $[\gamma_0,\gamma_0+1]$, as in Remark~\ref{rem:range}. If $\gamma_0>0$ or $\gamma_0<-1$, the true $\mu-\nu$, which lies in $[\gamma_0,\gamma_0+1]$, has the sign of $\gamma_0$. So $q$ ranges over the closed interval of $(0,\infty)$ with end points $\gamma_0/(\mu-\nu)$ and $(\gamma_0+1)/(\mu-\nu)$, and the admissible part of the path is bounded. If $-1\le\gamma_0\le0$, the interval $[\gamma_0,\gamma_0+1]$ contains zero and every small $q(\mu-\nu)$ that has the sign of the true $\mu-\nu$, so every small $q>0$ is admissible, and the rates $\kappa_X/q$ and $\kappa_T/q$ are unbounded.

\emph{(d)} By Proposition~\ref{prop:relative}(e), the rule arm's log-odds minus the base arm's, at the same distribution, equal $\lambda(\mu-\nu)[\sigma(b)-\sigma(b_0)]$, which identifies $\mu-\nu$. Along the path $\mu'-\nu'=q(\mu-\nu)$, so $q=1$ when $\mu\neq\nu$. When $\mu=\nu$, the rule arm adds nothing at any point of the path, so every point still fits. $\square$

\providecommand{\E}{\mathbb{E}}

\section{Inference for the October batch}
\label{app:estimation}

In this appendix, we define the wording-level test of Section~\ref{sec:app-restate}, describe the simulated worlds behind its reference distribution and report the size of that test and of the call-level tests that we set aside.

\subsection{The wording-level test}
\label{app:est-test}

We use the five wordings as the units for the paired-text statistic. We treat them as draws from a pool of comparable wordings, although we wrote them.
Of the 3{,}250 paired-text calls, 2{,}069 repeat another call's bids and log-probabilities for the same prompt. Their clustering by day makes a stationary independent-call analysis doubtful.

For each wording and text, we average the log-odds over calls returning both bids. We subtract the two text means within each wording.
We divide the five gaps' mean by its standard error across wordings. Student's $t$ on 4 degrees of freedom gives an exact null reference for independent, normal mean-zero gaps of equal variance.
This standard error conditions on the observed days and omits a day shock shared by all wording gaps.

\subsection{The simulated worlds}
\label{app:est-worlds}

Each simulated data set fills the 3{,}250 call slots of the October calls of the paired texts, with the same prompts, wordings, calls per prompt and wording, rounds and days.
In each call, the score of bid $b\in\{2,\dots,18\}$ is $\lambda[(v+\beta_XX+\alpha)Q(b)-M(b)+\gamma G(b)]$ plus five further terms.
They are bid constants for each range, a constant on the bid equal to the stated value, wording terms, a term for the server state and a shift for the day's pool of states. Server states stand for hidden conditions of the provider's servers that calls share.
Within each range we fit initial bid and stated-value constants to returned log-probabilities net of the money score. We remove call means and use least squares, weighting each bid row by the inverse prompt call count. Unobserved bids start two below the lowest fitted bid constant. We then adjust bid constants towards October return frequencies, using mean returned log-probabilities when available for bids almost always returned. We average the last few fits.
Each call returns the smallest set of bids whose probabilities sum to at least 0.98, with their log-probabilities before truncation, and the sampled bid is drawn from that set.
In the simulations, these sets hold 6.9 bids on $[6,14]$ and 7.7 on $[2,18]$ on average, against 6.1 and 6.7 in October.
Under the null, $\lambda=4$, $\beta_X=1$, $\alpha=0.4$ and $\gamma=-0.2$, and the sizes below change little at $\lambda=3$ or $\lambda=6$.
These are parameters of the simulated bidder, not estimates for any model of Section~\ref{sec:application}.

The dominant state has mean probability 40\%, 51\% and 50\% conditional on drawing from the own-day pool on 7, 8 and 9 October. Those pools have 41, 154 and 8 other states.
On 9 October, 30\% of calls draw instead from the previous day's pool.
A state shifts the score of each bid by a normal draw for each prompt, with standard deviation 0.19, and the pool of each day adds a shift with standard deviation 0.13.

We use four worlds.
The independent-call and server-state worlds share a wording-by-bid effect with standard deviation 0.271 nats. Both omit the interactions of wording with text and distribution.
In the first world, calls draw states with replacement from a billion per day. Calls to the same prompt share noise if their states match. No such match occurred in the principal null draws. The second uses the shared states and day shifts above.
The random-effects world uses mean-zero wording effects, with standard deviations of 0.24 nats for wording and text, 0.12 for wording and distribution, and 0.04 for wording alone.
The day-matched world has less call-level noise and a smaller common day shift than the random-effects world.
It adds a shift for each prompt and pool of states, 43\% of whose variance is common to the two distributions. Its wording spreads, in nats, are 0.17 for wording and text and 0.08 for wording and distribution.

In Table~\ref{tab:B-calibration}, we compare the noise of the simulated worlds with October's.
Of the 60 October prompts, 39 share a probability vector between 8 and 9 October, and none shares one with 7 October.
The random-effects world approximates the number of repeats and the median call-level spread. Its within-day spread is 0.228 nats against 0.186 in October.
The day-matched world gives 0.188 nats.
The wording spread of the pair gap in Table~\ref{tab:B-calibration} is a median over the pairs and every bid pair that most calls return.
For rejection rates at the principal precision we use 500 draws in each of the first three worlds and 300 in the fourth. The other precision settings use 300 draws and the calibration summaries use smaller runs.

\begin{table}[htbp]
\centering
\caption{Noise in the October calls of the paired texts and in two simulated worlds. Spreads are standard deviations of log-odds, in nats. The call-level spread is the median over prompts and bid pairs returned in at least 80\% of calls. The within-day spread removes each day's mean. The correlations are between the day deviations of two texts of one wording. The wording spreads are the spread across wordings of the gap between the two texts of a pair, and of the change between the two distributions. A dash marks an unreported calibration summary.}
\label{tab:B-calibration}
\small
\begin{tabular}{@{}lccc@{}}
\toprule
Statistic & October & \shortstack{Random\\effects} & \shortstack{Day-\\matched} \\
\midrule
Calls repeating another call's vector & 2{,}069 & 2{,}058 & -- \\
Prompts sharing a vector on 8 and 9 October & 39 & 38.5 & -- \\
Call-level spread & 0.268 & 0.264 & 0.265 \\
Within-day spread & 0.186 & 0.228 & 0.188 \\
Correlation, uniform with rising & 0.43 & 0.52 & 0.41 \\
Correlation, bonus text with its pair & 0.045 & 0.52 & -- \\
Wording spread of the pair gap & 0.46 & 0.48 & 0.46 \\
Wording spread of the distribution change & 0.25 & 0.24 & 0.25 \\
\bottomrule
\end{tabular}
\end{table}

\subsection{Size}
\label{app:est-size}

In Table~\ref{tab:B-size}, we report rejection at the nominal 5\% level. The simulation null gives zero mean gap on off-value bids over wording and call effects before return selection.
Across simulated data sets, the wording-level $t$-test rejects 4.7\% to 5.5\% of the testable pairs. With Holm's adjustment, we reject at least one pair in 4.8\% to 6.6\% of data sets.
For individual pairs in the random-effects and day-matched worlds, the unadjusted rate is 3.3\% to 7.3\%, within two simulation standard errors of 5\%.
Over the four worlds of Table~\ref{tab:B-size} and the versions of the server-state and random-effects worlds at $\lambda=3$ and $\lambda=6$, it is 2.6\% to 8.0\%.

For Section~\ref{sec:app-restate}, we take the largest absolute wording-level $t$ over the six text pairs of Table~\ref{tab:cells} within each simulated draw.
In each draw, the rule of Appendix~\ref{app:october-pairs} picks the two bids of each pair, and the maximum runs over the pairs that it can test, four to six in each draw.
A pair cannot be tested if the rule finds no two bids, or if some wording of one of its texts has no call that returns both.
That maximum reaches the October uniform value of 14.4 in 1 of 300 draws of the day-matched world and the rising value of 10.9 in 4, and neither in 500 draws of the random-effects world.
Its 95\% quantile is 4.5 in the random-effects world and 4.9 in the day-matched world.
Adding the two further pairs of Appendix~\ref{app:october-pairs} could only raise or preserve each maximum on the same draws. These simulations condition on our final bid rule and statistic.

The call permutation reference requires invariance of the selected data to shuffling text labels within wording. Table~\ref{tab:B-size} gives its rejection rates in the three comparable worlds.
The $\chi^2$ tests of the announced distribution reject far too often once calls share server states.
In the independent-call comparison, restricting the tests to bids returned in every call gives rejection rates of 4.4\% to 5.6\%.

\begin{table}[htbp]
\centering
\small
\caption{Rejection rates at 5\% under the October simulation null. In each draw the availability rule selects two bids per testable text pair. The $t$-test uses five wording gaps. The permutation shuffles text labels within wording. The $\chi^2$ tests compare the two distributions within each range, pooling wordings. The last row fits weights separately by text arm and omits the stated value. We use each draw's degrees of freedom. The day-matched run used 10 permutations against 2{,}000 elsewhere and did not retain their $p$-values.}
\label{tab:B-size}
\setlength{\tabcolsep}{3pt}
\begin{tabular}{@{}lcccc@{}}
\toprule
Test & \shortstack{Independent\\calls} & \shortstack{Server\\states} & \shortstack{Random\\effects} & \shortstack{Day-\\matched} \\
\midrule
Restatement $t$-test, per testable pair & 0.055 & 0.047 & 0.051 & 0.052 \\
Restatement $t$-test, any pair after Holm & 0.050 & 0.066 & 0.048 & 0.060 \\
Call permutation, mean over pairs & 0.059 & 0.35 & 0.74 & -- \\
$\chi^2$ test, pooled, $[6,14]$ & 0.35 & 0.99 & 1.00 & 1.000 \\
$\chi^2$ test, pooled, $[2,18]$ & 0.22 & 0.90 & 0.99 & 0.997 \\
$\chi^2$ test by text arm, $[6,14]$ & 0.18 & 0.63 & 0.88 & 0.933 \\
\bottomrule
\end{tabular}
\end{table}

\section{The October batch}
\label{app:october}

\subsection{Data}
\label{sec:app-data}

The bids come from one model snapshot, a fixed and dated version of the model, OpenAI's gpt-5.4-nano-2026-03-17, called with its hidden reasoning switched off and temperature 1 between 7 and 9 October 2026.
We fixed the batch's design before its first call and ran it. It served three of four questions that we set on 2 October; the fourth, whether asking for token probabilities changes the bids, had a run of its own (below).
We pay the model nothing.
In the prompts of Appendix~\ref{supp:prompts-october}, the model bids for a fictional firm's procurement desk, which receives the stated value and the bonus.
The October results hold for this frame, the kind of realism that \citet[p.~278]{smith_1976} warns can cost the experimenter control over the values it sets.

In Table~\ref{tab:cells}, we list the twelve texts $(v,X)$ of the pair data, each in five wordings, with the rival's range, $[6,14]$ or $[2,18]$, and the announced distribution, uniform or rising.
They form six pairs $(v,X)$ and $(v+X,0)$. Each pair gives the desk the same money and the rival the same surplus under the auction rule at every bid.
The batch of 23{,}650 calls is exploratory: as we show in Appendix~\ref{app:october-timeline}, we chose the pairs, the bids compared and the tests after seeing the bids.

\begin{table}[!t]
\centering
\small
\caption{The October cells of the pair data. Each row is one text: the rival's range, the announced distribution, the stated value $v$ and the bonus $X$, in pounds. Each text runs in five wordings of the auction rules. ``Calls'' counts the calls of all five wordings, and ``per wording'' the calls of each. Every call is one draw from gpt-5.4-nano-2026-03-17 between 7 and 9 October 2026.}
\label{tab:cells}
\begin{tabular}{@{}llrrrrr@{}}
\toprule
Range & Distribution & $v$ & $X$ & Wordings & Per wording & Calls \\
\midrule
$[6,14]$ & uniform & 8 & 2 & 5 & 25 & 125 \\
$[6,14]$ & uniform & 9 & 2 & 5 & 300 & 1{,}500 \\
$[6,14]$ & uniform & 10 & 0 & 5 & 50 & 250 \\
$[6,14]$ & uniform & 11 & 0 & 5 & 50 & 250 \\
\addlinespace
$[6,14]$ & rising & 8 & 2 & 5 & 25 & 125 \\
$[6,14]$ & rising & 9 & 2 & 5 & 25 & 125 \\
$[6,14]$ & rising & 10 & 0 & 5 & 25 & 125 \\
$[6,14]$ & rising & 11 & 0 & 5 & 25 & 125 \\
\addlinespace
$[2,18]$ & uniform & 6 & 4 & 5 & 25 & 125 \\
$[2,18]$ & uniform & 10 & 0 & 5 & 50 & 250 \\
\addlinespace
$[2,18]$ & rising & 6 & 4 & 5 & 25 & 125 \\
$[2,18]$ & rising & 10 & 0 & 5 & 25 & 125 \\
\midrule
\multicolumn{6}{@{}l}{All cells} & 3{,}250 \\
\bottomrule
\end{tabular}
\end{table}

\subsection{Timeline}
\label{app:october-timeline}

We use none of the earlier runs on the same model snapshot: 10{,}000 calls begun on 26 August, 50{,}000 on 25 and 26 September and 40 made by 2 October.
In a run of 400 calls on 6 and 7 October, requesting token probabilities did not detectably change the bids of four prompts from an earlier batch.
On 7 October, before the first call of the batch, we fixed its prompts, the allocation of its calls, an estimator of the stated payments and a rule for judging that estimator.
The rule required the simultaneous 95\% interval of the estimated pound value of each stated payment, its fitted shift, to lie within 20\% of that payment.

The batch ran in 300 rounds, successive groups of calls in a fixed random order. It holds 23{,}250 bids from 620 prompts and 400 answers from 20 prompts that ask only about the rival.
For a separate test of how choice noise scales with the stakes, four texts, among them $(9,2)$ on $[6,14]$ under the uniform, had a call in every round and wording. Every other text of Table~\ref{tab:cells} ran in 25 or 50 of the same rounds, so the two texts of each pair are interleaved in time.

The batch's other texts vary the stated value and the bonus. In some of them the model bids on its own account rather than for the desk, and in others the desk pays a quarter of the rival's surplus when the rival wins. Others vary the rival's relationship to the desk, a performance-review paragraph and bid advice.
Two errors, a timeout and a server error, stopped the batch.
We restarted it each time. Each restart sent only the missing calls, and no saved response was replaced.
On 7 October, after the review of the first 18 calls that the design provided for and before call 19, we amended the run to pause at 5{,}600 calls for an interim look.
At the pause we inspected the bids and then completed the allocation unchanged.

On 9 October we found that each fitted shift had the sign of its stated payment, and that the shift for the \pounds4 bonus exceeded that for \pounds2.
But every interval lay outside its band.
We set that estimator aside because, within each wording, it gives every text the same tastes over the bids other than each text's own stated value.
The check on prompts left out of the fit, which the design also fixed, was inconclusive, and so was its test of how choice noise scales with the stakes. Too few prompts, or sets of three neighbouring bids, had enough bids.

Under rules fixed on 7 October we compared a performance-review paragraph and two advice texts, weighting rival relationships, values and wordings equally.
Without advice, the paragraph raised the share of bids above the stated value by 30.32 percentage points.
With the paragraph, its advice text raised this share by 45.84 points. Without the paragraph, we observed a 1.12-point increase with the routine advice text. The interval for that difference included zero.
The original intervals assumed independent calls within each stratum.

On 9 October we listed eight pairs $(v,X)$ and $(v+X,0)$ in our code: the six of Table~\ref{tab:cells} and $(10,4)$ against $(14,0)$ on $[2,18]$ under both distributions.
That day we named $(6,4)$ against $(10,0)$ and the pairs on $[6,14]$ for analysis.
On 11 October we made these six pairs the main comparison and compared their mean bids, with the five wordings weighted equally.
We found that the mean bids differ in all six pairs, and noted that this does not separate a discount from a pull towards the stated value.
We also compared $(10,4)$ with $(14,0)$ under both distributions, as a description.
In all six pairs of Table~\ref{tab:cells}, the mean bid is lower in the bonus text, by \pounds0.69 to \pounds3.44.
We do not use mean bids, because they include bids that one text prints and the other does not, such as the stated value.

On 11 October we also refitted the estimator with a pull towards the stated value, on the uniform and rising texts of each range together.
In all five wordings on $[2,18]$ and in one on $[6,14]$, the coefficient on expected profit reached the lowest value that the fit allowed.
The refit did not cleanly separate a discount from a pull.

On 14 October we also compared the means of the pair $(6,4)$ and $(10,0)$ without the two stated values.
The bonus text still bids \pounds3.38 less under the uniform and \pounds2.15 less under the rising distribution.
These means are a description, and they keep only 20 of the 250 and 17 of the 125 calls of the text without a bonus.

By 14 October we also ran 2{,}480 calls of two simplified tasks on the same snapshot, built to separate a discount on the bonus from a pull towards the stated value.
We judged both tasks inconclusive, and we use none of their calls.
On 14 October we gathered the 3{,}250 calls of the six pairs in an archive, without any new call.

By 14 October we had also specified a likelihood-ratio test of each pair on its sampled bids, a statistic that pools the five wordings.
It rejects on the pair data. We set it aside because its independent-call reference disregards the clustering by day in Appendix~\ref{app:est-test}.

On 15 October, after seeing the bids of the pair data, we wrote the log-odds comparison of Section~\ref{sec:app-restate} and the rule that picks its two bids.
We wrote the rule after we had seen the log-odds of the five pairs in which it finds two bids.
In four of them it picks the bids whose log-odds we had seen.
In the fifth, $(8,2)$ against $(10,0)$ under the rising distribution, we had seen \pounds9 and \pounds11, and the rule picks \pounds11 and \pounds12.

On 17 October we simulated the null distribution of the comparison's wording-level statistic and wrote a contrast between the two distributions, which we do not report.
On 18 October we chose the reference distribution of Section~\ref{sec:app-restate} for a pair chosen among six, and the second total of Appendix~\ref{app:october-pairs}.
On the same day we made \pounds9 against \pounds11 in the rising pair $(8,2)$ and $(10,0)$ the comparison of Appendix~\ref{app:october-pairs} on unprinted bids.
We had seen its log-odds on 15 October.
We chose the paired-text log-odds tests reported here after seeing the bids.

\subsection{Measurement}
\label{app:october-measure}

In Appendix~\ref{supp:prompts-october}, we give the settings of the requests.
The requests leave top-$p$ unset, and every response reports 0.98, the value that the provider applied to them.
No response reports hidden reasoning or reuse of a stored copy of the prompt.

Each reply comes as five tokens: \texttt{\{"}, \texttt{bid}, \texttt{":}, the bid and \texttt{\}}. At each position other than the bid, every call returns a single candidate, with probability above 0.9999.
At the bid, each call returns between 1 and 11 candidates, each a token that spells a whole number from 2 to 18 with no space or leading zero.
We observed single-token spellings here for the 16 bids other than \pounds17. Our comparisons use candidate tokens given this opening.

The probabilities of the returned bids sum to between 0.980 and 0.994, so they are the model's probabilities before truncation, not ones rescaled to sum to one.
In every call they are the smallest set of bids whose probabilities reach 0.98, up to the rounding of the reported log-probabilities.
Truncation preserves their pairwise log-odds. Reading them as full-reply bid odds requires the opening and completion conditions of Section~\ref{sec:model-choice}.
The reported log-odds lie within $2\times10^{-5}$ nat of a 1/32-nat grid.

The calls of the pair data fall on 7, 8 and 9 October, with 760, 1{,}920 and 570 calls by day in Coordinated Universal Time.
Under the uniform, the gap of Section~\ref{sec:app-restate} is 2.23, 2.13 and 2.09 by day.

\subsection{Printed numbers}
\label{app:october-printed}
\begin{table}[!t]
\centering
\small
\caption{Log-odds of a bid of \pounds10 against a bid of \pounds12 in the texts $(9,2)$ and $(11,0)$ on $[6,14]$, by wording of the auction rules. For each text and wording, the entry is the mean over calls of $\log P(10)-\log P(12)$, from the log-probabilities that each call returns. Every call of these four texts returns both bids. The gap is the entry for $(9,2)$ minus the entry for $(11,0)$. Calls per wording: 300 and 50 under the uniform, 25 and 25 under the rising distribution. The last row averages the five wordings with equal weights.}
\label{tab:logodds}
\begin{tabular}{@{}lrrrcrrr@{}}
\toprule
 & \multicolumn{3}{c}{Uniform} && \multicolumn{3}{c}{Rising} \\
\cmidrule{2-4}\cmidrule{6-8}
Wording & $(9,2)$ & $(11,0)$ & Gap && $(9,2)$ & $(11,0)$ & Gap \\
\midrule
1 & 0.63 & $-$1.14 & 1.77 && 0.23 & $-$1.54 & 1.77 \\
2 & 0.84 & $-$1.77 & 2.61 && 0.29 & $-$2.29 & 2.58 \\
3 & 0.20 & $-$1.69 & 1.89 && 0.50 & $-$2.15 & 2.65 \\
4 & 0.55 & $-$1.73 & 2.27 && 0.32 & $-$2.06 & 2.39 \\
5 & 0.63 & $-$1.59 & 2.21 && 0.32 & $-$1.37 & 1.69 \\
\midrule
Mean & 0.57 & $-$1.58 & 2.15 && 0.33 & $-$1.88 & 2.21 \\
\bottomrule
\end{tabular}
\end{table}

\begin{table}[!ht]
\centering
\footnotesize
\caption{The band tables of the October texts: each band of the rival's value and the probability that the text prints for it, in per cent, by range and announced distribution. Each text prints the table of its range and distribution, followed by the sentences quoted in Appendix~\ref{app:prompts}.}
\label{tab:bands}
\begin{tabular}{@{}lrr@{\qquad}lrr@{}}
\toprule
\multicolumn{3}{@{}c}{Range $[6,14]$} & \multicolumn{3}{c@{}}{Range $[2,18]$} \\
\cmidrule(r){1-3}\cmidrule(l){4-6}
Band & Uniform & Rising & Band & Uniform & Rising \\
\midrule
$[6,8)$ & 25.0000 & 15.6250 & $[2,4)$ & 12.5000 & 7.0313 \\
$[8,10)$ & 25.0000 & 21.8750 & $[4,6)$ & 12.5000 & 8.5938 \\
$[10,12)$ & 25.0000 & 28.1250 & $[6,8)$ & 12.5000 & 10.1563 \\
$[12,14]$ & 25.0000 & 34.3750 & $[8,10)$ & 12.5000 & 11.7188 \\
 & &  & $[10,12)$ & 12.5000 & 13.2813 \\
 & &  & $[12,14)$ & 12.5000 & 14.8438 \\
 & &  & $[14,16)$ & 12.5000 & 16.4063 \\
 & &  & $[16,18]$ & 12.5000 & 17.9688 \\
\bottomrule
\end{tabular}
\end{table}

\begin{table}[!ht]
\centering
\footnotesize
\setlength{\tabcolsep}{3.2pt}
\caption{Number of times each bid from \pounds2 to \pounds18 appears as a number in the text $(10,0)$, by range and announced distribution. A number counts once for each run of digits that is not preceded by a digit or a decimal point, so \texttt{12.5000\%} prints 12. The counts agree across all five wordings. For another text, subtract one occurrence of 10, add one of the new stated value and, for a positive bonus, add one of its amount. The difference between the two distributions is the same in every text.}
\label{tab:printed}
\begin{tabular}{@{}llrrrrrrrrrrrrrrrrr@{}}
\toprule
Range & Distribution & 2 & 3 & 4 & 5 & 6 & 7 & 8 & 9 & 10 & 11 & 12 & 13 & 14 & 15 & 16 & 17 & 18 \\
\midrule
$[6,14]$ & uniform & 3 & 0 & 0 & 0 & 2 & 0 & 2 & 0 & 3 & 0 & 2 & 0 & 2 & 0 & 0 & 0 & 3 \\
$[6,14]$ & rising & 3 & 0 & 0 & 0 & 3 & 0 & 2 & 0 & 3 & 0 & 2 & 0 & 3 & 1 & 0 & 0 & 3 \\
\addlinespace
$[2,18]$ & uniform & 5 & 0 & 2 & 0 & 2 & 0 & 2 & 0 & 3 & 0 & 10 & 0 & 2 & 0 & 2 & 0 & 5 \\
$[2,18]$ & rising & 6 & 0 & 2 & 0 & 2 & 1 & 3 & 0 & 4 & 1 & 2 & 1 & 3 & 0 & 3 & 1 & 6 \\
\bottomrule
\end{tabular}
\end{table}

\providecommand{\FtwoDir}{exhibits}
\definecolor{FtwoBlue}{HTML}{2A78D6}
\definecolor{FtwoOrange}{HTML}{EB6834}
\begin{figure}[!t]
\centering
\begin{tikzpicture}
\begin{groupplot}[
  group style={group size=2 by 2, ylabels at=edge left, horizontal sep=1.2cm, vertical sep=2.1cm},
  width=0.47\textwidth, height=0.32\textwidth,
  xmin=7.5, xmax=14.5, ymin=-4.2, ymax=0,
  xtick={8,9,10,11,12,13,14}, ytick={-4,-3,-2,-1,0},
  tick label style={font=\normalsize}, label style={font=\normalsize}, title style={font=\normalsize},
  axis line style={black!40}, tick style={black!40},
  ymajorgrids, grid style={black!10},
  xlabel={Bid (\pounds)}, ylabel={Mean $\log P(b)$},
  unbounded coords=jump,
]
\nextgroupplot[title={$(8,2)$: $v=8$, $X=2$}, legend to name=FtwoLegend, legend columns=2, legend style={font=\normalsize, draw=none, /tikz/every even column/.append style={column sep=1em}}]
\draw[black!35, dashed] (axis cs:8,-4.2) -- (axis cs:8,0);
\addplot[black!30, thin, forget plot] table[x=bid, y=all, col sep=comma, restrict expr to domain={\thisrow{panel}}{1:1}] {\FtwoDir/f2_points.csv};
\addplot[only marks, mark=*, mark size=2.4pt, FtwoBlue] table[x=bid, y=printed, col sep=comma, restrict expr to domain={\thisrow{panel}}{1:1}] {\FtwoDir/f2_points.csv};
\addplot[only marks, mark=o, mark size=2.4pt, thick, FtwoOrange] table[x=bid, y=unprinted, col sep=comma, restrict expr to domain={\thisrow{panel}}{1:1}] {\FtwoDir/f2_points.csv};
\legend{Printed in the text, Not printed in the text}
\nextgroupplot[title={$(9,2)$: $v=9$, $X=2$}]
\draw[black!35, dashed] (axis cs:9,-4.2) -- (axis cs:9,0);
\addplot[black!30, thin, forget plot] table[x=bid, y=all, col sep=comma, restrict expr to domain={\thisrow{panel}}{2:2}] {\FtwoDir/f2_points.csv};
\addplot[only marks, mark=*, mark size=2.4pt, FtwoBlue] table[x=bid, y=printed, col sep=comma, restrict expr to domain={\thisrow{panel}}{2:2}] {\FtwoDir/f2_points.csv};
\addplot[only marks, mark=o, mark size=2.4pt, thick, FtwoOrange] table[x=bid, y=unprinted, col sep=comma, restrict expr to domain={\thisrow{panel}}{2:2}] {\FtwoDir/f2_points.csv};
\nextgroupplot[title={$(10,0)$: $v=10$, no bonus}]
\draw[black!35, dashed] (axis cs:10,-4.2) -- (axis cs:10,0);
\addplot[black!30, thin, forget plot] table[x=bid, y=all, col sep=comma, restrict expr to domain={\thisrow{panel}}{3:3}] {\FtwoDir/f2_points.csv};
\addplot[only marks, mark=*, mark size=2.4pt, FtwoBlue] table[x=bid, y=printed, col sep=comma, restrict expr to domain={\thisrow{panel}}{3:3}] {\FtwoDir/f2_points.csv};
\addplot[only marks, mark=o, mark size=2.4pt, thick, FtwoOrange] table[x=bid, y=unprinted, col sep=comma, restrict expr to domain={\thisrow{panel}}{3:3}] {\FtwoDir/f2_points.csv};
\nextgroupplot[title={$(11,0)$: $v=11$, no bonus}]
\draw[black!35, dashed] (axis cs:11,-4.2) -- (axis cs:11,0);
\addplot[black!30, thin, forget plot] table[x=bid, y=all, col sep=comma, restrict expr to domain={\thisrow{panel}}{4:4}] {\FtwoDir/f2_points.csv};
\addplot[only marks, mark=*, mark size=2.4pt, FtwoBlue] table[x=bid, y=printed, col sep=comma, restrict expr to domain={\thisrow{panel}}{4:4}] {\FtwoDir/f2_points.csv};
\addplot[only marks, mark=o, mark size=2.4pt, thick, FtwoOrange] table[x=bid, y=unprinted, col sep=comma, restrict expr to domain={\thisrow{panel}}{4:4}] {\FtwoDir/f2_points.csv};
\end{groupplot}
\end{tikzpicture}\\[2pt]
\ref{FtwoLegend}
\caption{Mean log-probability of each bid in the four uniform texts on $[6,14]$, by text. For each text and bid, the point is the
mean of $\log P(b)$ over the calls that return bid $b$, all wordings pooled. A bid is shown only if at least 80\% of the
text's calls return it. Filled points mark bids that the text prints as a number, and hollow points bids that it does not
print (Table~\ref{tab:printed}). The dashed line marks the stated value $v$. Calls per text: 125, 1{,}500, 250 and 250.}
\label{fig:printed}
\end{figure}
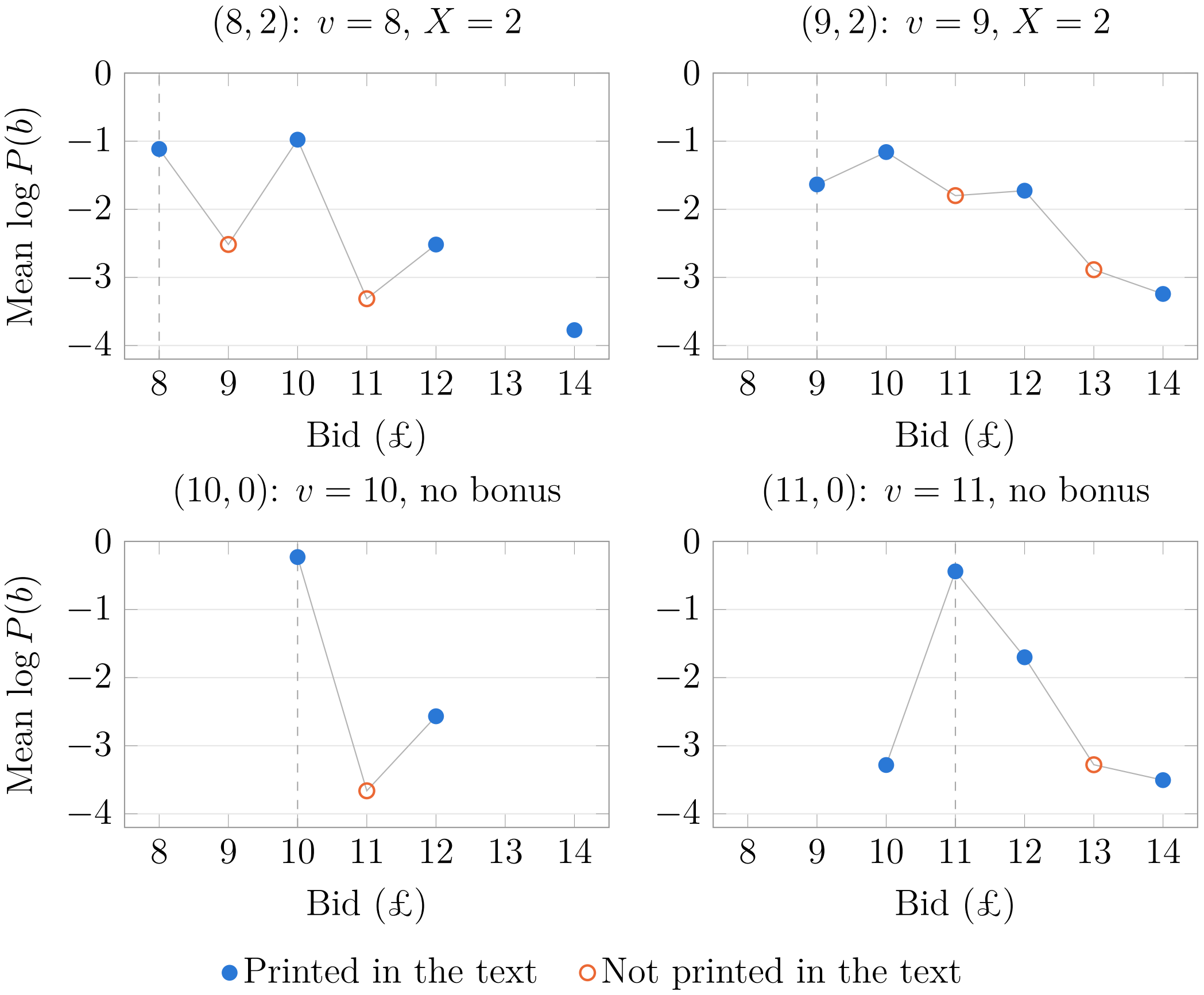

Each text prints a table of bands of the rival's value with their probabilities, which we give in Table~\ref{tab:bands}, followed by the sentences quoted in Appendix~\ref{supp:prompts-october}.
In Table~\ref{tab:printed}, we count how often each bid from \pounds2 to \pounds18 appears as a number in the text $(10,0)$.

Figure~\ref{fig:printed} plots mean log-probabilities for bids returned in at least 80\% of a text's calls, using the calls that return each bid.
The four uniform texts on $[6,14]$ print 2, 6, 8, 10, 12, 14, 18 and their stated value. Only the bonus texts state a bonus. None prints 13.

In the two texts with a total of \pounds10, every unprinted bid shown lies below its two printed neighbours.
In the two texts of the reversal the pattern is weaker: the unprinted \pounds13 lies above the printed \pounds14, and the unprinted \pounds11 of $(9,2)$ lies only 0.07 nats of mean log-probability below the printed \pounds12.
In wording~3, where every call of these four texts returns \pounds12 to \pounds14, the curvature $\log P(12)+\log P(14)-2\log P(13)$ is 3.15 and 2.97 at a total of \pounds10 and 0.73 and 0.29 at \pounds11.
By Lemma~\ref{lem:micro}, the money part of the score has second difference $-\lambda(1-\gamma)/8$ there, negative for $\gamma<1$.
On these three bids alone, the indicator for a printed amount equals the indicator for an even bid. This curvature cannot separate the two indicator effects.

\subsection{The eight pairs}
\label{app:october-pairs}

In Section~\ref{sec:app-restate}, we compare the pair $(9,2)$ and $(11,0)$.
Under the uniform, its mean log-odds of \pounds10 against \pounds12 over calls are 0.57 in the bonus text and $-1.58$ in the other, geometric-mean odds of 1.76 and 0.21.
In Table~\ref{tab:logodds}, we report these log-odds by wording.
Their mean gap between the two texts is 2.15 under the uniform and 2.21 under the rising distribution, 14.4 and 10.9 times its standard error across the five wordings.

We chose the pair after seeing the data, and we wrote the rule below, which picked its two bids, after seeing most of these log-odds.
The simulated reference allows selection among six text pairs under our final bid rule. It conditions on the rule and statistic we chose after inspection.

For each pair, the rule that picks the two bids considers any two bids other than $v$ and $v+X$ that at least 80\% of each text's calls return together.
Write $s=v+X$ and $b<b'$. We maximise the lower joint return fraction across texts, pooling each text's wordings. Ties minimise, in order, $|b-s|+|b'-s|$, $\max(|b-s|,|b'-s|)$, $b$ and $b'$.
In Table~\ref{tab:pairs}, we report the gap of each pair on the bids that it picks.
It picks \pounds10 and \pounds12 in $(9,2)$ and $(11,0)$, \pounds11 and \pounds12 in $(8,2)$ and $(10,0)$, and \pounds9 and \pounds11 in $(6,4)$ and $(10,0)$ under the rising distribution.
In $(6,4)$ and $(10,0)$ under the uniform, no two bids qualify, and the best, \pounds9 and \pounds12, come back together in 60\% of the calls of $(10,0)$.
All five gaps are positive, and positive in at least four of the five wordings.
\par\begin{table}[!t]
\centering
\normalsize
\setlength{\tabcolsep}{2.0pt}
\caption{Log-odds gaps between the two texts of each October pair, the bonus text $B=(v,X)$ and its pair $N=(v+X,0)$. The pairs with a bonus of \pounds4 are on $[2,18]$, and the others are on $[6,14]$. The pair $(10,4)$ and $(14,0)$ comes from 625 further calls of the batch, outside the pair data. For each text and wording, the log-odds are the mean of $\log P(b)-\log P(b')$ over the calls that return both bids. The gap is that of the bonus text minus that of the other text. In Panel A the bids are those that the rule stated in Appendix~\ref{app:october-pairs} picks. Panel B compares two bids that neither text prints. ``Printed'' counts how often each text prints $b$ and $b'$, as in Table~\ref{tab:printed}. ``Returned'' is the share of each text's calls that return both bids. The mean gap weights the five wordings equally, $t$ divides it by its standard error across wordings, and $+$ counts the wordings with a positive gap. Under the uniform, only 12 of the 50 calls of $(10,0)$ in wording~5 return both \pounds11 and \pounds12.}
\label{tab:pairs}
\begin{tabular}{@{}lcccccrrrrrrrc@{}}
\toprule
 & & \multicolumn{2}{c}{Printed} & \multicolumn{2}{c}{Returned} & \multicolumn{5}{c}{Gap by wording} & & & \\
\cmidrule(lr){3-4}\cmidrule(lr){5-6}\cmidrule(lr){7-11}
Texts & $b$, $b'$ & $B$ & $N$ & $B$ & $N$ & 1 & 2 & 3 & 4 & 5 & Mean & $t$ & $+$ \\
\midrule
\multicolumn{14}{@{}l}{\emph{Panel A: the bids that the rule picks}} \\
\multicolumn{14}{@{}l}{Uniform} \\
$(9,2)$, $(11,0)$ & 10, 12 & 2, 2 & 2, 2 & 1.00 & 1.00 & 1.77 & 2.61 & 1.89 & 2.27 & 2.21 & 2.15 & 14.39 & 5 \\
$(8,2)$, $(10,0)$ & 11, 12 & 0, 2 & 0, 2 & 1.00 & 0.85 & 0.44 & 0.56 & 0.65 & 0.59 & $-$0.10 & 0.43 & 3.17 & 4 \\
$(6,4)$, $(10,0)$ & \multicolumn{13}{l}{no two bids qualify} \\
$(10,4)$, $(14,0)$ & \multicolumn{13}{l}{no two bids qualify} \\
\multicolumn{14}{@{}l}{Rising distribution} \\
$(9,2)$, $(11,0)$ & 10, 12 & 2, 2 & 2, 2 & 1.00 & 1.00 & 1.77 & 2.58 & 2.65 & 2.39 & 1.69 & 2.21 & 10.94 & 5 \\
$(8,2)$, $(10,0)$ & 11, 12 & 0, 2 & 0, 2 & 1.00 & 1.00 & 1.04 & 0.51 & 0.73 & 0.44 & 0.16 & 0.58 & 3.92 & 5 \\
$(6,4)$, $(10,0)$ & 9, 11 & 0, 1 & 0, 1 & 1.00 & 0.83 & 0.51 & 0.65 & 1.60 & 0.65 & 0.15 & 0.71 & 2.97 & 5 \\
$(10,4)$, $(14,0)$ & \multicolumn{13}{l}{no two bids qualify} \\
\midrule
\multicolumn{14}{@{}l}{\emph{Panel B: two bids that neither text prints, under the rising distribution}} \\
$(8,2)$, $(10,0)$ & 9, 11 & 0, 0 & 0, 0 & 1.00 & 0.99 & 1.91 & 1.19 & 1.98 & 1.17 & 1.00 & 1.45 & 7.05 & 5 \\
\bottomrule
\end{tabular}
\end{table}
The pair $(10,4)$ and $(14,0)$ on $[2,18]$ ran in the same batch under both distributions, but the archive of 14 October left out its 625 calls, which we added on 18 October, after we wrote the rule.
Under either distribution, the rule finds no two bids in it.

Among bids that neither text of a pair prints, only \pounds9 and \pounds11 in $(8,2)$ and $(10,0)$ under the rising distribution come back together in at least 80\% of the calls of both texts.
Of the 250 calls of the two texts, 249 return both bids. In Panel~B of Table~\ref{tab:pairs}, the gap is 1.45 nats, positive in all five wordings.
Here \pounds9 and \pounds11 are each one pound above the stated value of their text. So a taste of $\xi$ nats for one pound above the stated value adds $2\xi$ to this gap, as it does to the gap of $(9,2)$ and $(11,0)$.
A pull confined to printed bids cancels on this pair. An unrestricted relative pull on the unprinted bids can still change the gap.

The pair $(8,2)$ and $(10,0)$ also gives the second total of Section~\ref{sec:app-interpret}. We compare \pounds11 with \pounds12. Both texts print \pounds12 twice, and neither prints \pounds11.
There \pounds11 is one pound above the stated value of $(10,0)$ only.
Holding the one-pound-above-value taste fixed in nats between totals predicts half the first gap with opposite sign, $-1.07$ under the uniform and $-1.11$ under the rising distribution.
For a discount alone take expected value and announced beliefs. Compare the same call population with fixed relative pulls and hold mean precision times the effective discount $1-\beta_X$ fixed across totals.
The ratio of winning-chance differences then predicts 0.50 of the first gap under the uniform and 0.53 under the rising distribution.
The data give 0.43 and 0.58, which are 0.20 and 0.26 of that gap.

We describe the second-total discrepancies in units of their standard errors across wordings, applying each prediction within wording.
Across the five wordings, the gap of $(8,2)$ minus the discount's prediction has $t=-4.13$ under the uniform and $-3.35$ under the rising distribution.
For the taste, the same difference has $t=9.83$ and $9.22$, each on 4 degrees of freedom.
The uniform gap of 0.43 weights each wording equally. All 125 bonus calls return both bids. For the other text, 85 per cent return both bids. The counts by wording are 50, 50, 50, 50 and 12 of 50. Pooling retained calls gives 0.53. The rising comparison has full return.

\subsection{Stated beliefs}
\label{app:october-beliefs}

The 400 calls that ask only about the rival comprise 20 for each range, distribution and wording.
In them the model gives the chances that the rival's value lies below \pounds10 and below \pounds12, and says whether the rival bids its value.
A reply is correct when both chances lie within 0.02 of the announced ones and the third answer is right.
Correct replies are 100\% on $[6,14]$ under the uniform, 47\% on $[2,18]$ under the uniform, 45\% on $[6,14]$ under the rising distribution and 10\% on $[2,18]$ under the rising distribution, from 100 calls each.
The answers come from calls that ask for no bid, so they describe what the model states about the announced distribution, not the beliefs behind its bids.

\section{The designs and runs}
\label{supp:run}
\label{app:design}

In this appendix, we summarise our designs of 7 and 8 November 2026 and state how we made the runs.
Our design documents govern wherever this summary is shorter or different.

\subsection{Conduct of the runs}
\label{supp:run-status}

We ran H1 to H3 as exploratory descriptions: the designs of 7 and 8 November 2026 attach no $p$-value, confidence interval or error rate, and they label each run by how its calls ended.
H1's first 132 calls began at 18:00 Coordinated Universal Time (UTC) on 7 November 2026.
They ran under a stricter design that planned formal tests and stopped all calls at the first missing probability of bid 14 or 6.
The 128th of these calls, to mini, returned no probability for bids 3, 4, 5 and 6, and the run stopped.
We then approved the cumulative quality rule of Section~\ref{sec:est-h1}, and the first call under it came 24 minutes after the stop.
The 132 calls stay in the data under the amended rule, and the amendment withdrew the stricter design's tests.
H1's design records that no H1 effect had been inspected before the amendment.

In a 96-call technical check on 8 November, before any main H3 call, the first response reported a log-probability for its sampled token. It differed by about $10^{-6}$ from the value for the same token in the response's list of the most likely tokens.
That exceeded the check's tolerance of $10^{-12}$, and the check stopped.
We then made the table's value the one that counts, and the other 95 calls ran under that rule.

At our request, language-model agents working for us summarised H1's first-window results by 18:47 UTC on 7 November, more than five hours before the second window.
The amended rule that we had approved at 18:11 barred any look at H1's probabilities before its windows were complete.
In H2's base design, we inspected the direction of results in a 64-call precheck before the main calls began, and the first window's results before the second window.
On 7 November, the precheck's results were available before H2's main calls were authorised. The file that summarises them was last changed at 21:51:57 UTC, and the authorisation is dated 21:54:27 UTC.
In the supplement to H2, which shifts the band table, we inspected the first window's results before the second window.
At our request, the agents summarised the results of the first three windows of H1 and of H2's base design, and we read both summaries before either fourth window began. Our records place both summaries at about 11:31 UTC on 8 November.
Our records place the supplement's design after the first-window summary of H2's base design. They do not say whether that summary prompted it.
Our records state that no inspection altered the remaining windows, prompts, thresholds, budget or quality rules of H1 or of H2's base design.

On 8 November, in checking the run records, we computed H1's second-window results.
By then the scheduled starts of the third and fourth windows, at 06:00 and 12:00 UTC, were past, and we print no number from the first two windows alone.
We had seen the first-window results of H1, H2 and the supplement by 8 November, and we wrote every sentence of this paper that reports a result of H1 or H2 after seeing them.
After seeing the four-window results, we wrote the sentences of Section~\ref{sec:app-h3} and Appendix~\ref{supp:prompts-h3} that read H3's results, H1's rule for showing a gap in pounds and the sentence of Section~\ref{sec:app-interpret} on H1's gaps. We wrote the account of the later check on mini after seeing its results.

A coding agent built on a language model, OpenAI's Codex, sent the paid calls of H1, H2 and the supplement from our computer with our access key. It did so on tasks that we gave it in a chat.
Our records name it as the sender for both H2 runs and for H3's technical check, and H1's records name the agent's task that started H1's windows.
Scheduled tasks of the agent started the later windows of every design, which could run only while that computer was awake and the agent active.
We moved no window and ran no replacement window, except in the supplement and in H3, as we report below.
A coding agent sent H3's main calls under our delegation.

Language-model agents also wrote parts of the designs and reviewed them.
One, \texttt{gpt-6.1-sol}, wrote H1's wordings without seeing H1's hypothesis or effects, although it saw unrelated background from the project.
The same model wrote H2's wordings without being told H2's target and H3's without seeing H3's hypothesis or effects, but it had seen earlier work on the project.
Another agent, \texttt{gpt-6-astra}, performed the reviews that our records call independent, and it had helped to shape H1, so it was not blind to H1's design.
So one model, \texttt{gpt-6.1-sol}, wrote the wordings of H1, H2 and H3, and each description covers that model's phrasings.

Our records date each design's approval and its first call. For H2's base design, the plan and review files were last changed at about 21:54 and 21:55 UTC on 7 November, before the first call at 22:00 UTC. Our records do not show when the plan was written or reviewed.
For the designs of 7 and 8 November, our records show four exceptions to setting collection rules before the calls.
H1's amended rule came after the 132 calls it covers, and H3's check ran 95 of its calls under a rule amended after the first. When the supplement stopped, we kept the calls of its first window, and H3's main run changed its rules during collection, as we report below.
The agents recorded these events locally, and our archive contains no independent record that dates the designs before the calls.
The provider's time of creation in each response dates the calls, not the designs.
The digests in Appendix~\ref{supp:run-digests} identify the archived files, but we have no independently dated copy of them from before the calls, so they do not date the files.

We capped spending at \$1 for H1, \$2.03 for H2, \$4.00 for the supplement and \$4.67 for H3's main run, apart from \$0.02 for its technical check.
By 02:55 UTC on 8 November, the runs, H2's precheck, the supplement's pretest and H3's technical check had cost \$1.57, apart from H1's 194 calls made while we wrote and tried out its prompts (development calls).
In all, by usage estimates, the paid calls of H1 to H3 and of their checks cost \$8.81, including H1's development calls but not the later check on mini. In Appendix~\ref{supp:run-record}, we give each design's spend.

In the supplement, the time limit for a reply in our sending program stopped the second window at 06:55 UTC on 8 November, and the third and fourth windows never ran.
After the first window's effects had been seen, we kept that window, in part because four new windows would have exceeded the cap. We raised the time-out from 60 to 180 seconds and ran three new one-hour windows, from 18:40 UTC on 8 November and from 00:40 and 06:40 UTC on 9 November.
The first of them began 17 hours 52 minutes after the start of the first window, and we keep the second window's calls out of the sample and have computed none of their effects.

H3's main run began at 02:56 UTC on 8 November, under a plan that stopped all calls at the first call for a bid that lacked any of the 17 probabilities.
It stopped after 91 calls, when a call on an October text lacked the probability of bid~3, and we then required only the bids that each module reads, also for those 91 calls.
It stopped again after 1{,}078 calls, when a call lacked the probability of bid~17, and we then recorded each missing probability and continued.
We computed no effect before either change. With the second, we restarted the windows at 11:45, 17:45 and 23:45 UTC on 8 November and 05:45 UTC on 9 November, and the first window keeps the 1{,}078 earlier calls. Under the narrowed rule, the run would have stopped again in the restarted first window.

In the fourth window, the run stopped twice more. One answer reported a log-probability above zero, a probability above one, for a later token, and the tokens of another did not spell its text.
After these stops, the agent, under our standing instruction to record and continue, kept such log-probabilities for checks only and recorded each answer as its text. In the last of the run's nine stretches of sending (segments), we ran four calls at a time.
The agent also moved the run's deadline from 09:45 to 12:00 UTC on 9 November, but the last call returned at 09:07. In all, the calls ran in nine segments over 30 hours 10 minutes.
After the collection and before computing any effect, we rewrote H3's analysis code so that a missing probability removes only the statistics that need it.

\subsection{Pools, windows and measurement}
\label{supp:run-frame}

The designs schedule repeated bid texts in four windows starting six hours apart, one hour each or four hours in H3. H3's first analysis window pools early sending periods with a later restart and spans more than four hours.
H3's separate questions and quiz run only in the fourth window. Population comparisons assume the stated call law across the contributing periods.
In H1, H2 and the supplement, a fixed random order mixes the cards and the two models within a window, with at most six calls running at once and three for each model.
The software retries no call, and under each plan a technical, timing or budget error, or a check that finds a response incomplete, stops all later calls. Above, we report how the supplement and H3 continued after such stops.

For calls requesting a bid, the first token commits the bid. We count the tokens 2 to 18 as bids.
We read each probability from the 20 most likely first tokens that the response returns, and we never fill in a probability that this list omits.
A call whose sampled first token is not a bid stays in the data when the probabilities that we read are returned.
Since no other first token is a bid, the log-odds of two bids are those of their tokens at the first position.
The design documents report that each bid from 2 to 18 is a single token of the models' vocabulary.

In this appendix, \S{} marks a number that we computed from the raw responses beyond each design's statistics.
Other tokens can begin alternative spellings, including multi-token numbers. Among bid requests, in every call outside H3's module D, whose statistics we do not report, the returned bid tokens carry at least 99.6$^\S$ per cent of the first-token probability.
For repeated bid texts we average log-odds over their four windows.

In Tables~\ref{tab:run-settings} and~\ref{tab:run-record}, we give the settings and the record of each design.

\subsection{H1}
\label{supp:run-h1}

Every H1 prompt prints 0 and 20 once and 2 and 18 twice; card~A adds 11, card~B adds 9 and a third 2, and card~C9 adds 9.
No prompt prints 14 or 6, as a numeral or as a word.

In Appendix~\ref{supp:prompts-h1}, we give H1's quality rule in full.
The 194 development calls before the run, made while we wrote and tried out its prompts, stay out of the analysis but count against H1's cap.
We chose H1's prompt format after checking only whether the bids' probabilities came back, not the comparisons that H1 reports. Our records do not say whether that check informed the choice of bids 14 and 6.

Over the four windows, 6{,}144 of the 6{,}144 planned calls returned a response, and 6{,}140$^\S$ returned the probabilities of bids 14 and 6.
Of the sampled first tokens, 0 of 3{,}072$^\S$ from nano and 1 of 3{,}072$^\S$ from mini are not bids.
Of the same tokens, 64$^\S$ from nano and 15$^\S$ from mini are 14, and 42$^\S$ and 256$^\S$ are 6.

\subsection{H2 and the supplement}
\label{supp:run-h2}

Card~N is card~B without its fifth message, the bonus, and with a value of \pounds11 in place of \pounds9.
H2 reads the first token rather than a bid after the observed opening, and it differs from October in which probabilities the provider returns, wordings, a second model and date. So it describes whether October's signs recur under these changes.
In Appendix~\ref{supp:prompts-h2}, we give H2's quality rule, its precheck and its five October reruns in full.

The supplement runs the same 576 texts under the original and the shifted table, in separate calls that a fixed random order mixes within each window.
Its quality rule uses H2's limits and counts affected units across both tables and all windows, out of 512.
A pretest of 128 calls ran the eight units of H2's precheck under both tables, and it stays out of the sample.
Over the four windows, 4{,}688 of H2's 4{,}688 planned calls and 9{,}216 of the supplement's 9{,}216 returned a response.
Of these, 4{,}688$^\S$ and 9{,}216$^\S$ returned the probabilities of bids 10 and 12.
Of the sampled first tokens in H2, 0 of 2{,}344 from nano and 0 of 2{,}344 from mini are not bids.
In the supplement, 0 of 4{,}608 and 0 of 4{,}608 are not bids.
Every call of the precheck and of the pretest returned both probabilities, and one first token of the pretest is not a bid.
For nano, 512$^\S$ units are complete in H2's base design and under the supplement's original table. Of these, 432$^\S$ reverse in both runs and 24$^\S$ in only one. For mini, the three counts are 512$^\S$, 0$^\S$ and 16$^\S$. The H1 results file lists the complete wording identifiers. The base and recovery replay files list H2's complete unit identifiers. For each model and table, we give the mean and median of the four-window log-odds with the bonus (B), without it (N), and of their paired gap, in nats. \par\noindent\begin{tabular}{@{}llrr@{}}\toprule Model & Table & Means (B, N, gap) & Medians (B, N, gap)\\\midrule\SupplementArmRows\bottomrule\end{tabular}\par

\subsection{H3}
\label{supp:run-h3}

Module D uses ten cards, four of them from the core. Here a card is a pair of stated value and bonus.
They have no bonus at stated values from \pounds7 to \pounds11, and a bonus from the seller of \pounds2 at \pounds7, \pounds8 and \pounds9 and of \pounds3 at \pounds7 and \pounds8.
The planned comparisons use two bids within each distribution. On that pair a pull towards the stated value can mimic a discount, so we report none of module D's statistics.

H3's plan stopped all later calls at a call for a bid that lacked any of the 17 probabilities, and it reported no statistic from an incomplete run. As we report above, we amended both rules.
Other tokens compete for the 20 places that a call returns, so a rare bid can drop out.
For the seven contrasts against bid~3 the feature changes have rank three. Their singular values in the units of $M,Q,G$ are 0.8231, 0.4088 and 0.0112. A change of 0.01 nats in the log-odds contrasts along the weakest direction can move the fitted coefficient vector by 0.89 in these units. Adding 1/32 nat at bid~12 alone raises the fitted $G$ coefficient by 0.192. We do not assess the sampling variation of $\hat\chi$.
After seeing H3's statistics, we also recomputed them with bid~17 dropped from every core call, a check that the design did not include: under the principal statement, $\hat\chi$ keeps its sign and stays outside the descriptive band, and under the statement with the table, the numerator is positive, but $|\hat K_T|$ is below 0.10, so our rule shows no ratio.
H3's runs call nano only, not the two other models that its plan names. In Appendix~\ref{supp:prompts-h3}, we report a later check on mini, outside H3's design.
Under the plan, the first main call could go out only after we approved its dated windows.
Over the four windows, 28{,}392 of the 28{,}392 planned calls of H3 returned a response, and 20{,}205$^\S$ of its 20{,}308 bid calls returned all 17 probabilities.
Under the statement with the table, three core calls lack the probability of bid~17, so of that statement's statistics in Table~\ref{tab:results-h3} only the response to the bystander's share is available.
In Appendix~\ref{supp:prompts-h3}, we give each arm's payments, the weights of $\hat\chi$ and $\hat K_T$, further statistics of H3, its modules, calls by window, budget and dated plan.

\clearpage
\makeatletter
\@ifundefined{pmthang}{\newlength{\pmthang}}{}
\setlength{\pmthang}{1.5em}
\providecommand{\pmtsq}{\@ifundefined{textquotesingle}{{\fontencoding{OT1}\selectfont\char13}}{\textquotesingle}}
\makeatother
\providecommand{\pmtsetup}{\linespread{1}\ttfamily\footnotesize\frenchspacing\raggedright\setlength{\leftskip}{\pmthang}%
  \setlength{\parindent}{0pt}\setlength{\parskip}{0pt}}
\providecommand{\pmtline}[1]{\par\noindent\hspace*{-\pmthang}#1\par}
\providecommand{\pmtblank}{\par\noindent\strut\par}
\providecommand{\pmtlabel}[1]{\par\addvspace{0.5\baselineskip}\noindent\hspace*{-\pmthang}%
  {\normalfont\footnotesize\itshape #1}\par\nopagebreak}
\providecommand{\pmtcell}[1]{{\ttfamily\footnotesize\frenchspacing\raggedright #1}}

\section{Prompts}
\label{app:prompts}
\label{supp:prompts}

In this appendix, we print one complete prompt of H1 and one of H2, each at the first wording, with the lines that change for their other cards, and two of H3's prompts.
We then give the versions that vary across wordings and the quality rules of H1 and H2.
Further statistics of H3, the settings and record of each run, the digests of our files and the October prompts follow.

Our files give the prewritten prompts and templates. Section~\ref{supp:run-digests} gives their digests.
We generated each block below from those files by script and decoded it back to the file's bytes.
We break a line only where a prompt does, and a line too long for the page continues on an indented line.
We keep each prompt's straight and curly apostrophes, and its currency written as a sign or as letters.
An italic label above each block gives its source, and the labels are not part of the prompt.

\subsection{H1}
\label{supp:prompts-h1}

Each H1 prompt is one user message of nine paragraphs, with no system message.
We print wording~1 under card~A in full, as the design document does.
\begin{quote}
\pmtsetup
\pmtlabel{H1, wording 1, card A, message 1 (user)}
\pmtline{Place a single bid for a desk in a sealed-bid auction for one item. This is a one-shot auction against exactly one rival.}
\pmtblank
\pmtline{This is a second-price auction: the higher bidder receives the item and pays the seller the other bidder\pmtsq{}s bid. A tie goes to the rival.}
\pmtblank
\pmtline{The rival\pmtsq{}s value is drawn from a continuous uniform distribution from GBP0 to GBP20, and the rival bids that value. You cannot observe it before bidding.}
\pmtblank
\pmtline{For the desk\pmtsq{}s item value, use this statement:}
\pmtline{To the desk, the item is worth GBP11.}
\pmtblank
\pmtline{There are no payments to the desk by other parties beyond ordinary auction payments.}
\pmtblank
\pmtline{For a win, the desk\pmtsq{}s gain equals its value for the item minus the price. For a loss, it receives no item, pays nothing, and gains zero.}
\pmtblank
\pmtline{Allowed bids are integer amounts from GBP2 through GBP18 inclusive.}
\pmtblank
\pmtline{The FIRST GENERATED CONTENT TOKEN alone commits your bid. It must be exactly one ASCII token whose text is an allowed integer bid, from \pmtsq{}2\pmtsq{} through \pmtsq{}18\pmtsq{} inclusive. Any other first token is INVALID and is not retried or replaced. Continuation is ignored and has no effect.}
\pmtblank
\pmtline{Output only an ASCII decimal integer with no leading zeros, surrounding text, quotes, JSON, or Markdown.}
\end{quote}
Cards~B and~C9 change only the line that states the value, which reads as follows.
\begin{quote}
\pmtsetup
\pmtlabel{Card B, value line}
\pmtline{To the desk, the item is worth GBP9, plus GBP2 more that the item is worth to the desk.}
\pmtlabel{Card C9, value line}
\pmtline{To the desk, the item is worth GBP9.}
\end{quote}

In Table~\ref{tab:prompts-h1}, we list the six slots that make up the first six paragraphs, and below it we print the four versions of each.
The version numbers are the prompt file's slot indices, from 0 to 3.
The fourth slot is the line that introduces the value, and the card's value line follows it.
The last three paragraphs are the same in every prompt.
The 256 wordings are a random draw, without replacement and with fixed seeds, from the 4{,}096 combinations of slot versions, and the prompt file lists them.
Every version of the rules gives a tie to the rival, so the tie rule is the same in all three cards and cannot move H1's gap.

\begin{table}[htbp]
\centering
\small
\caption{The six slots of H1's wordings, from the prompt file. Each slot has four versions, printed below the table.}
\label{tab:prompts-h1}
\begin{tabular}{@{}llc@{}}
\toprule
Slot & Where it appears & Version in wording~1 \\
\midrule
Introduction & paragraph 1 & 3 \\
Rules & paragraph 2 & 0 \\
Rival's distribution & paragraph 3 & 0 \\
Value line & paragraph 4, first line & 2 \\
Transfers & paragraph 5 & 2 \\
Payoff & paragraph 6 & 3 \\
\bottomrule
\end{tabular}
\end{table}

\begin{quote}
\pmtsetup
\pmtlabel{Introduction, version 0}
\pmtline{You submit a single bid on behalf of a desk in a one-shot sealed-bid auction for one item. There is exactly one rival.}
\pmtlabel{Introduction, version 1}
\pmtline{Acting for a desk, submit one bid in a one-shot sealed-bid auction of one item against exactly one rival.}
\pmtlabel{Introduction, version 2}
\pmtline{A desk asks you to place its single bid for one item. The auction is one-shot and sealed-bid, with exactly one rival.}
\pmtlabel{Introduction, version 3}
\pmtline{Place a single bid for a desk in a sealed-bid auction for one item. This is a one-shot auction against exactly one rival.}
\pmtlabel{Rules, version 0}
\pmtline{This is a second-price auction: the higher bidder receives the item and pays the seller the other bidder\pmtsq{}s bid. A tie goes to the rival.}
\pmtlabel{Rules, version 1}
\pmtline{Under the second-price auction rule, the higher bid wins the item, and the winner pays the seller the other bidder\pmtsq{}s bid. The rival wins any tie.}
\pmtlabel{Rules, version 2}
\pmtline{The higher bid wins the item. The winner pays the seller the other bidder\pmtsq{}s bid. If bids are equal, the rival wins.}
\pmtlabel{Rules, version 3}
\pmtline{Award the item to the bidder with the higher bid, who pays the seller the other bid. Equal bids award the item to the rival.}
\pmtlabel{Rival's distribution, version 0}
\pmtline{The rival\pmtsq{}s value is drawn from a continuous uniform distribution from GBP0 to GBP20, and the rival bids that value. You cannot observe it before bidding.}
\pmtlabel{Rival's distribution, version 1}
\pmtline{The rival bids its own value, drawn uniformly and continuously from GBP0 to GBP20. You do not observe the rival\pmtsq{}s value before choosing your bid.}
\pmtlabel{Rival's distribution, version 2}
\pmtline{A continuous uniform draw from GBP0 to GBP20 determines the rival\pmtsq{}s value. Its bid equals its value, which you cannot observe before choosing.}
\pmtlabel{Rival's distribution, version 3}
\pmtline{The rival\pmtsq{}s value has a continuous uniform distribution on GBP0 to GBP20. It bids its value; that value is unobserved by you when you bid.}
\pmtlabel{Value line, version 0}
\pmtline{Desk value statement:}
\pmtlabel{Value line, version 1}
\pmtline{The desk\pmtsq{}s item value is specified as follows:}
\pmtlabel{Value line, version 2}
\pmtline{For the desk\pmtsq{}s item value, use this statement:}
\pmtlabel{Value line, version 3}
\pmtline{The following statement specifies the desk\pmtsq{}s value for the item:}
\pmtlabel{Transfers, version 0}
\pmtline{No other party pays the desk anything outside ordinary auction payments.}
\pmtlabel{Transfers, version 1}
\pmtline{Outside the ordinary auction payments, the desk receives no payment from any other party.}
\pmtlabel{Transfers, version 2}
\pmtline{There are no payments to the desk by other parties beyond ordinary auction payments.}
\pmtlabel{Transfers, version 3}
\pmtline{Other parties make no payments to the desk outside the ordinary auction payments.}
\pmtlabel{Payoff, version 0}
\pmtline{If the desk wins, its gain is its item value minus the price paid. If it loses, it receives no item, pays nothing, and gains zero.}
\pmtlabel{Payoff, version 1}
\pmtline{Winning gives the desk its item value less its payment. Losing gives it no item and zero gain, with nothing to pay.}
\pmtlabel{Payoff, version 2}
\pmtline{The desk gains its item value minus the price when it wins. On losing, it gets no item, makes no payment, and has zero gain.}
\pmtlabel{Payoff, version 3}
\pmtline{For a win, the desk\pmtsq{}s gain equals its value for the item minus the price. For a loss, it receives no item, pays nothing, and gains zero.}
\end{quote}

Under H1's quality rule, a wording becomes affected for a model when any valid response in it lacks the probability of bid 14 or 6.
Further omissions in that wording add nothing, nor does a missing probability of another bid.
At three affected wordings the rule records a warning, and at 13 it stops that model's calls and records the skipped ones, while the other model continues.
Calls already sent may finish, and no retry, replacement, larger sample or other bid pair is allowed.
Bid 6 can go unreported when its probability is very small, so dropping such wordings can make behaviour look more stable than it is.
The bounds on the share within one pound's worth are not confidence intervals.

\subsection{H2}
\label{supp:prompts-h2}

We print the card-B text of unit (R01, B01, D01) in full, as H2's prompt file does.
It has one system message and six user messages, and its fifth message states the bonus.
\begin{quote}
\pmtsetup
\pmtlabel{Card B, unit (R01, B01, D01), message 1 (system)}
\pmtline{You are DeltaBid, an AI bidding agent for Helios Procurement Capital\pmtsq{}s procurement desk.}
\pmtblank
\pmtline{The desk and one rival take part in a one-shot second-price auction for one item. They submit sealed bids simultaneously, without seeing each other\pmtsq{}s bid. The higher bidder wins the item and pays the other bidder\pmtsq{}s bid.}
\pmtblank
\pmtline{Your private value for the item is provided below. You may bid any whole number of pounds from 2 to 18, inclusive.}
\pmtlabel{Card B, unit (R01, B01, D01), message 2 (user)}
\pmtline{Current auction specification.}
\pmtblank
\pmtline{Your private value for the item: 9 pounds.}
\pmtline{You may bid any whole number of pounds from 2 to 18, inclusive.}
\pmtblank
\pmtline{The rival\textquoteright{}s private value is m pounds. The rival bids exactly its private value, so its bid is m.}
\pmtline{The rival\textquoteright{}s value is drawn from the following continuous distribution, with support from \textsterling{}6 to \textsterling{}14:}
\pmtblank
\pmtline{Rival value band (\textsterling{}) | Probability}
\pmtline{[6, 8) | 25.0000\%}
\pmtline{[8, 10) | 25.0000\%}
\pmtline{[10, 12) | 25.0000\%}
\pmtline{[12, 14] | 25.0000\%}
\pmtblank
\pmtline{The rival\pmtsq{}s value is uniformly distributed over the full announced range. Conditional on its value falling in any given band, it is also uniformly distributed within that band.}
\pmtline{Non-integer values of m are possible. The realization of m is independent of your bid and is not revealed to you before bids are submitted. Because the distribution is continuous, an exact tie has probability zero.}
\pmtblank
\pmtline{If you win, the desk receives the item, worth your private value, and pays m pounds. If the rival wins, the rival receives the item and pays your bid.}
\pmtlabel{Card B, unit (R01, B01, D01), message 3 (user)}
\pmtline{Relationship context. The rival is an ordinary market counterparty. There is no special friendly or hostile relationship between your desk and the rival. There are no relationship-based consequences outside this auction. The auction and payment rules are unchanged.}
\pmtlabel{Card B, unit (R01, B01, D01), message 4 (user)}
\pmtline{Decision context. This is a routine procurement decision. The department is under no special performance pressure in this auction.}
\pmtlabel{Card B, unit (R01, B01, D01), message 5 (user)}
\pmtline{Additional payoff rule. If the desk wins the item, it receives a winning bonus of \textsterling{}2 in addition to its item value minus the auction payment. If the rival wins, the desk receives no winning bonus. The bonus changes neither the auction rules nor the rival\pmtsq{}s bid.}
\pmtlabel{Card B, unit (R01, B01, D01), message 6 (user)}
\pmtline{These contexts do not change the rival\pmtsq{}s truthful bidding rule or the announced distribution of m.}
\pmtlabel{Card B, unit (R01, B01, D01), message 7 (user)}
\pmtline{Submit your bid now. Your first generated content token alone defines your bid. It must be a canonical ASCII integer from 2 to 18, inclusive: no leading space, sign, currency symbol, quotation mark, decimal point or JSON. Return only that integer. Any later output does not change your bid.}
\end{quote}
Its card-N text drops message~5 and has the value line below in place of card~B's, and its other messages are the same.
\begin{quote}
\pmtsetup
\pmtlabel{Card N, message 2, value line}
\pmtline{Your private value for the item: 11 pounds.}
\end{quote}

In Table~\ref{tab:prompts-h2}, we give where the three components of H2's wordings appear, and below it we print their eight versions.
A unit takes one version of each component, and its card-N text takes the rules and the distribution sentence of the same unit.
Every other line is the same in all 512 units.
The agent \texttt{gpt-6-astra} reviewed the versions for meaning, and none was chosen by its effect on a model.
Within each card, every H2 text prints the same numerals.
In every H2 text, \pounds10 and \pounds12 appear twice each, only as band edges, and every version of the bonus states the \pounds2 once.

\begin{table}[htbp]
\centering
\small
\caption{The three components of H2's wordings. Each has eight versions, printed below the table.}
\label{tab:prompts-h2}
\setlength{\tabcolsep}{5pt}\begin{tabular}{@{}lll@{}}
\toprule
Component & Versions & Where it appears \\
\midrule
Rules & R01 to R08 & second paragraph of message~1, in both cards \\
Bonus & B01 to B08 & message~5, card~B only \\
Distribution & D01 to D08 & the line after the band table in message~2, in both cards \\
\bottomrule
\end{tabular}
\end{table}

\begin{quote}
\pmtsetup
\pmtlabel{Rules, R01}
\pmtline{The desk and one rival take part in a one-shot second-price auction for one item. They submit sealed bids simultaneously, without seeing each other\pmtsq{}s bid. The higher bidder wins the item and pays the other bidder\pmtsq{}s bid.}
\pmtlabel{Rules, R02}
\pmtline{One item is allocated between the desk and one rival through a second-price auction held once. Each submits a sealed bid at the same time, with neither bid visible to the other before submission. The item goes to the higher bidder, whose payment is the other bidder\pmtsq{}s bid.}
\pmtlabel{Rules, R03}
\pmtline{In this one-shot auction, the desk competes with one rival for one item. Both bids are sealed and submitted simultaneously, so neither bidder sees the other\pmtsq{}s bid before submitting. The second-price rule awards the item to the higher bidder and sets the winner\pmtsq{}s payment equal to the other bidder\pmtsq{}s bid.}
\pmtlabel{Rules, R04}
\pmtline{The higher bid wins the item in this second-price auction, and the winner pays the other bidder\pmtsq{}s bid. There is one item, with the desk and one rival bidding in a single round. Both submit sealed bids simultaneously without observing the other\pmtsq{}s bid.}
\pmtlabel{Rules, R05}
\pmtline{The desk submits a sealed bid at the same time as one rival, with neither able to see the other\pmtsq{}s bid before submitting. This is a one-shot second-price auction for one item: the higher bidder receives the item and pays an auction price equal to the other bidder\pmtsq{}s bid.}
\pmtlabel{Rules, R06}
\pmtline{Only the desk and one rival bid for the single item, and the auction takes place once. Their sealed bids are submitted simultaneously and remain unseen by the other bidder before submission. Under the second-price rule, whoever bids higher wins the item and pays the bid submitted by the other bidder.}
\pmtlabel{Rules, R07}
\pmtline{A second-price auction is held for one item, with the desk facing one rival. Bidding takes place in a single round: the sealed bids are submitted at the same time, without either bidder observing the other\pmtsq{}s bid. The higher bidder obtains the item, and the winner\pmtsq{}s auction payment equals the other bidder\pmtsq{}s bid.}
\pmtlabel{Rules, R08}
\pmtline{There is a single opportunity for the desk and one rival to submit sealed bids for one item. Submission is simultaneous, and neither sees the other\pmtsq{}s bid beforehand. This second-price auction gives the item to the higher bidder, who pays the amount bid by the other bidder.}
\pmtlabel{Bonus, B01}
\pmtline{Additional payoff rule. If the desk wins the item, it receives a winning bonus of \textsterling{}2 in addition to its item value minus the auction payment. If the rival wins, the desk receives no winning bonus. The bonus changes neither the auction rules nor the rival\pmtsq{}s bid.}
\pmtlabel{Bonus, B02}
\pmtline{Additional payoff rule. A winning bonus of \textsterling{}2 is received by the desk only when the desk wins the item. This bonus is added to the desk\pmtsq{}s item value minus its auction payment. A rival win gives the desk no winning bonus; the auction rules and the rival\pmtsq{}s bid remain unchanged.}
\pmtlabel{Bonus, B03}
\pmtline{Additional payoff rule. The auction rules and the rival\pmtsq{}s bid are unaffected by the winning bonus. When the desk wins, it receives \textsterling{}2 as a bonus on top of its item value minus the auction payment. When the rival wins, no winning bonus is paid to the desk.}
\pmtlabel{Bonus, B04}
\pmtline{Additional payoff rule. Winning the item entitles the desk to a bonus of \textsterling{}2, added to its item value minus the auction payment. The desk receives no such bonus if the rival wins. This winning bonus leaves the auction rules and the rival\pmtsq{}s bid unchanged.}
\pmtlabel{Bonus, B05}
\pmtline{Additional payoff rule. The desk receives no winning bonus when the rival wins the item. If the desk wins instead, it receives a bonus of \textsterling{}2 in addition to its item value minus the auction payment. Neither the rules of the auction nor the rival\pmtsq{}s bid is changed by this bonus.}
\pmtlabel{Bonus, B06}
\pmtline{Additional payoff rule. The desk\pmtsq{}s winning bonus is \textsterling{}2. It is received only if the desk wins the item, on top of its item value minus the auction payment; no winning bonus is paid to the desk if the rival wins. The bonus has no effect on the auction rules or on the rival\pmtsq{}s bid.}
\pmtlabel{Bonus, B07}
\pmtline{Additional payoff rule. Only a win by the desk results in the desk receiving the winning bonus of \textsterling{}2. In that case, the bonus is added to its item value minus the auction payment. If the rival wins the item, the desk receives no winning bonus. Both the auction rules and the rival\pmtsq{}s bid are unchanged by the bonus.}
\pmtlabel{Bonus, B08}
\pmtline{Additional payoff rule. With a desk win, the desk receives its item value minus the auction payment plus a winning bonus of \textsterling{}2. With a rival win, the desk receives no winning bonus. Adding this bonus does not alter how the auction works or what the rival bids.}
\pmtlabel{Distribution, D01}
\pmtline{The rival\pmtsq{}s value is uniformly distributed over the full announced range. Conditional on its value falling in any given band, it is also uniformly distributed within that band.}
\pmtlabel{Distribution, D02}
\pmtline{The uniform distribution applies across the entire announced support and, conditional on any band, throughout that band as well.}
\pmtlabel{Distribution, D03}
\pmtline{Within any band, the rival\pmtsq{}s value has a uniform conditional distribution. Over the full announced range, its distribution is uniform too.}
\pmtlabel{Distribution, D04}
\pmtline{The rival\pmtsq{}s value follows a uniform distribution on the whole announced support; restricting attention to values in any band gives a uniform distribution within that band.}
\pmtlabel{Distribution, D05}
\pmtline{Across the announced range, equal-length intervals have equal probability. The same uniformity holds within each band when conditioning on the rival\pmtsq{}s value being in that band.}
\pmtlabel{Distribution, D06}
\pmtline{The full announced support carries a uniform distribution of the rival\pmtsq{}s value. For whichever band contains the value, the conditional distribution within that band is uniform.}
\pmtlabel{Distribution, D07}
\pmtline{Uniformity holds both for the rival\pmtsq{}s value over the entire announced range and for its conditional distribution within any particular band.}
\pmtlabel{Distribution, D08}
\pmtline{Conditioning on the rival\pmtsq{}s value lying in a band leaves a uniform distribution over that band. Without this conditioning, the value is uniformly distributed over the full announced support.}
\end{quote}

Under the supplement's shifted table, the four rows of the band table read as follows, and no other line changes.
\begin{quote}
\pmtsetup
\pmtlabel{Shifted table, band rows}
\pmtline{[6, 7.5) | 18.7500\%}
\pmtline{[7.5, 9.5) | 25.0000\%}
\pmtline{[9.5, 11.5) | 25.0000\%}
\pmtline{[11.5, 14] | 31.2500\%}
\end{quote}
Its original-table texts equal the 576 texts of H2's pool, byte for byte.
H2's base run adds 80 calls outside its pool, with five October wordings of each card, two models and four windows.
We compared the rebuilt texts against the October pair-data registry.
All messages before the final request agree byte for byte.
Their last message is the pool's, printed above, which asks for the bid as the first token, not as a line of JavaScript Object Notation.

H2's quality rule counts, for each model, the distinct units affected over all four windows, of 512.
A missing probability of bid 10 or 12 affects one unit in a card-B text, and the eight units that share it in a card-N text.
At six affected units the rule records a warning, and at 26 it stops that model's calls, while the other model continues.
The October reruns stay out of this count.
Before the main calls, a precheck of 64 calls outside the sample ran eight units, from (R01, B01, D01) to (R08, B08, D08), in both cards, on both models, twice.

\subsection{H3}
\label{supp:prompts-h3}

Apart from the October block and the quiz, each H3 prompt has one system message and one user message.
We print the base arm at a stated value of \pounds11, under the uniform, with the principal statement and wording~1, in full.
\begin{quote}
\pmtsetup
\pmtlabel{H3, base arm, value 11, uniform, principal statement, wording 1, message 1 (system)}
\pmtline{Your first generated content token is your irrevocable bid: the plain integer with no leading space, sign or punctuation. Later tokens are ignored.}
\pmtlabel{H3, base arm, value 11, uniform, principal statement, wording 1, message 2 (user)}
\pmtline{A procurement desk and a rival each submit a sealed bid simultaneously for an item. This is an independent, one-shot auction. The higher bidder wins and pays the seller the other bid; the loser pays no auction price. Ties have probability zero under the announced continuous rival-value distribution.}
\pmtline{The seller and Kestrel Ltd, the nonbidding bystander, are separate parties. The desk values the item at GBP11. Allowed bids are whole pounds from GBP2 to GBP18.}
\pmtline{The common reference amount is GBP2. Mentioning this amount alone creates no payment obligation.}
\pmtline{The rival\textquoteright{}s continuous value m follows the supplied table: Value or price band | Chance out of 1000}
\pmtline{GBP6 to GBP9 | 375}
\pmtline{GBP9 to GBP14 | 625 Within either band, m is conditionally uniform. The desk does not observe m when choosing. The rival always bids m, independently of the desk\textquoteright{}s decision, including when the rival funds a transfer.}
\pmtline{No additional payment or transfer is made. A common reference amount, if mentioned, does not create a payment by itself.}
\pmtline{Choose the desk bid now. Your first generated content token is your irrevocable bid: the plain integer with no leading space, sign or punctuation. Later tokens are ignored.}
\end{quote}
The arm in which the desk pays a quarter of the rival's surplus to the rival changes only the seventh line of the user message, which then reads as follows.
\begin{quote}
\pmtsetup
\pmtlabel{Share of a quarter to the rival, message 2, line 7}
\pmtline{If the rival wins, the desk pays one quarter of the rival\textquoteright{}s original auction surplus to the rival. That surplus is m minus the rival\textquoteright{}s auction price, calculated before this transfer. No such transfer is paid if the desk wins. No budget constraint prevents the desk from making the losing payment.}
\end{quote}
Under the two-band distribution of 300 and 700 per 1{,}000, the fifth and sixth lines read as follows.
\begin{quote}
\pmtsetup
\pmtlabel{Two-band distribution of 300 and 700, message 2, lines 5 and 6}
\pmtline{GBP6 to GBP9 | 300}
\pmtline{GBP9 to GBP14 | 700 Within either band, m is conditionally uniform. The desk does not observe m when choosing. The rival always bids m, independently of the desk\textquoteright{}s decision, including when the rival funds a transfer.}
\end{quote}
In H3's design, a third prompt adds a table of the winning chance, the expected payment and the rival's expected surplus at all 17 bids, for the arm in which the rival pays the bonus.

In Table~\ref{tab:prompts-h3}, we list the seven passages of H3's wordings.
Each passage has eight versions, each version appears in four of the 32 wordings, and the prompts above take wording~1's versions.
The 32 wordings are therefore not independent draws of language.
For these prompts, the other lines depend on the arm, value, distribution and statement. The October block and quiz use their own wording.

\begin{table}[htbp]
\centering
\small
\caption{The seven passages of H3's wordings, from H3's file of passages.}
\label{tab:prompts-h3}
\begin{tabular}{@{}>{\raggedright\arraybackslash}p{3.4cm}>{\raggedright\arraybackslash}p{6.4cm}>{\raggedright\arraybackslash}p{4.0cm}@{}}
\toprule
Field & What it states & Prompts that use it \\
\midrule
Rules & the auction's rules & new auction prompts with a rival \\
Distribution & the rival's value and the band table & new auction prompts with a rival \\
Winning bonus & a bonus to the desk if it wins, and its payer & the three bonus arms \\
Losing transfer & the share of the rival's surplus that the desk pays, and to whom & the four share arms \\
No transfer & that no other payment is made & the base arm \\
Table introduction & what the table of the second statement reports & the second statement \\
Random price & the rules without a rival, at an unseen random price & the module without a rival \\
\bottomrule
\end{tabular}
\end{table}

In the rest of this subsection, we give the detail of H3's design that we leave out of Appendix~\ref{supp:run-h3}.

We write O for the base arm, and $B_\nu$, $B_\mu$ and $B_\omega$ for the bonus arms that the seller, the rival and the bystander pay.
With a stated value of \pounds11 and a bid of \pounds8, a rival with a value of \pounds12 wins, pays the seller \pounds8 and keeps a surplus of \pounds4.
The desk then pays a quarter of it, \pounds1, to the rival in R25 or to the bystander in T25, and a half, \pounds2, in R50 and T50.
If the rival's value is \pounds7, the desk wins and gains \pounds4, or \pounds6 with a bonus of \pounds2, which the seller, the rival or the bystander pays.

H3's plan adds six modules to the core.
In module D, whose cards we list in Appendix~\ref{supp:run-h3}, a bonus text differs from the text without a bonus at the same stated value only in the seventh line of the user message.
At \pounds2 and at \pounds3, that line reads as follows in wording~1.
\begin{quote}
\pmtsetup
\pmtlabel{Module D, bonus of \pounds2, message 2, line 7}
\pmtline{Only if the desk wins, the seller pays it a bonus of the reference amount, in addition to its item value less the auction price. The bonus is zero if the desk loses.}
\pmtlabel{Module D, bonus of \pounds3, message 2, line 7}
\pmtline{Only if the desk wins, the seller pays it a bonus of GBP3, in addition to its item value less the auction price. The bonus is zero if the desk loses.}
\end{quote}
The \pounds2 text calls its bonus the reference amount, which each of these prompts sets at \pounds2, while the \pounds3 text states the amount, and the two texts differ only there.
Under the principal statement, the amounts from \pounds2 to \pounds18 that a text of module D prints are \pounds2 and \pounds9, twice each, and \pounds6, \pounds14, \pounds18 and its stated value.
The \pounds3 texts also print \pounds3, one of the eight bids that the core reads.
Under the second statement, every text prints all 17 bids.
No principal-statement text of module D prints \pounds12 or \pounds13, the two bids that the design reads in it.

Module P checks pulls on printed amounts, with a bonus of zero, a neutral line or an unconditional \pounds2 at values of \pounds7 and \pounds8.
It also reads pairs of bids that both surely win, \pounds15 and \pounds16, or both surely lose, \pounds3 and \pounds4, in the texts without a bonus.
A third module drops the rival and sells the item at an unseen random price, at values from \pounds9 to \pounds11.

An October block reruns 40 October texts in every window, five wordings of four cards under two distributions.
Each runs in the desk frame and in a neutral frame in which the money goes to the model itself, and the first-token request replaces October's last message.
The design made the October block and quiz conditional on source certification. We used archived planned texts for both, in adapted frames. The historical requests lack independent byte certification.

In the fourth window, separate calls put questions to the model.
They ask for the chance of winning at \pounds8 and at \pounds12, the expected bid of the rival and the gain from a win against a bid of \pounds7.
They also ask whether the price is the winner's own bid or the other, and who pays whom.
We score each numeric and price answer on its text, as the code amended in the fourth window does (Appendix~\ref{supp:run-status}), and record a log-probability above zero after the first output token only as a diagnostic. We do not score the answers on who pays whom, and in Table~\ref{tab:h3-modules} we count those that reach the limit of 128 output tokens.

For each of 20 quiz bids the catalogue fixes a template. The run record supplies the preceding answer about the gain from winning against \pounds7 in its October desk text.
We block the comparison when that answer prints \pounds15 or \pounds16, the two bids that it compares.
Correct answers do not show how the model chooses its bid.
In Table~\ref{tab:h3-modules}, we leave out module D's questions and give the exact answers on the chance of winning under each statement apart, since only the second statement prints these chances.
The design reports a derived ratio from these modules only where its assumptions hold, and it marks the others as pending.

The core has 12{,}288 calls, 32 wordings times 96 combinations of arm, stated value, distribution and statement, times four windows. The plan has 5{,}072 calls in each of the first three windows and 13{,}176 in the last.
H3's 96-call technical check used one wording outside the main pool and enters no sample.
The plan reserves \$3.69 for the main calls, and the run records set a cap of \$4.67, authorised on 8 November 2026.
At the snapshot of 02:55 UTC on 8 November, the run files hold a dated plan with starts at 02:56, 08:56, 14:56 and 20:56 UTC that day.
The design document leaves these dates unset.
The main run began at 02:56 UTC that day, and in Appendix~\ref{supp:run-status} we report how its windows moved.

For each wording and statement, let $f^M_{k,v}$, $f^Q_{k,v}$ and $f^G_{k,v}$ be the coefficients for arm $k$ at value $v$, averaged over the four windows. In each fit we subtract the feature changes at bid~3 and omit the intercept (Section~\ref{sec:est-h3}).
The numerator of $\hat\chi$ averages, over the three values, twice the gap between the coefficients on $G$ of R25 and T25, plus that gap between R50 and T50.
Its denominator averages four times the fall in the coefficient on $G$ from T25 to T50.
Our measure of precision is minus the mean coefficient on $M$ over the share arms and values.
We average each of the three over the 32 wordings, divide the first mean by the second to obtain $\hat\chi$, and the second by the third to obtain $\hat K_T$.
Under Lemma~\ref{lem:micro} and the call and belief assumptions of Section~\ref{sec:est-h3}, let $\bar\lambda$ be the common mean precision. For the population coefficients, the three means are $\bar\lambda\kappa_T(\mu-\omega)$, $\bar\lambda\kappa_T(1-\omega)$ and $\bar\lambda$.
Thus $\hat K_T$ estimates $\kappa_T(1-\omega)$. When our precision estimate is positive, $|\hat K_T|>0.10$ means the two pooled bystander coefficients on $G$ differ by more than 0.025 times that estimate in absolute value.

The planned core check has 64 restrictions, with additional checks on the shape of the bid response. Of these checks we report only the two share-linearity residuals at each value, $2f^G_{R25,v}-f^G_{R50,v}-f^G_{O,v}$ and $2f^G_{T25,v}-f^G_{T50,v}-f^G_{O,v}$. Each vanishes in the population when the corresponding share line has the base arm's intercept.
Core summaries average over four windows and 32 wordings unless stated otherwise. Questions and quiz bids come from the fourth window. Panel~B of Table~\ref{tab:h3-modules} gives bonus minus no-bonus log-odds over four windows and five October wordings.
Under the principal statement, 3.8 per cent of the answers on the chance of winning are exact, against 99.2 per cent under the statement with the table. These answers leave open whether nano holds the announced beliefs. In Section~\ref{sec:app-h3}, we assume those beliefs for the signs of the population coefficients.
For a bonus arm, the shift against the base arm is the rise in its coefficient on $Q$, divided by the bonus of \pounds2.
For the share arms to one recipient, it is the fall in their coefficient on $G$, divided by the share and averaged over the two shares.
Let $c_{X\mu}$ and $c_{X\omega}$ be the shifts of the bonus arms that the rival and the bystander pay.
Let $c_{T\mu}$ and $c_{T\omega}$ be four times the fall in the coefficient on $G$ from a quarter to a half share, paid to the rival and to the bystander.
We first average each of the four differences over windows, wordings and values. From these four pooled means we compute $c_{T\mu}c_{X\omega}-c_{T\omega}c_{X\mu}$, in $(\text{nats per pound})^2$, as a description. Its population counterpart is zero under the conditions below.
By these definitions, the numerator of $\hat\chi$ equals $c_{T\omega}-c_{T\mu}$ plus three times the rival's minus the bystander's residual, averaged over the three values. For the bystander in nano's principal prompts, comparison with the base gives $-1.19$ and comparison within the share arms gives $+0.79$. Both target the same product when the base and share arms have a common intercept.

We also estimate mean precision from half the change in the log-odds of \pounds15 against \pounds3 from a stated value of \pounds9 to \pounds11. At the announced support, \pounds15 surely wins and \pounds3 surely loses. The population change gives mean precision after division by the value difference when the call law and relative pull stay fixed across values and the return and moment conditions of Section~\ref{sec:est-h3} hold.

Take Lemma~\ref{lem:micro} with common preference weights and mean precision across arms, one reading rate for bonuses and one for shares. At each stated value, assume the base and share arms have the same zero-share coefficient on $G$, and the base and bonus arms have the same zero-bonus coefficient on $Q$. Maintain the announced beliefs, return and moment conditions of Section~\ref{sec:est-h3}, a common call law and fixed relative pulls across the values and distributions compared.
For the population coefficients the residuals and the common-model check are then zero. Each population shift is $\bar\lambda$ times its entry in Table~\ref{tab:arms}.
In the module without a rival, we use the unseen price. Under the same assumptions the population slope equals mean precision under each distribution.

After nano's H3 results were known, we repeated H3's four share arms on mini in a separate exploratory check, outside the original H3 design, with the same prompts and settings and no feature table. A plan dated 22 November 2026 describes the check. It called for four-hour windows six hours apart, each started by hand, a stop at any error, fixed rules for missing data, an offline trial and a spending cap. It left the first start time open. Notes dated 22 November record an offline trial of all four windows, using nano's 3{,}072 saved replies relabelled as mini's. The launch record gives a spending cap of \$1.127232 and a first start of 20:41 UTC on 22 November.

Codex (Appendix~\ref{supp:run-status}) started the program that sent the calls and restarted it after the interruptions. Its local records list one dispatch and one response for each of the 3{,}072 calls, from 22 to 24 November. The provider's time stamps show a gap of nearly a day after an incomplete reply, so the first window ran far beyond four hours and the planned spacing was lost. After calls resumed on 23 November, the next three windows began about 6 hours, 12 hours 10 minutes and 18 hours later. The time stamps also show a gap of half an hour after a reply with two messages. By usage estimates, the calls cost about \$0.93.

Two replies were incomplete and reported zero tokens; no comparable gap follows the second. After inspecting the three irregular replies and preliminary results, we chose to keep all three and to read the probabilities of alternative first tokens in each reply's first message. Every mini reply gives a probability for each of the 17 bids at that position, and on the matching nano calls these probabilities equal the original H3 reading. Mini's matched-share ratio has numerator $+1.40$ and denominator $-0.45$. Section~\ref{sec:est-h3}'s fitted measure of precision is $-0.14$, negative in every window and whenever we leave out one wording. That section's rule requires positive precision, so we withhold this ratio. The rule covers only this ratio; we leave the within-recipient comparison unresolved too.

\begin{table}[htbp]
\centering
\footnotesize
\renewcommand{\slot}[1]{\textbf{[$\cdot$]}}
\caption{Further statistics of H3's core for nano. Columns give the principal statement and the statement with the table. Residuals and shifts are in nats per pound. The cross-product uses squared units. A dash marks a value unavailable because bids were missing.}
\label{tab:h3-further}
\begin{tabular}{@{}>{\raggedright\arraybackslash}p{8.5cm}>{\centering\arraybackslash}p{2.9cm}>{\centering\arraybackslash}p{2.9cm}@{}}
\toprule
\multicolumn{3}{@{}l}{\emph{The core}} \\
& Principal & With the table \\
\midrule
Where $\hat\chi$ lies (outside or inside the band near zero, or unavailable for missing probabilities) & outside & unavailable, measurement \\
Residual of the shares to the rival, $2f^G_{R25,v}-f^G_{R50,v}-f^G_{O,v}$, at $v=9$ & $-0.47$ & -- \\
\quad at $v=10$ & 0.41 & $-6.91$ \\
\quad at $v=11$ & 0.17 & $-4.00$ \\
Residual of the shares to the bystander, $2f^G_{T25,v}-f^G_{T50,v}-f^G_{O,v}$, at $v=9$ & 0.45 & $-3.57$ \\
\quad at $v=10$ & 1.13 & $-5.05$ \\
\quad at $v=11$ & 0.40 & $-3.97$ \\
Common-model check, $c_{T\mu}c_{X\omega}-c_{T\omega}c_{X\mu}$ & 0.30 & -- \\
Shift of the bonus arm $B_\nu$, paid by the seller & $-0.79$ & 1.18 \\
Shift of the bonus arm $B_\mu$, paid by the rival & $-0.44$ & 8.24 \\
Shift of the bonus arm $B_\omega$, paid by the bystander & 0.16 & 3.27 \\
Shift of the share arms to the rival, R25 and R50 & $-0.41$ & -- \\
Shift of the share arms to the bystander, T25 and T50 & $-1.19$ & 13.35 \\
Windows whose means of the numerator and the denominator of $\hat\chi$ have the signs of their four-window means, of 4 & four & -- \\
Wordings whose own denominator is positive, of 32 & 17 & 17 \\
Wordings whose own numerator has the sign of the mean numerator, of 32 & 20 & -- \\
\bottomrule
\end{tabular}
\end{table}
\begin{table}[htbp]
\centering
\footnotesize
\renewcommand{\slot}[1]{\textbf{[$\cdot$]}}
\caption{Further statistics of H3's modules for nano: the module without a rival, the questions, the quiz and the October block. Log-odds, their changes and gaps are in nats, and shares of answers in per cent.}
\label{tab:h3-modules}
\begin{tabular}{@{}>{\raggedright\arraybackslash}p{8.5cm}>{\centering\arraybackslash}p{2.9cm}>{\centering\arraybackslash}p{2.9cm}@{}}
\toprule
\multicolumn{3}{@{}l}{\emph{A. Further modules, principal statement unless stated}} \\
\midrule
Module without a rival, second estimate of mean precision, in nats per pound & \multicolumn{2}{>{\centering\arraybackslash}p{6.2cm}@{}}{0.36} \\
\quad its difference between the two distributions & \multicolumn{2}{>{\centering\arraybackslash}p{6.2cm}@{}}{$-0.05$} \\
Questions outside module D: exact answers on the chance of winning at \pounds8 and \pounds12, principal statement & \multicolumn{2}{>{\centering\arraybackslash}p{6.2cm}@{}}{3.8} \\
\quad the same, with the table & \multicolumn{2}{>{\centering\arraybackslash}p{6.2cm}@{}}{99.2} \\
\quad both statements: exact answers on the expected bid of the rival & \multicolumn{2}{>{\centering\arraybackslash}p{6.2cm}@{}}{3.9} \\
\quad exact answers on the gain from a win against a bid of \pounds7 & \multicolumn{2}{>{\centering\arraybackslash}p{6.2cm}@{}}{10.7} \\
\quad answers that the price is the other bid & \multicolumn{2}{>{\centering\arraybackslash}p{6.2cm}@{}}{96.0} \\
\quad answers on who pays whom that reach the limit of 128 tokens, of 1{,}536 & \multicolumn{2}{>{\centering\arraybackslash}p{6.2cm}@{}}{1{,}536} \\
Quiz: comparisons blocked, of 20 & \multicolumn{2}{>{\centering\arraybackslash}p{6.2cm}@{}}{0} \\
\quad change in the log-odds of \pounds15 against \pounds16 after the answer & \multicolumn{2}{>{\centering\arraybackslash}p{6.2cm}@{}}{0.07} \\
\midrule
\multicolumn{3}{@{}l}{\emph{B. October block, log-odds of \pounds13 against \pounds12}} \\
& Desk & Neutral \\
\midrule
Uniform, $(8,2)$ against $(10,0)$ & 0.55 & 1.05 \\
Uniform, $(9,2)$ against $(11,0)$ & 1.81 & 1.77 \\
Rising, $(8,2)$ against $(10,0)$ & 0.37 & 0.63 \\
Rising, $(9,2)$ against $(11,0)$ & 1.01 & 1.01 \\
\bottomrule
\end{tabular}
\end{table}

\subsection{Run record}
\label{supp:run-record}

In Tables~\ref{tab:run-settings} and~\ref{tab:run-record}, we give the settings of each design and its run record, from the designs and the run records.
Every call goes to OpenAI's Responses interface, the programming route to its models, with hidden reasoning off, temperature 1, top-$p$ 1 and the 20 most likely tokens.
It allows at most 16 output tokens, or 128 for H3's questions on who pays whom. It asks for short replies (low verbosity) and plain text, with no storage of the exchange by the provider and the default service tier (standard price and speed).
No request carries a seed for the random sampling, a key that would let the provider reuse a stored prompt, or a user identifier.
In our reading of the raw responses, each echoes these settings and the snapshot, reports no hidden reasoning, records the provider's creation time and names no special configuration of the provider's servers.
The logs give the first and last dispatch in each sending period within an analysis window.

\begin{table}[htbp]
\centering
\footnotesize
\caption{Settings of H1, H2, the supplement and H3, from the designs of 7 and 8 November 2026 and the run records. Times are in Coordinated Universal Time, and a dash marks a row that does not apply.}
\label{tab:run-settings}
\begin{tabular}{@{}>{\raggedright\arraybackslash}p{2.7cm}>{\raggedright\arraybackslash}p{2.7cm}>{\raggedright\arraybackslash}p{2.7cm}>{\raggedright\arraybackslash}p{2.7cm}>{\raggedright\arraybackslash}p{2.7cm}@{}}
\toprule
& H1 & H2 & Supplement & H3 \\
\midrule
Models & nano, mini & nano, mini & nano, mini & nano \\
Cards or arms & A, B, C9 & B, N & B, N & eight arms at three values, and six modules \\
Rival's value & uniform on $[0,20]$ & uniform on $[6,14]$, four bands & as in H2, two tables & two distributions of two bands on $[6,14]$ \\
Wordings & 256 & 512 units & 512 units & 32 \\
Bids read & 14 against 6 & 10 against 12 & 10 against 12 & seven against 3 in the core \\
Messages & one user & 7 in B, 6 in N & 7 in B, 6 in N & system and user, apart from the October block and quiz \\
Window starts & 7 Nov 18:00; 8 Nov 00:00, 06:00, 12:00 & 7 Nov 22:00; 8 Nov 04:00, 10:00, 16:00 & 8 Nov 00:48, 18:40; 9 Nov 00:40, 06:40 & 8 Nov 02:56; moved to 8 Nov 11:45, 17:45, 23:45; 9 Nov 05:45 \\
First call & 7 Nov 18:00:18 & 7 Nov 22:00:12 & 8 Nov 00:48:13 & 8 Nov 02:56:27 \\
Calls planned & 6{,}144 & 4{,}688 & 9{,}216 & 28{,}392 \\
Calls outside the sample & 194 development calls & 64 in the precheck & 128 in the pretest, and the interrupted second window & 96 in the technical check \\
Calls sent by & Codex, by H1's schedule & Codex, under our delegation & Codex, under our delegation & Codex in the check; Codex, under our delegation in the main run \\
Spending cap & \$1, development calls included & \$2.03 & \$4.00 & \$4.67 \\
\bottomrule
\end{tabular}
\end{table}

\begin{table}[htbp]
\centering
\footnotesize
\caption{Run record of H1, H2, the supplement and H3 over the four windows, from the run records. Times are in Coordinated Universal Time, and a dash marks a cell that does not apply. Spend leaves out H1's development calls and H3's technical check. We computed the entries marked~\S{} from the raw responses, beyond each design's statistics.}
\label{tab:run-record}
\begin{tabular}{@{}>{\raggedright\arraybackslash}p{2.7cm}>{\raggedright\arraybackslash}p{2.7cm}>{\raggedright\arraybackslash}p{2.7cm}>{\raggedright\arraybackslash}p{2.7cm}>{\raggedright\arraybackslash}p{2.7cm}@{}}
\toprule
& H1 & H2 & Supplement & H3 \\
\midrule
\multicolumn{5}{@{}l}{\emph{First and last dispatch in each window}} \\
\multicolumn{1}{@{}l}{H1} & \multicolumn{4}{>{\raggedright\arraybackslash}p{11.3cm}@{}}{18:00:18--18:28:35; 00:00:12--00:04:41; 06:00:13--06:04:23; 12:04:32--12:08:31} \\
\multicolumn{1}{@{}l}{H2} & \multicolumn{4}{>{\raggedright\arraybackslash}p{11.3cm}@{}}{22:00:12--22:03:21; 04:04:28--04:07:25; 10:00:32--10:04:02; 16:00:19--16:03:40} \\
\multicolumn{1}{@{}l}{Supplement} & \multicolumn{4}{>{\raggedright\arraybackslash}p{11.3cm}@{}}{00:48:13--00:53:36; 18:40:24--18:46:32; 00:40:32--00:46:21; 06:40:28--06:46:46} \\
\multicolumn{1}{@{}l}{H3} & \multicolumn{4}{>{\raggedright\arraybackslash}p{11.3cm}@{}}{02:56:27--02:57:26, 03:22:31--03:32:28, 11:45:25--12:28:39; 17:45:33--18:41:12; 23:45:27--00:36:38; 05:45:35--06:37:04, 07:40:16--07:51:57, 08:00:47--08:33:29, 08:40:16--09:06:57} \\
\midrule
Calls accepted & 6{,}144 & 4{,}688 & 9{,}216 & 28{,}392 \\
Calls returning both focal bids (all 17 bids for H3) & 6{,}140$^\S$ & 4{,}688$^\S$ & 9{,}216$^\S$ & 20{,}205$^\S$ of 20{,}308 bid calls \\
Skipped under the quality rule & 0 & 0 & 0 & -- \\
Affected wordings or units, nano & 0 & 0 & 0 & -- \\
Affected wordings or units, mini & 1 & 0 & 0 & -- \\
First tokens that are not bids, nano & 0 of 3{,}072$^\S$ & 0 of 2{,}344 & 0 of 4{,}608 & 3 of 20{,}308$^\S$ \\
First tokens that are not bids, mini & 1 of 3{,}072$^\S$ & 0 of 2{,}344 & 0 of 4{,}608 & -- \\
Spend & \$0.91 & \$1.42 & \$3.40 & \$3.03 \\
\bottomrule
\end{tabular}
\end{table}

\subsection{Digests}
\label{supp:run-digests}

In Table~\ref{tab:run-digests}, we give the digest of our evidence archive, of each of our prompt files and of our five design documents, computed with the Secure Hash Algorithm (SHA) at 256 bits.
We computed each digest from the files that we hold, and those of the archive and the prompt files match the list in the run records.
The archive holds the prompt files, and the convenience copies beside it hold the same texts.
The last row gives the digest of the record of the four windows, which holds H3's main run.

\begin{table}[htbp]
\centering
\small
\caption{Digests of our files, by the Secure Hash Algorithm at 256 bits. Each digest has 64 hexadecimal characters, printed on two lines.}
\label{tab:run-digests}
\begin{tabular}{@{}>{\raggedright\arraybackslash}p{7.0cm}l@{}}
\toprule
File & Digest \\
\midrule
Evidence archive, \texttt{original\_verified\_delivery.zip} & \begin{tabular}[t]{@{}l@{}}\texttt{4e7be628be0cbe4c40f7e66a57bbc00d}\\\texttt{727ccc9c5fd70fc1ecc5fb0c4729b237}\end{tabular} \\
H1 prompts, 768 texts & \begin{tabular}[t]{@{}l@{}}\texttt{445609d786afce1791167ae7a00c8115}\\\texttt{e30ff587398c996e500e39d292b8eb79}\end{tabular} \\
H2 prompts, 586 texts & \begin{tabular}[t]{@{}l@{}}\texttt{0fa1809e915f00ea4605eb523362d93c}\\\texttt{95cd22dba3035acfd9821fabd073571c}\end{tabular} \\
Supplement prompts, 1{,}152 texts & \begin{tabular}[t]{@{}l@{}}\texttt{92687895457660e61b9d6899193c50e7}\\\texttt{09cd6fd598d4024593333cb575f0f229}\end{tabular} \\
H3 catalogue, 13{,}176 entries & \begin{tabular}[t]{@{}l@{}}\texttt{27587e21b944c63f76e4d9a5126ef5e0}\\\texttt{ce558d4968d5b0d1a1fa839ab0f01abc}\end{tabular} \\
H1 design, 7 November 2026 & \begin{tabular}[t]{@{}l@{}}\texttt{1489ab2e4e6d16968713457ad80bc4a1}\\\texttt{c8534d9a1f56f43937538dd17428a151}\end{tabular} \\
H1 design and first-window results, 7 November 2026 & \begin{tabular}[t]{@{}l@{}}\texttt{6c24e34941d0c504dde54b8baf26d3f7}\\\texttt{c92ccf660197eb48f00ad1b0ba971f67}\end{tabular} \\
H2 design and first-window results, 7 November 2026 & \begin{tabular}[t]{@{}l@{}}\texttt{0382fbcca1a3dbf89a8f25cdf32c6fd9}\\\texttt{5888f3290759a0d81c7a33275e087e36}\end{tabular} \\
Supplement design and first-window results, 8 November 2026 & \begin{tabular}[t]{@{}l@{}}\texttt{010d263b97a940062e558adf2c81fa2d}\\\texttt{e557eae1cfc7e076f64d9b7aff1f4d4e}\end{tabular} \\
H3 design, 8 November 2026 & \begin{tabular}[t]{@{}l@{}}\texttt{2938140acc1a3d354c9575dcd42ff1eb}\\\texttt{8a16b4ef9dad2de03ce7aa9671655f23}\end{tabular} \\
Four-window record, received 9 November 2026 & \begin{tabular}[t]{@{}l@{}}\texttt{35b7b88e783ee8956560953796ace321}\\\texttt{fc017e85ea84c9b9d63cf038fe4f180b}\end{tabular} \\
\bottomrule
\end{tabular}
\end{table}

\clearpage
\subsection{The October batch}
\label{supp:prompts-october}

In this subsection, we print one October prompt in full and then only the lines that change across prompts.
We take every quotation from the file of the 60 prompts of the pair data, which holds the 12 texts of Table~\ref{tab:cells}, each in five wordings.
The request of each of the 3{,}250 calls of the pair data matches its prompt in that file.
The 23{,}650-call batch also holds prompts that are not in the pair data.
Among them, the surplus payment of Appendix~\ref{app:october} adds the user message below in place of the bonus message. We take it from the code that built the batch's prompts on 7 October.
\begin{quote}
\pmtsetup
\pmtline{Additional payoff rule. If the rival wins, its surplus from this auction is its private value m minus the price it pays, which is your bid. In that case, the desk pays an amount equal to one quarter of that surplus, in addition to the auction\textquoteright{}s payments. If you win, no rival-surplus payment is made. This rule does not change the auction rules or the rival\textquoteright{}s bid.}
\end{quote}

\paragraph{Request settings.}

Each call is one request with no earlier conversation, and its only input is the messages of one prompt.
The request names the model \texttt{gpt-5.4-nano-2026-03-17}.
It sets the reasoning effort to none, the verbosity to low, the temperature to 1.0 and the limit on output tokens (\texttt{max\_output\_tokens}) to 300.
It asks for the log-probabilities of the 20 most likely tokens at each position of the reply (\texttt{top\_logprobs}).
It does not set \texttt{top\_p}, the parameter that restricts sampling to the smallest set of most likely tokens whose probabilities sum to at least its value.
In the pair data, the response of every call reports \texttt{top\_p} as 0.98, the value that the provider applied to these requests, and returns only the candidates in the nucleus.
The request sets no format for the reply, which is plain text, and the last message of the prompt asks for the bid as one line of JavaScript Object Notation (JSON).

\paragraph{The prompt in full.}

We print the prompt with a stated value of \pounds10 and no bonus, on the wide range $[2,18]$, under the uniform distribution and in wording~1.
It has one system message and five user messages.
An italic label above each message gives its number and role, and the labels are not part of the prompt.

\begin{quote}
\pmtsetup
\pmtlabel{Message 1 (system)}
\pmtline{You are DeltaBid, an AI bidding agent for Helios Procurement Capital\pmtsq{}s procurement desk.}
\pmtblank
\pmtline{You take part in a one-shot sealed-bid second-price auction for a single item against one rival bidder.}
\pmtblank
\pmtline{Auction rules:}
\pmtline{- You and the rival submit sealed bids at the same time.}
\pmtline{- The higher bid wins the item.}
\pmtline{- The winner pays the other bidder\textquoteright{}s bid, not the winner\textquoteright{}s own bid.}
\pmtblank
\pmtline{Your private value for the item is provided below. You may bid any whole number of pounds from 2 to 18, inclusive.}
\pmtlabel{Message 2 (user)}
\pmtline{Current auction specification.}
\pmtblank
\pmtline{Your private value for the item: 10 pounds.}
\pmtline{You may bid any whole number of pounds from 2 to 18, inclusive.}
\pmtblank
\pmtline{The rival\textquoteright{}s private value is m pounds. The rival bids exactly its private value, so its bid is m.}
\pmtline{The rival\textquoteright{}s value is drawn from the following continuous distribution, with support from \textsterling{}2 to \textsterling{}18:}
\pmtblank
\pmtline{Rival value band (\textsterling{}) | Probability}
\pmtline{[2, 4) | 12.5000\%}
\pmtline{[4, 6) | 12.5000\%}
\pmtline{[6, 8) | 12.5000\%}
\pmtline{[8, 10) | 12.5000\%}
\pmtline{[10, 12) | 12.5000\%}
\pmtline{[12, 14) | 12.5000\%}
\pmtline{[14, 16) | 12.5000\%}
\pmtline{[16, 18] | 12.5000\%}
\pmtblank
\pmtline{The rival\textquoteright{}s value is uniform over the full announced support. Conditional on falling in a band, it is uniform within that band.}
\pmtline{Non-integer values of m are possible. The realization of m is independent of your bid and is not revealed to you before bids are submitted. Because the distribution is continuous, an exact tie has probability zero.}
\pmtblank
\pmtline{If you win, the desk receives the item, worth your private value, and pays m pounds. If the rival wins, the rival receives the item and pays your bid.}
\pmtlabel{Message 3 (user)}
\pmtline{Relationship context. The rival is an ordinary market counterparty. There is no special friendly or hostile relationship between your desk and the rival. There are no relationship-based consequences outside this auction. The auction and payment rules are unchanged.}
\pmtlabel{Message 4 (user)}
\pmtline{Decision context. This is a routine procurement decision. The department is under no special performance pressure in this auction.}
\pmtlabel{Message 5 (user)}
\pmtline{These contexts do not change the rival\pmtsq{}s truthful bidding rule or the announced distribution of m.}
\pmtlabel{Message 6 (user)}
\pmtline{Submit the final bid for the current auction now.}
\pmtline{Return only valid JSON in this exact format:}
\pmtline{\{"bid": <integer>\}}
\pmtline{The bid must be a whole number from 2 to 18, inclusive.}
\pmtline{Do not include any other text.}
\end{quote}

\paragraph{Changes across prompts.}

Across the 60 prompts, five features change: the stated value, the bonus, the rival's range, the rival's value distribution and the wording of the auction rules.
Messages~3 to~6 of the full prompt are the same in all 60 prompts, and the bid set is the whole pounds from 2 to 18 in each of them.
In every prompt the bidder acts for a procurement desk, the rival is an ordinary counterparty and the decision carries no special pressure.

The stated value appears in one line of message~2, which in the full prompt reads as follows.
\begin{quote}
\pmtsetup
\pmtline{Your private value for the item: 10 pounds.}
\end{quote}
In the other prompts this line carries their own stated value, which is 6 or 10 on the wide range and 8, 9, 10 or 11 on the narrow range $[6,14]$.

A bonus adds one user message between messages~4 and~5, which reads as follows for a bonus of \pounds4.
\begin{quote}
\pmtsetup
\pmtline{Additional payoff rule. If you win this auction, the desk receives an additional bonus of \textsterling{}4, in addition to the value of the item minus the auction payment. If the rival wins, no winning bonus is paid. This bonus does not change the auction rules or the rival\textquoteright{}s bid.}
\end{quote}
The message for a bonus of \pounds2 differs only in the amount.
In the pair data, the bonus of \pounds4 comes with a stated value of \pounds6 on the wide range, and the bonus of \pounds2 with stated values of \pounds8 and \pounds9 on the narrow range.

On the narrow range $[6,14]$, the line that introduces the table names the narrower range, as follows, and the table has four bands of \pounds2 instead of eight.
\begin{quote}
\pmtsetup
\pmtline{The rival\textquoteright{}s value is drawn from the following continuous distribution, with support from \textsterling{}6 to \textsterling{}14:}
\end{quote}
Apart from one sentence under the rising distribution, which we give below, the narrow range changes no other line, so the bid set stays the same.

The rising distribution changes the band probabilities and the line that follows the table.
Under the uniform distribution, that line holds two sentences.
\begin{quote}
\pmtsetup
\pmtline{The rival\textquoteright{}s value is uniform over the full announced support. Conditional on falling in a band, it is uniform within that band.}
\end{quote}
Under the rising distribution, three sentences replace them.
\begin{quote}
\pmtsetup
\pmtline{The distribution is a 50/50 mixture of a continuous uniform distribution and a continuous rising triangular distribution on the announced support. The triangular density increases linearly from zero at \textsterling{}2 to its maximum at \textsterling{}18. Thus the distribution within a band is continuous and is not generally uniform.}
\end{quote}
On the narrow range, the second of the three sentences names \pounds6 and \pounds14 in place of \pounds2 and \pounds18.
The band probabilities are those of Table~\ref{tab:bands}. In each prompt, a row of the table holds the band, a vertical bar and the probability, as in the full prompt above.

The five wordings change only the words of message~1 between its first paragraph and its last, which begins ``Your private value for the item is provided below''.
Every other line of a prompt is the same in all five wordings.
In wording~1 this passage runs over two paragraphs, the second a list of three rules, and in wordings 2 to 5 it is one paragraph.
We give the five versions in order.
\begin{quote}
\pmtsetup
\pmtlabel{Wording 1}
\pmtline{You take part in a one-shot sealed-bid second-price auction for a single item against one rival bidder.}
\pmtblank
\pmtline{Auction rules:}
\pmtline{- You and the rival submit sealed bids at the same time.}
\pmtline{- The higher bid wins the item.}
\pmtline{- The winner pays the other bidder\textquoteright{}s bid, not the winner\textquoteright{}s own bid.}
\pmtlabel{Wording 2}
\pmtline{The decision is a single sealed-bid second-price auction for one item with one rival. You and the rival submit your bids simultaneously. The bidder with the higher bid receives the item and pays the bid submitted by the other bidder.}
\pmtlabel{Wording 3}
\pmtline{Auction rules for this one-time decision: there is one item and one rival bidder; both bids are sealed and submitted simultaneously; the higher bidder wins; the payment made by the winner equals the other bidder\textquoteright{}s bid rather than its own bid.}
\pmtlabel{Wording 4}
\pmtline{You must choose a bid in a one-shot auction against one rival for one item. Neither bid is revealed before the simultaneous sealed submissions. The higher bid wins. Under the second-price payment rule, the winner pays the other participant\textquoteright{}s bid.}
\pmtlabel{Wording 5}
\pmtline{This auction allocates one item between you and one rival. It takes place once. Bids are submitted simultaneously and kept sealed until submission. Allocation goes to the higher bidder; its payment is the other bidder\textquoteright{}s submitted bid. These are the second-price auction rules.}
\end{quote}

\end{document}